\documentclass[11pt]{article}
\usepackage[T1]{fontenc}
\usepackage{lmodern}
\usepackage[margin=0.9in]{geometry}
\usepackage{amsmath,amssymb,amsthm,mathtools,array,booktabs,tabularx}
\usepackage{dsfont}
\usepackage{algorithm}
\usepackage[linesnumbered, vlined, algo2e,ruled]{algorithm2e}
\ExplSyntaxOn
\clist_map_function:nN {For,ForAll,While,Repeat,If,Else,Return} \cs_undefine:c
\ExplSyntaxOff
\usepackage{algpseudocode,tikz,needspace}
\makeatletter
\let\c@algocf\c@algorithm
\makeatother
\usepackage{fvextra,thmtools,thm-restate,bbm}
\usepackage[hidelinks,hypertexnames=false]{hyperref}
\usepackage{xspace}
\usepackage{xparse}
\usepackage[capitalise,nameinlink]{cleveref}
\newtheorem{theorem}{Theorem}[section]
\newtheorem{lemma}[theorem]{Lemma}
\newtheorem{fact}[theorem]{Fact}
\newtheorem{remark}[theorem]{Remark}
\newcommand{\OPT}{\operatorname{OPT}}
\newcommand{\algname}[1]{\textnormal{\textsc{#1}}}
\newcommand{\Pivot}{\algname{Pivot}}
\newcommand{\BandSeed}{\algname{SolveAndRound}}

\NewDocumentCommand{\ObsDynSampleSolve}{g}{%
    \IfNoValueTF{#1}
    {\algname{ObliviousDynamic}}%
    {\algname{ObliviousDynamic}(#1)}%
}
\NewDocumentCommand{\AdpDynSampleSolve}{g}{%
    \IfNoValueTF{#1}
    {\algname{AdaptiveDynamic}}%
    {\algname{AdaptiveDynamic}(#1)}%
}

\definecolor{greenlantern}{rgb}{0.0, 0.5, 0.0}
\newcommand{\kushagra}[1]{\todo[color=yellow, inline]{kushagra: #1}}

\newcommand{\clustering}{clustering\xspace}
\newcommand{\clusterings}{clusterings\xspace}

\newcommand{\Clusterings}{Clusterings\xspace}

\newcommand{\atom}{atom\xspace}
\newcommand{\Atom}{Atom\xspace}

\newcommand{\cost}{f}
\newcommand{\estcost}{\widehat \cost} 
\newcommand{\localAlg}{\mathcal A} 
\newcommand{\globalAlg}{\mathcal B} 
\NewDocumentCommand{\runtime}{m o}{%
  t\IfValueT{#2}{_{#2}}\left(#1\right)%
}
\newcommand{\approxFactor}[1]{\gamma_{#1}}

\newcommand{\PreClsCost}{\ensuremath{\text{Cost Involving \Atom{} Clusters}}\xspace}
\newcommand{\GroupCost}{\ensuremath{\text{Cost Between Groups}}\xspace}
\newcommand{\BandSeedCost}{\ensuremath{\text{Cost Within Groups}}\xspace}

\newcommand{\dist}[1]{d\left(#1\right)}
\NewDocumentCommand{\weight}{g}{%
  d\IfValueT{#1}{_{#1}}%
} 
\NewDocumentCommand{\estweight}{g}{%
    \widehat{d}\IfValueT{#1}{_{#1}}%
} 
\NewDocumentCommand{\weightminor}{g}{%
    d^{-}\IfValueT{#1}{_{#1}}%
} 
\NewDocumentCommand{\mweight}{g}{%
  p\IfValueT{#1}{_{#1}}%
} 
\NewDocumentCommand{\estmweight}{g}{%
    \widehat{p}\IfValueT{#1}{_{#1}}%
} 
\NewDocumentCommand{\summweight}{g}{%
  B\IfValueT{#1}{_{#1}}%
} 
\NewDocumentCommand{\estsummweight}{g}{%
    \widehat{B}\IfValueT{#1}{_{#1}}%
} 
\newcommand{\cls}[1]{\mathcal{#1}} 
\NewDocumentCommand{\inpcls}{g}{%
    \mathcal{P}\IfValueT{#1}{_{#1}}%
} 
\NewDocumentCommand{\outcls}{g}{%
    \mathcal{S}\IfValueT{#1}{_{#1}}%
} 
\NewDocumentCommand{\optcls}{g}{%
    \IfValueTF{#1}{\outcls{#1}^{*}}{\outcls^{*}}%
} 
\newcommand{\nupdate}{U} 
\newcommand{\ncocls}[1]{J(#1)} 
\NewDocumentCommand{\recourse}{g}{%
    r\IfValueT{#1}{(#1)}%
} 
\newcommand{\tol}{\nu} 
\newcommand{\clslabel}{\ell} 
\NewDocumentCommand{\atomSet}{g}{%
    A\IfValueT{#1}{_{#1}}%
}
\NewDocumentCommand{\atomSetSize}{g}{%
    a\IfValueT{#1}{_{#1}}%
}
\NewDocumentCommand{\atomCls}{g}{%
    S\IfValueT{#1}{_{#1}}%
}
\newcommand{\est}{\widehat}
\newcommand{\refreshList}{\mathcal{R}}

\NewDocumentCommand{\group}{g}{%
    V\IfValueT{#1}{_{#1}}%
}
\newcommand{\sampleSet}{\mathcal Q}
\newcommand{\evaluationSet}{\mathcal E}
\NewDocumentCommand{\inpclsSz}{m g}{%
    P_{#1}\IfValueT{#2}{^{ (#2) }}%
} 
\NewDocumentCommand{\estInpClsSz}{m g}{%
    \widehat{P}_{#1}\IfValueT{#2}{^{ (#2) }}%
} 

\NewDocumentCommand{\expt}{g}{
    \mathbb{E}\IfValueT{#1}{\left[#1\right]}%
}
\newcommand{\idc}[1]{\mathds{1}_{#1}} 
\newcommand{\card}[1]{\left\lvert#1\right\rvert}
\newcommand{\floor}[1]{\lfloor{#1}\rfloor}

\allowdisplaybreaks[1]
\title{Consensus Clustering: Online and Fully Dynamic }

\author{
Sk Ruhul Azgor%
  \thanks{Pennsylvania State University.
    Email: \texttt{sfa6135@psu.edu}
  }
\and
Diptarka Chakraborty%
\thanks{National University of Singapore.
  Work partially supported by an MoE AcRF Tier 1 grant (T1 251RES2303) and a Google South \& South-East Asia Research Award.
    Email: \texttt{diptarka@nus.edu.sg}
  }
\and
Kushagra Chatterjee%
\thanks{Pennsylvania State University.
    Email: \texttt{kfc5880@psu.edu}
  }
\and
Debarati Das%
\thanks{Pennsylvania State University.
Work supported in part by NSF grant 2337832.
        Email: \texttt{debaratix710@gmail.com}
}
\and
Tien-Long Nguyen%
  \thanks{Pennsylvania State University.
    Email: \texttt{tfn5179@psu.edu}
  }
}

\date{}
\begin{document}
\maketitle

\begin{abstract}
Consensus clustering combines several clusterings of the same data set into a single partition that reflects the groupings shared by the inputs. In the \emph{median partition problem}, the goal is to find a partition that minimizes the total number of pairwise disagreements with the input clusterings. Wakabayashi [Resenhas 1998] showed that computing an exact median partition is NP-hard, and Ailon, Charikar, and Newman [STOC 2005] gave a $4/3$-approximation.

In this work, we study consensus clustering in the online and fully dynamic settings. Our starting point is a new randomized offline algorithm that improves the two-decade-old approximation factor from $4/3$ to $1.21$ and runs in $O(n)$ expected time on $n$ vertices for constant success probability. To maintain this guarantee online, we use the offline algorithm to rebuild candidate partitions at selected arrivals and extend them between rebuilds. For any sequence of $n$ arrivals fixed in advance, we maintain a $1.21$-approximation throughout the sequence with constant probability. At each arrival, we explicitly report the new vertex's cluster label and any changes to previously reported labels. Over the entire sequence of $n$ arrivals, the recourse per vertex is $O(\log n)$, meaning that each vertex's label changes only $O(\log n)$ times.

In the fully dynamic setting, we consider a sequence of $U$ vertex insertions and deletions fixed in advance by an oblivious adversary. We use the decomposition underlying our offline algorithm to rebuild a group of vertices only after sufficiently many changes to its membership. With constant probability, the maintained partition is a $1.21$-approximation after every update in the sequence. The expected amortized time per update is $O(\log^2 U)$. In $O(1)$ worst-case time, we can further report the cluster label of an active vertex or determine whether two active vertices belong to the same cluster.
\end{abstract}

\section{Introduction}
\label{sec:introduction}

A well-studied aggregation problem in data analysis is to find a single clustering that represents several partitions of the same data set. This problem, known as \emph{cluster aggregation} or \emph{consensus clustering}, arises when different experimental methods yield different groupings of the same objects, or when repeated runs of a randomized clustering algorithm produce different partitions. Applications include integrating gene expression data from multiple experiments~\cite{FS04b}, combining information from multiple classifiers~\cite{Str02}, and identifying communities in complex networks~\cite{LF12}.

A classical formulation of consensus clustering is the \emph{median partition problem}, which uses the $1$-median objective. Given two partitions $P$ and $Q$ of a vertex set $V$, their distance $d(P,Q)$ is the number of unordered pairs of vertices that are in the same cluster in one partition and in different clusters in the other. For input partitions $P_1,\ldots,P_m$ of $V$, the goal is to find a partition $C$ of $V$ minimizing the total distance $\sum_{i=1}^{m} d(C,P_i)$. Wakabayashi~\cite{Wak98} showed that computing a median partition is NP-hard, and Bonizzoni et al.~\cite{BonizzoniEtAl2008Consensus} proved APX-hardness even for three input partitions. Several heuristics have been proposed~\cite{FS04a,GMT05,NC07}. A simple $2$-approximation follows from the triangle inequality by choosing the input partition with the smallest total distance to the others. Ailon, Charikar, and Newman~\cite{ACN2008} improved this factor to $4/3$, and van Zuylen and Williamson~\cite{vZWdet} obtained the same guarantee deterministically.
For the related $1$-center variant, which minimizes the maximum distance to an input partition, Das and Kumar~\cite{DK25} gave the first polynomial-time algorithm with approximation ratio strictly below $2$.

While the algorithms above assume that the vertex set $V$ is fixed and known in advance, in many applications the set of objects to be clustered changes over time. As vertices arrive or depart, recomputing a consensus after every update can be costly, especially when the data set is large. Even a single arrival can change how earlier vertices should be grouped in the consensus, although their labels in the input partitions remain the same. In the \emph{fully dynamic setting}, where each update inserts or deletes a vertex, how quickly can we maintain a clustering whose cost stays close to the current optimum? In the online setting, where we report each vertex's cluster label upon arrival, can we maintain such a guarantee while limiting how often we revise any one vertex's label?

For a related problem, \emph{correlation clustering}, these questions have been studied extensively in various scalable settings~\cite{MathieuSankurSchudy2010,BehnezhadEtAl2025Pivot,CaoEtAl2026Dynamic}. In this problem, the input specifies, for each pair of vertices, whether they should be grouped together or separated, and the goal is to find a clustering that disagrees with as few of these decisions as possible~\cite{BansalBlumChawla2004}. In the online setting, Cohen-Addad et al.~\cite{CLMP2022Online} showed that one can maintain a constant competitive ratio while changing each vertex's cluster assignment only $O(\log n)$ times over the entire arrival sequence.
In the fully dynamic setting, Cohen-Addad et al.~\cite{CLMP2024Dynamic} gave an algorithm that maintains a constant-factor approximation in polylogarithmic amortized time per update under arbitrary vertex insertions and uniformly random vertex deletions. Additionally, correlation clustering has also been studied in streaming and massively parallel models~\cite{CLM2021Parallel,CLPTYZ2024Combinatorial,AssadiKhannaPutterman2025}.

In contrast, much less is known about consensus clustering in scalable settings. Hussain et al.~\cite{HussainEtAl2025Parallel} studied how to aggregate several clusterings of a fixed graph in parallel. Chakraborty et al.~\cite{ChakrabortyEtAl2026Streaming} considered a streaming model for fair consensus clustering in which each arrival supplies a new partition of the same vertex set. In the online model, each arriving vertex comes with a cluster label for each partition in a fixed collection of input partitions. For any pair of vertices, the fraction of partitions that separate them defines their dissimilarity. Since these dissimilarities satisfy the triangle inequality, the online algorithm of Davies, Moseley, and Newman~\cite{DMN2026} for weighted correlation clustering yields an online consensus clustering with \emph{zero recourse}, meaning that each vertex keeps the label it receives on arrival. Its analysis, however, gives only an $O(1)$ competitive ratio, leaving a gap to the offline guarantee of $4/3$. In the fully dynamic setting, rerunning the offline algorithm of van Zuylen and Williamson~\cite{vZWdet} after each vertex insertion or deletion preserves the $4/3$-approximation guarantee. This approach, however, requires a full polynomial-time computation after every update. Even writing out the recomputed cluster labels takes linear time in the number of active vertices.

 \emph{Can we match or improve the offline $4/3$ guarantee while achieving polylogarithmic update and query times in the fully dynamic setting and allowing only $O(\log n)$ label changes per vertex in the online setting? }

\subsection{Our Contribution}

In this work, we study \emph{online and fully dynamic consensus clustering} under the $1$-median objective. Throughout, let $m$ denote the number of input partitions, and fix an accuracy parameter $\varepsilon\in(0,1]$ and a failure probability $\zeta\in(0,1)$. 

Our first contribution is a new randomized algorithm in the offline setting. The classical algorithms of Ailon, Charikar, and Newman~\cite{ACN2008} and van Zuylen and Williamson~\cite{vZWdet} achieve a $4/3$-approximation. We improve this factor to $1.21$ while achieving linear expected running time in the number of vertices for constant success probability.

\begin{restatable}{theorem}{OfflineMain}
\label{off:linear}
Given $m$ input \clusterings{} on a common set of $n$ vertices and parameters
$\varepsilon\in(0,1]$ and $\zeta\in(0,1)$, there is a randomized algorithm
for consensus clustering with expected running time
$O_\varepsilon(n\log(2/\zeta))$.\footnote{The notation $O_\varepsilon(\cdot)$
hides a multiplicative factor depending only on $1/\varepsilon$.}
With probability at least $1-\zeta$, the algorithm returns a
$(1.21+\varepsilon)$-approximate median partition.
\end{restatable}

We next consider the online setting, where vertices arrive one at a time. Our algorithm matches the offline approximation guarantee while changing each vertex's cluster label only $O(\log n)$ times over the entire arrival sequence for fixed $\varepsilon$ and $\zeta$. At each arrival, it explicitly reports the new vertex's cluster label and any changes to previously reported labels.

\Needspace{8\baselineskip}
\begin{restatable}{theorem}{OnlineMain}
\label{on:loglog}
For every $\varepsilon\in(0,1]$ and $\zeta\in(0,1)$, there is a randomized online algorithm for consensus clustering with the following guarantee. For any oblivious sequence of $n\geq 2$ vertex arrivals, with probability at least $1-\zeta$, the algorithm maintains a $(1.21+\varepsilon)$-approximate median partition after every arrival. The worst-case recourse per vertex is $O(\varepsilon^{-3}\log n+\log(2/\zeta))$.
\end{restatable}

Finally, we consider the fully dynamic setting, where vertices may be inserted or deleted. Our algorithm maintains the same approximation guarantee as in the offline setting with polylogarithmic expected amortized update time for fixed $\varepsilon$ and $\zeta$. Further, in constant worst-case time, it can report the cluster label of an active vertex or determine whether two active vertices belong to the same cluster.

\Needspace{9\baselineskip}
\begin{restatable}{theorem}{DynamicMain}
\label{thm:dyn-band}
For every $\varepsilon\in(0,1)$ and $\zeta\in(0,1)$, there is a randomized fully dynamic algorithm for consensus clustering with the following guarantee. For any oblivious sequence of at most $\nupdate$ vertex insertions and deletions, with probability at least $1-\zeta$, the algorithm maintains a $(1.21+\varepsilon)$-approximate median partition of the active vertices after every update. Its expected amortized update time is $O_\varepsilon\!\left(\log^2\!\left(\frac{\nupdate+2}{\zeta}\right)\right)$.
The algorithm also answers label and same-cluster queries in $O(1)$ worst-case time.
\end{restatable}

\section{Preliminaries} \label{sec:preliminaries}

\paragraph{\texorpdfstring{\Clusterings}{Clusterings}.}
Given a vertex set $ V $ of size $ \card{V} = n $.
A \emph{\clustering} of $ V $ is a collection of nonempty, pairwise
disjoint subsets, called \emph{clusters}, whose union is that vertex set.
In a \clustering, two vertices are \emph{co-clustered} if they belong to
the same cluster, and \emph{separated} if they belong to different clusters.

For two \clusterings $ \cls{C}, \cls{P} $ of a set $ V $, their distance $ \dist{\cls{C}, \cls{P}}$ is the number of unordered pairs that are co-clustered in exactly one of $ \cls{C},\cls{P} $:
\begin{align}
    \dist{\cls{C}, \cls{P}} = \card{\{\{u,v\}\in\binom{V}{2}: u,v \text{ are co-clustered in exactly one of } \cls{C},\cls{P}\}}. \nonumber
\end{align}
We remark that this distance is a metric, enabling us to use the triangle inequality.
For any subset $ V'\subseteq V $, let $ \cls{C}|_{V'} $ denote the restriction of $ \cls{C} $ to $ V' $.

We work with a label-based representation of clustering, where each vertex is assigned the label of the cluster it belongs to. Thus, all vertices in the same cluster are assigned the same label, and vertices in different clusters are assigned different labels.
Given a label-based representation of a \clustering $\cls{C}$, let $\cls{C}(v)$ denote the label of vertex $v$ in $\cls{C}$, and let $\cls{C}_{\ell}$ denote the cluster of $\cls{C}$ with label $\ell$.

A label query to a vertex $ v $ and \clustering $ \cls{C} $ asks for the label of $ v $ in $ \cls{C} $.
A co-cluster query to a pair of vertices $ u,v $ and \clustering $ \cls{C} $ asks whether $ u $ and $ v $ are co-clustered in $ \cls{C} $.

\paragraph{Consensus Clustering Problem.}\label{par:consensus_clustering_} 
Given $ m $ \clusterings $ \inpcls{1}, \inpcls{2}, \dots, \inpcls{m} $ of a vertex set $ V $ as input, \emph{consensus clustering problem} seeks a \clustering $ \cls{C} $ of $ V $ that minimizes the \emph{cost} function
\begin{align}
    \cost(\cls{C}) = \dfrac{1}{m} \sum_{i=1}^{m} \dist{\cls{C}, \inpcls{i}} .\nonumber
\end{align}
Let $ \optcls  $ be an optimal solution and let $ \OPT = \cost(\optcls) $ be the optimal cost.
A clustering $ \cls{C} $ of $ V $ is $ \alpha $-approximation to $ \OPT $ if $ \cost_{V}(\cls{C}) \leq \alpha \OPT $.

The cost of a \clustering $ \cls{C} $ restricted to a subset $ V' \subseteq V $ is defined as $ \cost_{V'}(\cls{C}) = \dfrac{1}{m} \sum_{i=1}^{m} \dist{\cls{C}|_{V'}, \inpcls{i}|_{V'}} $.
We denote by $ \OPT_{V'} $ the optimal cost of the consensus clustering problem on the input \clusterings restricted to $ V' $.

For a pair of vertices $ e=\{u,v\} $, its weight $ \weight{e}= \weight{uv} := \frac{1}{m}\card{\{i:\inpcls{i}\text{ separates }e\}} $ is the fraction of input \clusterings that separate its $ u $ and $ v $.
We remark that $ \weight{uv} $ satisfies the triangle inequality.
That is, $ \weight{uv} \leq \weight{uw} + \weight{wv} $, for any three vertices $ u,v,w \in V $.
We abuse the notation and write $ \weight( A,B ) = \sum_{u\in A, v\in B} \weight{uv} $ for any two disjoint sets of vertices $ A,B \subseteq V $, and $ \weight(A) = \sum_{\{u,v\}\in\binom{A}{2}} \weight{uv} $ for any $ A \subseteq V $.
Let $ \weightminor{e} = 1 - \weight{e} $.
We also write $ \weightminor(A,B) = \sum_{u\in A, v\in B} \weightminor{uv} $ and $ \weightminor(A) = \sum_{\{u,v\}\in\binom{A}{2}} \weightminor{uv} $.

For any \clustering $ \cls{C} $, $ e = \{ u,v \} $ contributes $ \weight{e} $ to $ \cost(\cls{C}) $ if $ \cls{C} $ assigns its endpoints to the same cluster, and $ \weightminor{e} $ otherwise.
Let $ \mweight{e} = \min(\weight{e}, \weightminor{e}) $.
The sum $ \summweight = \sum_{e} \mweight{e} $ over all unordered pairs $ e $ is therefore a lower bound on the optimal cost $ \OPT $.

\subsection{Online and Dynamic Settings}\label{sub:online_and_dynamic_settings} 
\paragraph{Fully Dynamic Setting.}\label{par:fully_dynamic_setting} 
Initially, we start with an empty graph (empty vertex set).
At each update time $ t $, the adversary inserts a new vertex or removes an existing vertex.
When a vertex is inserted, it reveals all its labels in the input \clusterings.
The algorithm is only charged for each query it makes to read a label.
Each vertex gives constant-time access to its label in any input \clustering.


\paragraph{Online with Recourse Setting.}\label{par:online_with_recourse_setting_} 
Similar to the fully dynamic setting, the online algorithm starts with an empty vertex set.
Each update only inserts a new vertex.
As arrived vertices are never deleted, there are at most $ n $ updates.
Upon arrival, a vertex reveals all its labels in the input \clusterings.

At each update time $ t $, the algorithm maintains a \clustering solution $ \outcls{t} $, using the label-based representation.
The recourse of a vertex $ v $, $ \recourse{v} $, that arrives at time $ t $ is the number of times its label changes between two consecutive update times.
That is $ \recourse{v} = \sum_{t' > t} \idc{\outcls{t'}(v) \neq \outcls{t'-1}(v)} $.

In both the fully dynamic and online-with-recourse settings, we consider an \emph{oblivious adversary} that fixes the entire sequence of updates (unknown to the algorithm) in advance.

At each update time $ t $, an \emph{active set} $ V_t \subseteq V $ is the set of vertices that have arrived by time $ t $ and have not subsequently been deleted.
We denote by $ \OPT_t $ the optimal cost of the consensus clustering problem on the input \clusterings restricted to $ V_t $.
We write the cost of a \clustering $ \cls{C} $ as $ \cost_{t}(\cls{C}) $ instead of $ \cost_{V_{t}}(\cls{C}) $ for when $ V_t $ is clear from context.

\subsection{Computing and Maintaining Distances Between Two \clusterings.}\label{subsec:computing_and_maintaining_distances_between_two_clusterings} 

Let $ \cls{C} $ and $ \cls{P} $ be two \clusterings of the vertex set $ V $.
Their distance $ \dist{\cls{C},\cls{P}} $ can be computed in expected $ O(n) $ time, and maintained in $ O(1) $ expected amortized time per vertex insertion, vertex deletion, or change to one vertex's label in either \clustering.

To see that, we first express the distance between two \clusterings in terms of the numbers of co-clustered pairs.
In particular, let $ \ncocls{\cls{C}} $ and $ \ncocls{\cls{P}} $ count the unordered pairs of distinct vertices co-clustered in $ \cls{C} $ and in $ \cls{P} $, respectively, and let $ \ncocls{\cls{C},\cls{P}} $ count those co-clustered in both.
If the clusters of $ \cls{C} $ have sizes $ a_1,a_2,\dots,a_k $, then $ \ncocls{\cls{C}}=\sum_{i=1}^{k}\binom{a_i}{2} $.
The same formula holds for $ \ncocls{\cls{P}} $ using the cluster sizes in $ \cls{P} $.
To compute $ \ncocls{\cls{C},\cls{P}} $, consider a pair of labels $ (\clslabel_1,\clslabel_2) $.
Let $ c_{\clslabel_1,\clslabel_2} $ be the number of vertices with label $ \clslabel_1 $ in $ \cls{C} $ and label $ \clslabel_2 $ in $ \cls{P} $.
Then $ \ncocls{\cls{C},\cls{P}}=\sum_{\clslabel_1,\clslabel_2}\binom{c_{\clslabel_1,\clslabel_2}}{2} $.

A pair contributes to the distance $ \dist{\cls{C},\cls{P}} $ if and only if it is co-clustered in exactly one of the two \clusterings, so
\begin{align}
    \dist{\cls{C},\cls{P}}=\ncocls{\cls{C}}+\ncocls{\cls{P}}-2\ncocls{\cls{C},\cls{P}}.\nonumber
\end{align}
This relation enables us to compute and maintain the distance between two \clusterings efficiently.
\begin{lemma}\label{lem:maintain-clustering-distance}
    Let $ \cls{C} $ and $ \cls{P} $ be two \clusterings of the vertex set $ V $.
    \begin{enumerate}
        \item On $ \card{V} = n $ vertices, $ \dist{\cls{C},\cls{P}} $ can be computed in $ O(n) $ expected time.
        \item The distance $ \dist{\cls{C}|_{V_t},\cls{P}|_{V_t}} $ on the active set $ V_t $ can be maintained in $ O(1) $ expected amortized time per vertex insertion, vertex deletion, or change to one vertex's label in either \clustering.
    \end{enumerate}
\end{lemma}
\begin{proof}
    At each time $ t $, we maintain three dictionaries on the active vertices, keyed by the label in $ \cls{C}|_{V_t} $, the label in $ \cls{P}|_{V_t} $, and the pair of labels, respectively.
    The first two dictionaries store the current cluster sizes $ a_{\clslabel_1} $ and $ b_{\clslabel_2} $, and the third stores the size $ c_{\clslabel_1,\clslabel_2} $ of the intersection of the two clusters.
    All dictionaries are initially empty and are updated as vertices are inserted, deleted, or relabeled.

    We omit the subscript $ V_{t} $ as it is clear from context.

    When a vertex $ v $ with labels $ (\clslabel_1,\clslabel_2) $ is inserted, we add $ a_{\clslabel_1} $, $ b_{\clslabel_2} $, and $ c_{\clslabel_1,\clslabel_2} $ to $ \ncocls{\cls{C}} $, $ \ncocls{\cls{P}} $, and $ \ncocls{\cls{C},\cls{P}} $, respectively.
    We then increment the two cluster sizes $ a_{\clslabel_1} $ and $ b_{\clslabel_2} $ and their intersection size $ c_{\clslabel_1,\clslabel_2} $.
    When $ v $ is deleted, we decrement these sizes and subtract the resulting values from the corresponding pair counts.
    We remove any dictionary entry whose size becomes zero.
    When a label of $ v $ changes, we treat it as a deletion with old labels followed by an insertion with new labels.

    Each insertion or deletion changes one entry in each dictionary, so each update requires only a constant number of dictionary operations.
    We implement the dictionaries using dynamic perfect hashing~\cite{Dietzfelbinger1994}, which supports lookups in worst-case $ O(1) $ time and insertions and deletions in expected amortized $ O(1) $ time.
    Thus each update takes expected amortized $ O(1) $ time.

    The distance $ \dist{\cls{C},\cls{P}} $ is obtained by simulating the sequence of $ n $ insertions of the vertices in $ V $, which takes expected $ O(n) $ time.
\end{proof}

\subsection{Local-vs-Global Arguments}
\label{subsec:local.global}
We relate the cost of a \clustering on the full input (global) to its cost on a sample of $ k $ input \clusterings (local).
This connection allows us to focus on instances with $ k $ input \clusterings, where $ k $ is a constant depending only on the desired additive loss in the approximation ratio.

Let $ \sampleSet $ be a multiset of $ k $ input \clusterings sampled independently and uniformly with replacement from $ \{ \inpcls{1}, \inpcls{2}, \dots, \inpcls{m} \} $.
For any subset $ W \subseteq V $, and a \clustering $ \cls{C} $ of $ V $, $ \estcost_{W}(\cls{C}) $ approximates the cost of $ \cls{C} $ restricted to $ W $, estimated via $ \sampleSet $:
\begin{align}
    \estcost_{W}(\cls{C}) = \dfrac{1}{k} \sum_{\cls{P} \in \sampleSet} \dist{\cls{C}|_{W}, \cls{P}|_{W}} .\nonumber
\end{align}
The estimated weight $ \estweight{e} $ is the fraction of \clusterings in $ \sampleSet $ separating pair $ e $.
We also view $ \estcost $ and $ \estweight $ as the cost function and weight of a consensus clustering problem with the input instance $ \sampleSet $.
\begin{fact}\label{fact:triangle.inequality.with.cost}
    For any two \clusterings $ \cls{C} $, $ \cls{F} $: $ \dist{\cls{C}, \cls{F}} \leq \cost(\cls{C}) + \cost(\cls{F}) $, and $ \dist{\cls{C}, \cls{F}} \leq \estcost(\cls{C}) + \estcost(\cls{F}) $.
\end{fact}

For any $ \delta>0 $, let $ R(V):=\sum_{e\in\binom{V}{2}}\left(2\card{\estweight{e}-\weight{e}}-\delta\right)_{+} $, where $ (x)_{+}=\max\{x,0\} $.

The following lemma bounds the error in the estimated cost difference between two \clusterings.
\begin{lemma}\label{lem:sample-difference}
    For any subset $ W\subseteq V $ and any two \clusterings $ \cls{C} $ and $ \cls{F} $ of $ V $, we have
    \begin{align}
        \card{(\cost_W(\cls{C})-\cost_W(\cls{F}))-(\estcost_W(\cls{C})-\estcost_W(\cls{F}))} \le \delta\dist{\cls{C},\cls{F}}+R(V). \nonumber
    \end{align}
\end{lemma}
\begin{proof}
    We write $ \cls{C}(e) = 1 $ if $ e $ is separated in $ \cls{C} $, and $ \cls{C}(e) = 0 $ otherwise.
    Then $ \cost_{W}(\cls{C}) = \sum_{e\in \binom{W}{2}}\bigl[\cls{C}(e)(1-\weight{e}) + (1-\cls{C}(e))\weight{e}\bigr] $ and $ \estcost_{W}(\cls{C}) = \sum_{e\in \binom{W}{2}}\bigl[\cls{C}(e)(1-\estweight{e}) + (1-\cls{C}(e))\estweight{e}\bigr] $.
    It follows that
    \begin{align}
        \card{(\cost_W(\cls{C})-\cost_W(\cls{F}))-(\estcost_W(\cls{C})-\estcost_W(\cls{F}))}
        &= \card{
            \sum_{\substack{e\in\binom{W}{2}\\ \cls{C}(e)=1\\ \cls{F}(e)=0}} 2(\estweight{e}-\weight{e})
            + \sum_{\substack{e\in\binom{W}{2}\\ \cls{C}(e)=0\\ \cls{F}(e)=1}} 2(\weight{e}-\estweight{e})
        } \nonumber \\
        &\le \sum_{\substack{e\in\binom{W}{2}\\ \cls{C}(e)\ne\cls{F}(e)}} 2\card{\estweight{e}-\weight{e}} \nonumber \\
        &\le \sum_{e\in \binom{W}{2}} (2\card{\estweight{e} - \weight{e}} - \delta)_{+} + \sum_{\substack{e\in\binom{W}{2}\\ \cls{C}(e)\ne\cls{F}(e)}} \delta  \nonumber \\
        &\le R(V) + \delta \dist{\cls{C},\cls{F}}. \nonumber
    \end{align}
\end{proof}

\begin{lemma}\label{lem:expected.R.V.is.bounded}
    $ \expt{R(V)}\le\OPT_V/(k\delta) $.
\end{lemma}
\begin{proof}
    For each pair $ e $, $ \left(2\card{\estweight{e} - \weight{e}} - \delta\right)_{+} \le \frac{( \estweight{e}-\weight{e} )^{2}}{\delta} $.
    Moreover, $ \expt{( \estweight{e}-\weight{e} )^{2}} = \frac{\weight{e}(1-\weight{e})}{k} $.
    Therefore, by linearity of expectation,
    \begin{align}
        \expt{R(V)} = \sum_{e\in\binom{V}{2}} \expt{\left(2\card{\estweight{e} - \weight{e}} - \delta\right)_{+}} \le \sum_{e\in\binom{V}{2}} \frac{\weight{e}(1-\weight{e})}{k\delta} \le \frac{\OPT_V}{k\delta}. \nonumber
    \end{align}
\end{proof}

The next lemma gives a reduction from consensus clustering with an arbitrary number of input \clusterings to consensus clustering with a constant number of input \clusterings, with an arbitrarily small additive loss in the expected approximation ratio.
\begin{lemma}\label{lem:local.to.global}
    Let $ 1\le\gamma\le2 $ and $ 0<\tau\le1 $, and fix an integer $ k\ge25/\tau^2 $.
    Suppose there is an algorithm $ \localAlg $ with expected approximation ratio $ \gamma $ on every instance with $ k $ input \clusterings, and expected running time $ \runtime{n,k}[\localAlg] $.
    Then, there is an algorithm $ \globalAlg $ that, given any $ m $ \clusterings, for arbitrary $ m $, finds a \clustering $ \outcls $ with expected approximation ratio $ \approxFactor{1} = \gamma + \tau $, in expected time $ O(k+\runtime{n,k}[\localAlg]) $.
\end{lemma}
\begin{proof}
    Fix an optimal solution $ \optcls $ to the instance $ (\inpcls{1},\inpcls{2},\dots,\inpcls{m}) $, and let $ \OPT = \cost(\optcls) $ be its cost.

    Consider the following algorithm: sample $ k $ input \clusterings independently and uniformly with replacement to form a multiset $ \sampleSet $.
    Run $ \localAlg $ on $ \sampleSet $ to obtain a \clustering $ \outcls $.
    Output $ \outcls $.

    \noindent\textbf{Approximation Ratio.} We claim that $ \expt{\cost(\outcls)} \leq (\gamma + \tau) \OPT $.

    Let $ \estcost $ be the cost function on $ \sampleSet $ and let $ \est{\OPT} $ be its minimum.
    Conditional on $ \sampleSet $, the guarantee of $ \localAlg $ gives $ \expt{\estcost(\outcls) \mid \sampleSet} \leq \gamma\est{\OPT} \leq \gamma\estcost(\optcls) $.
    Since $ \optcls $ is fixed before sampling, $ \expt{\estcost(\optcls)}=\cost(\optcls)=\OPT $.
    Taking expectations therefore gives $ \expt{\estcost(\outcls)} = \expt{\expt{\estcost(\outcls)|\sampleSet}}\leq\gamma\OPT $.

    Fix $ \delta>0 $ and apply~\cref{lem:sample-difference} to the output $ \outcls $ and the fixed optimum $ \optcls $, we obtain
    \begin{align}
        (\cost(\outcls)- \cost(\optcls))-(\estcost(\outcls)-\estcost(\optcls)) \le \card{(\cost(\outcls)-\cost(\optcls))-(\estcost(\outcls)-\estcost(\optcls))} \leq \delta\dist{\outcls,\optcls}+R(V). \nonumber
    \end{align}
    Adding $ \estcost(\outcls)-\estcost(\optcls) $ to both sides gives $ \cost(\outcls)-\cost(\optcls) \leq \estcost(\outcls)-\estcost(\optcls)+\delta\dist{\outcls,\optcls}+R(V)$.

    Using~\cref{fact:triangle.inequality.with.cost} and the notation $ \OPT = \cost( \optcls ) $, we have
    \begin{align*}
        \cost(\outcls)
        &\leq \OPT+\estcost(\outcls)-\estcost(\optcls)
            +\delta\bigl(\estcost(\outcls)+\estcost(\optcls)\bigr)+R(V) \\
        &= \OPT+(1+\delta)\estcost(\outcls)-(1-\delta)\estcost(\optcls)+R(V).
    \end{align*}
    Taking expectations and using~\cref{lem:expected.R.V.is.bounded}, it follows that
    \begin{align}
        \expt{\cost(\outcls)}
        &\leq \OPT+(1+\delta)\expt{\estcost(\outcls)}-(1-\delta)\expt{\estcost(\optcls)}+\expt{R(V)} \nonumber \\
        &\leq \OPT+(1+\delta)\gamma\OPT-(1-\delta)\OPT+\frac{\OPT}{k\delta} \nonumber \\
        &= \left(\gamma+\delta(\gamma+1)+\frac{1}{k\delta}\right)\OPT. \nonumber
    \end{align}
    Set $ \delta=\tau/5 $.
    Since $ \gamma\leq 2 $, we have $ \delta(\gamma+1)\leq 3\tau/5 $, and since $ k\geq 25/\tau^2 $, we have $ 1/(k\delta)=5/(k\tau)\leq\tau/5 $.
    Thus $ \expt{\cost(\outcls)}\leq(\gamma+4\tau/5)\OPT\leq(\gamma+\tau)\OPT $, as claimed.

    \noindent\textbf{Running Time.} The algorithm draws $ k $ input indices in $ O(k) $ time and runs $ \localAlg $ once on the \clusterings accessed through those indices.
    The expected running time of $ \localAlg $ is $ \runtime{n,k}[\localAlg] $.
    Hence, the expected running time of the algorithm is $ O(k+\runtime{n,k}[\localAlg]) $.
\end{proof}

\paragraph{Boosting.}\label{par:boosting} 
We present standard techniques to amplify an expected approximation guarantee into one that holds with constant probability, at the cost of a small additive loss in the approximation ratio.
The idea is to run the algorithm multiple times and select the best solution among the candidates.
To ensure efficient running time, instead of computing the cost of each candidate on the entire input, we estimate its cost on an evaluation set $ \evaluationSet $, which is sampled once at the beginning of the algorithm, independently and uniformly at random from the input \clusterings.
The evaluation set is a multiset, and we treat each occurrence of a \clustering in it as distinct.
We remark that this evaluation set method was developed in~\cite{indyk1999sublinear, indyk2001high}.

\begin{lemma}\label{lem:select-simple}
    Suppose there is an algorithm $ \globalAlg $ for consensus clustering that achieves an expected approximation ratio of $ \approxFactor{1}\in[1,2] $ and has expected running time $ \runtime{n}[\globalAlg] $.
    Then, for any $ 0<\alpha\leq 1 $, there is an algorithm $ \globalAlg_{2/3} $ for consensus clustering that achieves an approximation ratio of $ \approxFactor{2}=\approxFactor{1}+\alpha $ with probability at least $ 2/3 $ and has expected running time
    \begin{align*}
        O\!\left(\frac{\runtime{n}[\globalAlg]}{\alpha}+\frac{n}{\alpha^3}\log\frac{2}{\alpha}\right).
    \end{align*}
\end{lemma}
\begin{proof}
    Set $ \delta=\min\{\alpha/6,1/12\} $ and $ T=\lceil(3/\delta)\ln(6)\rceil $.

    Consider the following algorithm $ \globalAlg_{2/3} $: sample an evaluation set $ \evaluationSet $ of $ \card{\evaluationSet}=\lceil 2\delta^{-2}\ln(12T^2)\rceil $ input \clusterings uniformly with replacement.
    Run $ \globalAlg $ independently $ T=\lceil(3/\delta)\ln(6)\rceil $ times, with each run producing a \emph{candidate} \clustering $ \cls{C} $.
    For each candidate $ \cls{C} $, compute its estimated cost
    \begin{align}
        \estcost(\cls{C})= \frac{1}{\card{\evaluationSet}}\sum_{\cls{P}\in\evaluationSet}\dist{\cls{C},\cls{P}} \nonumber
    \end{align}
    and return a candidate $ \outcls $ of minimum estimated cost.

    \noindent\textbf{Approximation Ratio.} We show that $ \cost(\outcls)\leq(\approxFactor{1}+\alpha)\OPT $ with probability at least $ 2/3 $.

    For a candidate $ \cls{C} $ produced by one run, the assumption gives $ \expt{\cost(\cls{C})}\leq\approxFactor{1}\OPT $.
    If $ \OPT=0 $, then since $ \cost(\cls{C}) $ is non-negative, it implies that $ \cost(\cls{C})=0 $ with probability $ 1 $.
    Assume henceforth that $ \OPT>0 $.
    By Markov's inequality, $ \Pr\!\left[\cost(\cls{C})>(\approxFactor{1}+\delta)\OPT\right] \leq \frac{\approxFactor{1}}{\approxFactor{1}+\delta} = 1-\frac{\delta}{\approxFactor{1}+\delta} \leq 1-\frac{\delta}{3} $.
    By independence, the probability that all $ T $ candidates satisfy $ \cost(\cls{C}) > (\approxFactor{1} + \delta)\OPT $ is at most $ (1-\delta/3)^T\leq e^{-\delta T/3}\le 1/6 $.

    Condition on the candidates, fix two distinct candidate \clusterings $ \cls{C} $ and $ \cls{F} $, and let $ D=\dist{\cls{C},\cls{F}} $.
    For a uniformly sampled input \clustering $ \cls{P} $, we have $ \expt{\dist{\cls{C},\cls{P}}-\dist{\cls{F},\cls{P}}}=\cost(\cls{C})-\cost(\cls{F}) $, and the triangle inequality gives $ \dist{\cls{C},\cls{P}}-\dist{\cls{F},\cls{P}}\in[-D,D] $.
    Applying Hoeffding's inequality to the estimate $ \estcost(\cls{C}) - \estcost(\cls{F}) $:
    \begin{align*}
        &\Pr\!\left(
            \card{(\estcost(\cls{C})-\estcost(\cls{F}))-(\cost(\cls{C})-\cost(\cls{F}))}>\delta D
        \right) \leq 2\exp\!\left(-\frac{2\card{\evaluationSet}(\delta D)^2}{(2D)^2}\right)
        = 2e^{-\card{\evaluationSet}\delta^2/2}
        \leq \frac{1}{6T^2}.
    \end{align*}
    By a union bound over at most $ \binom{T}{2} $ pairs of candidates, the probability that any pair $ \cls{C},\cls{F} $ satisfies $ \card{(\estcost(\cls{C})-\estcost(\cls{F}))-(\cost(\cls{C})-\cost(\cls{F}))}>\delta\dist{\cls{C},\cls{F}} $ is at most $ 1/6 $.

    Overall, with probability at least $ 1-1/6 - 1/6 = 2/3 $, both of the following statements hold.
    \begin{enumerate} \renewcommand{\labelenumi}{(\arabic{enumi})}
        \item There exists a candidate $ \cls{C}_{\star} $ such that $ \cost(\cls{C}_\star)\leq(\approxFactor{1}+\delta)\OPT $. \label{enu:good.candidate}
        \item For all pairs of candidates $ \cls{C} $ and $ \cls{F} $, $ \card{(\estcost(\cls{C})-\estcost(\cls{F}))-(\cost(\cls{C})-\cost(\cls{F}))}\leq\delta\dist{\cls{C},\cls{F}} $. \label{enu:good.estimates}
    \end{enumerate}
    On this event, for the output \clustering $ \outcls $, we have $ \cost(\outcls) \leq \delta \dist{\outcls,\cls{C}_\star} + \estcost(\outcls) - \estcost(\cls{C}_\star) + \cost(\cls{C}_\star) $.
    Using $ \estcost(\outcls) \leq \estcost(\cls{C}_{\star}) $ (since $ \outcls $ minimizes the estimated cost) and~\cref{fact:triangle.inequality.with.cost}, we obtain $ \cost(\outcls) \leq \frac{1+\delta}{1-\delta}\cost(\cls{C}_{\star}) $.

    Using~\ref{enu:good.candidate}, we have $ \cost(\outcls)\leq \frac{1+\delta}{1-\delta}(\approxFactor{1}+\delta)\OPT = \left(\approxFactor{1}+\delta\frac{2\approxFactor{1}+1+\delta}{1-\delta}\right)\OPT $.

    As $ \approxFactor{1}\leq 2 $ and $ \delta\leq 1/12 $, we have $ \delta(2\approxFactor{1}+1+\delta)/(1-\delta)\leq 6\delta\leq\alpha $, giving $ \cost(\outcls)\leq(\approxFactor{1}+\alpha)\OPT $.

    \noindent\textbf{Running Time.}
    Generating the candidates takes $ T\runtime{n}[\globalAlg] $ expected time, and estimating their costs requires $ T\card{\evaluationSet} $ distance computations, each taking $ O(n) $ expected time.
    Since $ T=O(1/\alpha) $ and $ \card{\evaluationSet}=O(\alpha^{-2}\log(2/\alpha)) $, the total expected running time is $ O\!\left(\runtime{n}[\globalAlg]/\alpha+(n/\alpha^3)\log(2/\alpha)\right) $.
\end{proof}

The following lemma shows how to amplify the approximation guarantee of $ \globalAlg_{2/3} $ from~\cref{lem:select-simple} by repeating the algorithm and comparing its outputs.
The amplified algorithm achieves the desired approximation with probability at least $ 1-\zeta $, at the cost of a small additive loss in the approximation ratio.
The expected running time is linear in $ n $ and in $ \log(1/\zeta) $.

\begin{lemma}\label{lem:offline-confidence}
    Suppose there is an algorithm $ \globalAlg_{2/3} $ for consensus clustering that achieves an approximation ratio of $ \gamma+\varepsilon/2 $ with probability at least $ 2/3 $ and has expected running time $ \runtime{n}[\globalAlg_{2/3}] $, where $ 1\leq\gamma\leq 2 $ and $ 0<\varepsilon\leq 1 $.
    Then, for any $ 0<\zeta<1 $, there is an algorithm $ \globalAlg_{1-\zeta} $ that achieves an approximation ratio of $ \gamma+\varepsilon $ with probability at least $ 1-\zeta $ and has expected running time
    \begin{align*}
        O\!\left(\left(\runtime{n}[\globalAlg_{2/3}]+\frac{n}{\varepsilon^2}\right)\log\frac{2}{\zeta}\right).
    \end{align*}
\end{lemma}
\begin{proof}
    Set $ \theta=\varepsilon/28 $, $ R=\lceil 2\theta^{-2}\ln 20\rceil $, and $ M=\lceil 32\ln(8/\zeta)\rceil $.

    Consider the following algorithm.
    \begin{center}
    \fbox{\begin{minipage}{\dimexpr\linewidth-2\fboxsep-2\fboxrule\relax}
    \textbf{Algorithm $ \globalAlg_{1-\zeta} $.}

    Repeat until a \clustering is output:
    \begin{list}{\textbullet}{\leftmargin=1.5em\itemsep=0.25em\topsep=0.35em\parsep=0pt}
        \item Run $ \globalAlg_{2/3} $ once to obtain a candidate \clustering $ \cls{C} $.
        \item Run $ \globalAlg_{2/3} $ another $ M $ times independently to obtain \clusterings $ \cls{F}_{1}, \cls{F}_{2}, \dots, \cls{F}_{M} $.
        \item Output $ \cls{C} $ if at least half of the following comparisons accept $ \cls{C} $:

        \>\>\>\>For each \clustering $ \cls{F}_{i} $, compute $ D=\dist{\cls{C},\cls{F}_{i}} $.
        \begin{list}{--}{\leftmargin=1.5em\itemsep=0.15em\topsep=0.15em\parsep=0pt}
            \item If $ D=0 $, accept $ \cls{C} $.
            \item Otherwise, draw a fresh evaluation set $ \evaluationSet $ of $ R $ input \clusterings independently and uniformly with replacement, and accept $ \cls{C} $ if
            \begin{align*}
                \frac{1}{R}\sum_{\cls{P}\in\evaluationSet}
                \frac{\dist{\cls{C},\cls{P}}-\dist{\cls{F}_i,\cls{P}}}{D}\leq\theta.
            \end{align*}
        \end{list}
    \end{list}
    \end{minipage}}
    \end{center}

    \noindent\textbf{Approximation Ratio.}

    \newcommand{\outputEvent}{\mathcal{A}}
    \newcommand{\badcand}{\mathcal{H}_{1}}
    \newcommand{\quantileEvent}{\mathcal{Q}}

    Let $ \outcls $ be the output of algorithm $ \globalAlg_{1-\zeta} $.
    We show that $ \cost(\outcls)\leq(\gamma+\varepsilon)\OPT $ with probability at least $ 1-\zeta $.

    We call each repetition of the comparison procedure a run.
    Let $ \outputEvent $ be the event that a run outputs its candidate $ \cls{C} $, and set $ H_0=(\gamma+\varepsilon/2)\OPT $ and $ H_1=(\gamma+\varepsilon)\OPT $.
    Let $ \badcand $ be the event that $ \cost(\cls{C})>H_1 $.
    We analyze the probability that the run accepts a candidate \clustering $ \cls{C} $ conditioned on $ \cost(\cls{C})>H_1 $ (\cref{lem:bad.candidate.pass}), and the probability that the run accepts a candidate \clustering $ \cls{C} $ (\cref{lem:general.candidate.pass}).

    We first bound the error in a single comparison.

    Let $ \cls{F} $ be a \clustering drawn from $ \globalAlg_{2/3} $ independently of $ \cls{C} $.
    For this comparison, condition on $ \cls{C} $ and $ \cls{F} $, and let $ D=\dist{\cls{C},\cls{F}} $.
    When $ D>0 $, for a uniformly sampled input \clustering $ \inpcls $, define $ X=(\dist{\cls{C},\inpcls}-\dist{\cls{F},\inpcls})/D $.
    By the definition of the cost, $ \expt{X}=(\cost(\cls{C})-\cost(\cls{F}))/D $, and by the triangle inequality, $ X\in[-1,1] $.
    Let $ \overline X=\frac{1}{R}\sum_{\inpcls\in\evaluationSet}(\dist{\cls{C},\inpcls}-\dist{\cls{F},\inpcls})/D $ be the average of the $ R $ independent normalized differences in this comparison.
    The one-sided Hoeffding bounds give
    \begin{align}
        \Pr\left(\overline X-\expt{X}\geq\theta\right)
        &\leq e^{-R\theta^2/2}\leq\frac1{20},\label{eq.Hoeffding.rightside}\\
        \Pr\left(\expt{X}-\overline X\geq\theta\right)
        &\leq e^{-R\theta^2/2}\leq\frac1{20} \label{eq.Hoeffding.leftside}.
    \end{align}

    \begin{lemma}\label{lem:bad.candidate.pass}
        For every candidate $ \cls{C} $ with $ \cost(\cls{C})>H_1 $, the conditional probability that the run accepts $ \cls{C} $ is at most $ \zeta/8 $.
    \end{lemma}
    \begin{proof}
        Fix a candidate $ \cls{C} $ with $ \cost(\cls{C})>H_1 $ and consider a comparison \clustering $ \cls{F} $ with $ \cost(\cls{F})\leq H_0 $.
        Then $ D>0 $ because the two costs differ.
        If $ \OPT>0 $, the bound $ D\leq\cost(\cls{C})+\cost(\cls{F}) $ from~\cref{fact:triangle.inequality.with.cost} gives
        \begin{align}
            \expt{X}
            &\geq\frac{\cost(\cls{C})-\cost(\cls{F})}{\cost(\cls{C})+\cost(\cls{F})}
            >\frac{H_1-H_0}{H_1+H_0}
            =\frac{\varepsilon}{4\gamma+3\varepsilon}
            \geq\frac{\varepsilon}{11}
            >2\theta.
            \nonumber
        \end{align}
        If $ \OPT=0 $, then $ \cost(\cls{F})=0<\cost(\cls{C}) $, so $ \expt{X}=\cost(\cls{C})/D\geq 1>2\theta $.
        In either case, $ \expt{X} \geq 2\theta $.
        A comparison between $ \cls{C} $ and $ \cls{F} $ accepts $ \cls{C} $ if $ \overline X\leq\theta \leq \expt{X} -\theta $.
        By~\eqref{eq.Hoeffding.leftside}, the acceptance probability is therefore at most $ 1/20 $ for every such $ \cls{F} $.

        Since the independent comparison \clustering satisfies $ \Pr(\cost(\cls{F})\leq H_0)\geq 2/3 $, we have
        \begin{align}
            \Pr\left(\text{comparison accepts }\cls{C}\mid \cls{C}\right)
            &\leq\Pr\left(\cost(\cls{F})>H_0\right)
                +\frac1{20}\Pr\left(\cost(\cls{F})\leq H_0\right)\\
            &\leq\frac13+\frac{2}{3}\cdot\frac1{20}
             =\frac{11}{30}<\frac38.
            \nonumber
        \end{align}
        Hence, conditional on $ \cls{C} $, the expected number of comparisons that accept $ \cls{C} $ is at most $ 3M/8 $.
        Recall that a run outputs its candidate $ \cls{C} $ if at least half of the comparisons accept it.
        Since the comparisons are independent conditional on $ \cls{C} $, Hoeffding's inequality gives
        \begin{align}
            \Pr\left(\outputEvent\mid\cls{C}\right)
            &\leq\exp\!\left(-2M\left(\frac12-\frac38\right)^2\right)
             =e^{-M/32}\leq\frac{\zeta}{8}.
            \nonumber
        \end{align}
    \end{proof}

    \begin{lemma}\label{lem:general.candidate.pass}
        Each run accepts its candidate with probability at least $ 1/8 $.
    \end{lemma}
    \begin{proof}
        Let $ q $ be the smallest value for which an output $ \cls{C} $ of $ \globalAlg_{2/3} $ satisfies $ \Pr\left(\cost(\cls{C})\leq q\right)\geq1/4 $.
        Then $ \Pr\left(\cost(\cls{C})<q\right)<1/4 $.

        Let $ \quantileEvent $ be the event that $ \cost(\cls{C})\leq q $, and fix a candidate satisfying this condition.
        Whenever $ \cost(\cls{F})\geq q $, we have $ \cost(\cls{C})\leq\cost(\cls{F}) $.
        If $ D>0 $, then $ \expt{X}\leq 0 $, so rejection requires $ \overline X-\expt{X}>\theta $ and has probability at most $ 1/20 $ by~\eqref{eq.Hoeffding.rightside}.
        If $ D=0 $, the comparison accepts with certainty.
        Thus each comparison accepts $ \cls{C} $ with probability at least
        \begin{align}
            \Pr\left(\cost(\cls{F})\geq q\right)\cdot\frac{19}{20}
            &\geq\frac34\cdot\frac{19}{20}
             =\frac{57}{80}>\frac58.
            \nonumber
        \end{align}
        Thus, conditional on $ \cls{C} $, the expected number of comparisons that accept $ \cls{C} $ is at least $ 5M/8 $.
        Since the comparisons are independent conditional on $ \cls{C} $, Hoeffding's inequality gives
        \begin{align}
            \Pr\left(\outputEvent^{\mathsf{c}}\mid\cls{C}\right)
            &\leq\exp\!\left(-2M\left(\frac58-\frac12\right)^2\right)
             =e^{-M/32}\leq\frac12.
            \nonumber
        \end{align}
        Since this bound holds for every $ \cls{C} $ with $ \cost(\cls{C})\leq q $, it follows that
        \begin{align}
            \Pr\left(\outputEvent\right)
            &\geq\Pr\left(\quantileEvent\right)\Pr\left(\outputEvent\mid\quantileEvent\right)
             \geq\frac14\left(1-\frac12\right)
             =\frac18.
            \nonumber
        \end{align}
    \end{proof}

    Let $ p=\Pr(\outputEvent) $ and denote by $ \cls{C}_j $ the candidate of the $ j $th run.
    Since the runs are independent, the probability of reaching run $ j $ is $ (1-p)^{j-1} $.
    \begin{align}
        \Pr\left(\cost(\outcls)>H_1\right)
        &= \sum_{j\geq 1}\Pr\left(\{\globalAlg_{1-\zeta}\text{ returns its candidate on run }j\}
            \cap\{\cost(\cls{C}_j)>H_1\}\right) \nonumber\\
        &= \sum_{j\geq 1}(1-p)^{j-1}\Pr\left(\outputEvent\cap\badcand\right) \nonumber\\
        &= \frac{\Pr\left(\outputEvent\cap\badcand\right)}{p} \nonumber\\
        &\leq \frac{\Pr(\badcand)\,\zeta/8}{p}
         \leq \frac{\zeta/8}{1/8}
         = \zeta. \nonumber
    \end{align}
    The first inequality follows from the bound for each candidate of cost greater than $ H_1 $ in~\cref{lem:bad.candidate.pass}, and the second uses $ p\geq 1/8 $ from~\cref{lem:general.candidate.pass}.

    \noindent\textbf{Running Time.}
    The expected number of runs is at most $ \sum_{j\geq 1}(7/8)^{j-1}=8 $.
    Each run uses $ M+1 $ independent calls to $ \globalAlg_{2/3} $ and at most $ M(1+2R) $ distance evaluations, each taking $ O(n) $ expected time.
    Since $ M=O(\log(2/\zeta)) $ and $ R=O(\varepsilon^{-2}) $, the algorithm uses $ O(\log(2/\zeta)) $ calls and $ O(\varepsilon^{-2}\log(2/\zeta)) $ distance evaluations in expectation, giving the stated running time.
\end{proof}

\section{Offline Consensus Clustering}
\label{sec:offline}
In this section, we present our near-linear-time offline algorithm for consensus clustering and prove the following theorem.

\OfflineMain*

We start with the following lemma, which gives an algorithm for a fixed odd
number \(k=O(1)\) of input \clusterings. We later extend this result to an
arbitrary number of inputs using sampling and boosting.

\begin{lemma}
\label{lem:offline-constant-inputs}
Given an odd number \(k=O(1)\) of input \clusterings of \(n\)
vertices and a tolerance \(0<\tol\le 1/8\), there is a randomized algorithm that returns a
\clustering \(\outcls\) satisfying
\[
    \expt{\cost(\outcls)}\le \left(\frac{601}{500}+\tol\right)\OPT.
\]
in expected time \(O_{k,\tol}(n)\).
\end{lemma}

We describe the offline algorithm for constant \(k\) in the next subsection and prove Lemma~\ref{lem:offline-constant-inputs} in
Subsection~\ref{subsec:offline-analysis}.

\subsection{Offline Algorithm for a Constant Number of Inputs}
\label{sec:size-bands}
Let \(\inpcls{1},\ldots,\inpcls{k}\) be the input \clusterings on \(V\).
We use the pair weights and the lower bound \(\summweight\le\OPT\)
from the preliminaries, with respect to these \(k\) inputs. A pair \(e\)
is \emph{positive} if \(\weight{e}<1/2\). Each input clustering assigns a cluster label to each vertex. Let
\(\clslabel(v)\) be the list of cluster labels of \(v\) in input order.
Two vertices have the same list exactly when they are co-clustered in
every input. For each list \(\ell\) that occurs, the corresponding
\emph{\atom{} set} consists of all vertices with that list:
\[
    \atomSet{\ell}=\{v\in V:\clslabel(v)=\ell\}.
\]
Let \(a_\ell=\card{\atomSet{\ell}}\) and let \(s_\ell\) be the size of
the largest input cluster containing \(\atomSet{\ell}\). A
\emph{positive neighbor} of \(\atomSet{\ell}\) is a vertex outside the
set that forms a positive pair with one of its members. Since all
members have the same list of labels, the vertex forms a positive
pair with every member. Set \(\theta=\tol/(64k^2) \le 1/512\) and \(c=\theta/(3k)\).
We now describe the algorithm.

\noindent\refstepcounter{algorithm}\label{alg:offline}%
\textbf{Algorithm~\thealgorithm.} Offline consensus clustering.
\par

\begin{enumerate}
   \item \textbf{Compute the \atom{} sets.}
Read the \(k\) input labels of each vertex and use hashing or radix sort
to compute the sets \(\atomSet{\ell}\) and their sizes \(a_\ell\).
For each list \(\ell\), look up the cluster size for each of its labels
in the corresponding input. Let \(s_\ell\) be the largest of these sizes.

\item \textbf{Form the \atom{} clusters.}
Select each \atom{} set satisfying \(s_\ell\le (1+\theta)a_\ell\).
For each selected set, form the \emph{\atom{} cluster} \(\atomCls{\ell}\)
consisting of \(\atomSet{\ell}\) and all its positive neighbors.
Lemma~\ref{lem:centers} shows that these clusters are disjoint.
Remove their vertices from further consideration.

\item \textbf{Group the remaining vertices by scale.}
The preceding step removes each \atom{} set in full or leaves it intact.
Indeed, vertices with the same input labels agree on whether they are
positive neighbors of any selected set. Set
\[
    Q=\left\lceil\frac{64k^2}{\tol}\right\rceil \ge 512,\qquad
    L=\left\lceil\frac{16k(\log_2 Q+4)}{\tol}\right\rceil,\qquad
    K=2^{L+2}.
\]
Draw a single \(j\) uniformly from \(\{0,\ldots,L-1\}\).
For each remaining \atom{} set \(\atomSet{\ell}\), let
\(r_\ell=\lfloor\log_2 s_\ell\rfloor\) and assign the set to
\(\group{b}\) with \(b=\lfloor(r_\ell+j)/L\rfloor\).

For each group \(\group{b}\), set \(q=bL-j\) and \(D_b=2^{q+L+1}\).
Every \(\atomSet{\ell}\) in the group satisfies \(q\le r_\ell<q+L\),
so \(s_\ell\le D_b\le K s_\ell\). After restricting the \(k\) input
\clusterings to \(\group{b}\), the largest cluster has at most
\(D = \min\{D_b,\card{\group{b}}\}\) vertices.

\item \textbf{Solve each group.}
Set \(\sigma=\tol c/(128K)\) and run \BandSeed{} on each nonempty
group with size bound \(D\). We describe \BandSeed{} below.
Return the \clustering \(\outcls\) consisting of the \atom{}
clusters and the clusters computed within the groups.
\end{enumerate}

We now describe \BandSeed{}. The procedure takes a group \(\group{b}\),
an upper bound \(D\) on the sizes of the input clusters restricted to
that group, and an error tolerance \(\sigma\). Algorithm~\ref{alg:offline}
sets \(\sigma\). The procedure chooses one of three rounding rules at random
and returns the resulting \clustering on \(\group{b}\).

\noindent\refstepcounter{algorithm}\label{alg:band-seed}%
\textbf{Algorithm~\thealgorithm.} \BandSeed{}.
\par

\begin{enumerate}
    \item \label{step:band-seed-lp} \textbf{Compute the cluster LP weights.}
    We use the cluster LP and cluster-based rounding for correlation
    clustering~\cite{CCLLNV2024,clusterLP25}. The cluster LP assigns a nonnegative weight \(z_S\) to each nonempty
    subset \(S\subseteq\group{b}\). For each pair \(u,v\) in the group,
    let \(x_{uv}=1-\sum_{S\supseteq\{u,v\}}z_S\) be its LP distance.
    The program is
    \[
    \begin{aligned}
        \text{minimize}\quad
          &\sum_{u<v}\bigl[\weight{uv}+(1-2\weight{uv})x_{uv}\bigr],\\
        \text{subject to}\quad
          &\sum_{S\ni u} z_S=1 &&\text{for every }u\in\group{b},\\
          &z_S\ge 0 &&\text{for every nonempty }S\subseteq\group{b}.
    \end{aligned}
    \]
    Any \clustering gives a feasible solution of the same cost by
    setting \(z_S=1\) on its clusters and \(z_S=0\) elsewhere. Apply Lemma~\ref{lem:band-packing} with size bound \(D\) and
    tolerance \(\sigma\) to obtain the LP weights.

    \item \textbf{Choose a rounding rule.}
    Set \(\alpha=601/500\). Choose and run one of the following rules with
    probabilities \(\alpha/2\), \(\alpha-1\), and \(2-3\alpha/2\),
    respectively.
    \begin{enumerate}
        \item \emph{Cluster-based rounding.}
    Use the cluster LP weights \(z_S\) computed in
    Step~\ref{step:band-seed-lp}. Give each set \(S\) with \(z_S>0\) an
    independent exponential priority of rate \(z_S\). Process the sets
    in increasing priority order, forming a cluster from the unassigned
    vertices of each set.

        \item \emph{Uniform input.}
        Choose one of the \(k\) input \clusterings uniformly and
        restrict it to \(\group{b}\).

        \item \emph{\Pivot{}.}
        Choose an unassigned vertex \(r\) uniformly at random. Form a
        cluster containing \(r\) and every other unassigned vertex \(v\)
        satisfying \(4\weight{rv}+x_{rv}<5/2\). Remove these vertices
        from the unassigned set and repeat until all vertices are assigned.
    \end{enumerate}
    Return the output of the chosen rule as \(\cls{C}_b\)
\end{enumerate}

\subsection{Analysis}
\label{subsec:offline-analysis}

Let \(R\) be the vertices left after forming the \atom{} clusters.
For a pair \(e\) and a \clustering \(\cls{C}\), let \(c_e(\cls{C})\)
be the cost of \(e\) in \(\cls{C}\). This is \(\weight{e}\) if
\(\cls{C}\) co-clusters its endpoints and \(\weightminor{e}\)
otherwise. Every pair either has an endpoint in an \atom{} cluster,
crosses two groups in \(R\), or lies within one group. Thus
\begin{align*}
    \cost(\outcls)
    &= \underbrace{\sum_{\substack{e\in\binom{V}{2}\\e\not\subseteq R}}
                    c_e(\outcls)}_{\PreClsCost}
    +\underbrace{\sum_{b<b'}
              \sum_{\substack{u\in\group{b}\\v\in\group{b'}}}
                   \weightminor{uv}}_{\GroupCost}
    +\underbrace{\sum_b\cost_{\group{b}}(\cls{C}_b)}_{\BandSeedCost}.
\end{align*}

Let \(\cls{S}^\star\) be an optimal \clustering for the \(k\) inputs. The same three
sets of pairs give
\begin{align*}
    \OPT
    &= \underbrace{\sum_{\substack{e\in\binom{V}{2}\\e\not\subseteq R}}
                    c_e(\cls{S}^\star)}_{\OPT_{\mathrm{atom}}}
+\underbrace{\sum_{b<b'}
              \sum_{\substack{u\in\group{b}\\v\in\group{b'}}}
                   c_{\{u,v\}}(\cls{S}^\star)}_{\OPT_{\mathrm{between}}}
    +\underbrace{\sum_b\cost_{\group{b}}(\cls{S}^\star)}
                 _{\OPT_{\mathrm{within}}}.
\end{align*}

We compare each output cost term with its corresponding term in
\(\OPT\) and bound the additive costs in terms of \(\summweight\).
We then combine the bounds to prove Lemma~\ref{lem:offline-constant-inputs}.

\subsubsection{Cost involving atom clusters}
The first term accounts for every pair with at least one endpoint in an
\atom{} cluster. We co-cluster such a pair if both endpoints are in the
same \atom{} cluster and separate it otherwise. The following lemma
establishes that the \atom{} clusters are disjoint.
\begin{lemma}
\label{lem:centers}
Each input cluster contains at most one selected \atom{} set.
Consequently, the \atom{} clusters are pairwise disjoint.
\end{lemma}

\begin{proof}
Suppose two distinct selected \atom{} sets \(\atomSet{\ell}\) and
\(\atomSet{\ell'}\) are contained in the same input cluster \(C\).
Since the sets are disjoint and \(\atomSet{\ell}\) is selected, we have
\[
    a_\ell+a_{\ell'}\le\card{C}\le s_\ell
    \le (1+\theta)a_\ell.
\]
Subtracting \(a_\ell\) gives \(a_{\ell'}\le\theta a_\ell\). Similarly we can show that \(a_\ell\le\theta a_{\ell'}\). Since \(0<\theta<1\), these two
inequalities yield a contradiction.

A vertex \(v\in\atomCls{\ell}\) either belongs to \(\atomSet{\ell}\)
or is a positive neighbor of that set. In either case, \(v\) is
co-clustered with the entire set in a strict majority of the inputs.
If \(v\) belonged to two \atom{} clusters, the two majorities would
overlap in at least one input. The cluster containing \(v\) in that
input would then contain both selected \atom{} sets, a contradiction.
\end{proof}

We now bound the increase in cost from separating each \atom{}
cluster from the rest of the vertices.
\begin{lemma}
\label{lem:atom-cluster-cost}
Cost involving \atom{} clusters satisfies
\[
    \sum_{\substack{e\in\binom{V}{2}\\e\not\subseteq R}}
        c_e(\outcls)
    \le \OPT_{\mathrm{atom}}+k^2\theta\summweight.
\]
\end{lemma}

\begin{proof}
Let \(\cls{S}'\) consist of all the \atom{} clusters together with
the restriction of \(\cls{S}^\star\) to \(R\). By
Lemma~\ref{lem:centers}, this is a \clustering of \(V\).
For each selected \(\atomSet{\ell}\), let
\(Y_\ell=\atomCls{\ell}\setminus\atomSet{\ell}\) and let \(C_i\) be the
cluster of \(\inpcls{i}\) containing \(\atomSet{\ell}\). Define
\[
    H_\ell=\left(\bigcup_{i=1}^k C_i\right)\setminus\atomSet{\ell}.
\]
Every vertex in \(Y_\ell\) shares a cluster with \(\atomSet{\ell}\)
in at least one input, so \(Y_\ell\subseteq H_\ell\). Each \(C_i\)
has at most \(s_\ell-a_\ell\le\theta a_\ell\) vertices outside
\(\atomSet{\ell}\). Thus
\[
    \card{H_\ell}\le k(s_\ell-a_\ell)\le k\theta a_\ell.
\]

The restriction to \(R\) preserves the cost of every pair within
\(R\). We consider the remaining pairs.

\begin{enumerate}
    \item \emph{Within one \atom{} cluster.}
    A pair in \(\atomCls{\ell}\) with an endpoint in \(\atomSet{\ell}\)
    is positive, so co-clustering it pays the cheaper cost. Joining
    two vertices in \(Y_\ell\) can increase the cost.

    \item \emph{Between two \atom{} clusters.}
    If one endpoint belongs to \(\atomSet{\ell}\), disjointness puts
    the other outside \(\atomCls{\ell}\). Since \(\atomCls{\ell}\)
    contains all positive neighbors of \(\atomSet{\ell}\), separation
    pays the cheaper cost. If both endpoints are added neighbors,
    separation can increase the cost.

    \item \emph{Between \(\atomSet{\ell}\) and \(R\).}
    Every vertex in \(R\) lies outside \(\atomCls{\ell}\), so
    separation again pays the cheaper cost.

    \item \emph{Between \(Y_\ell\) and \(R\).}
    Separation increases the cost if the pair is positive and was
    co-clustered in \(\cls{S}^\star\).
\end{enumerate}
Thus every pair whose cost increases has an endpoint in some
\(Y_\ell\), and both endpoints lie outside all selected \atom{} sets.
Fix \(y\in Y_\ell\). Let \(\Delta_y\) be the sum of the cost increases
over pairs \(\{y,v\}\) that cost more in \(\cls{S}'\) than in
\(\cls{S}^\star\). Consider any such pair.

\begin{itemize}
    \item If \(\cls{S}'\) co-clusters \(y\) and \(v\), then
    \(\cls{S}^\star\) separated them. Since \(v\) lies in
    \(\atomCls{\ell}\) and outside \(\atomSet{\ell}\), we have
    \(v\in Y_\ell\subseteq H_\ell\).

    \item If \(\cls{S}'\) separates \(y\) and \(v\), then
    \(\cls{S}^\star\) co-clustered them and the cost increases by
    \(1-2\weight{yv}>0\). Thus \(y\) and \(v\) share a cluster in a
    strict majority of the inputs. Since \(y\in Y_\ell\), it also
    shares a cluster with \(\atomSet{\ell}\) in a strict majority
    of the inputs. In an input common to these two majorities,
    \(v\) and \(\atomSet{\ell}\) both lie in \(y\)'s cluster.
    Since \(v\) lies outside \(\atomSet{\ell}\), it belongs to
    \(H_\ell\).
\end{itemize}
Every pair contributing to \(\Delta_y\) has its other endpoint in
\(H_\ell\). Each such endpoint gives at most one pair, and each pair
can increase the cost by at most \(1\). Hence
\[
    \Delta_y\le\card{H_\ell}\le k\theta a_\ell.
\]
Now consider the pairs between \(y\) and \(\atomSet{\ell}\).
For every \(u\in\atomSet{\ell}\), the pair \(\{u,y\}\) is positive,
so \(\mweight{uy}=\weight{uy}\). Since \(y\) lies outside
\(\atomSet{\ell}\), it differs from \(u\) in at least one input label.
Thus \(\mweight{uy}\ge 1/k\), giving
\[
    \sum_{u\in\atomSet{\ell}}\mweight{uy}\ge \frac{a_\ell}{k}.
\]
Hence
\[
    \Delta_y\le k\theta a_\ell
    = k^2\theta\cdot\frac{a_\ell}{k}
    \le k^2\theta\sum_{u\in\atomSet{\ell}}\mweight{uy}.
\]
Summing over all selected \(\ell\) and all \(y\in Y_\ell\) gives
\[
\begin{aligned}
    \cost(\cls{S}')-\OPT
    &\le \sum_{\ell\text{ selected}}\sum_{y\in Y_\ell}\Delta_y\\
    &\le k^2\theta
        \sum_{\ell\text{ selected}}\sum_{y\in Y_\ell}
        \sum_{u\in\atomSet{\ell}}\mweight{uy}.
\end{aligned}
\]
Since the \atom{} clusters are disjoint, each such pair appears
at most once. The sum of their minimum costs is therefore at most
\(\summweight\). Both \(\cls{S}'\) and \(\outcls\) contain every \atom{} cluster
as one of their clusters, so they agree on every pair with an
endpoint outside \(R\). Within \(R\), \(\cls{S}'\) agrees with
\(\cls{S}^\star\). Hence
\[
    \sum_{\substack{e\in\binom{V}{2}\\e\not\subseteq R}}
        c_e(\outcls)-\OPT_{\mathrm{atom}}
    = \cost(\cls{S}')-\OPT
    \le k^2\theta\summweight.
\]
\end{proof}
We will now prove a lemma that bounds the group sizes. 
\begin{lemma}
\label{lem:group-size-bounds} 
\[\sum_{u\in R}s_{\clslabel(u)}\le \frac{2\summweight}{c}\] Consequently, 
\[
    \sum_b \card{\group{b}}D_b\le \frac{2K\summweight}{c}.
\]
\end{lemma}

\begin{proof}
Fix \(u\in R\) and let \(\ell=\clslabel(u)\). Since \(u\) remains,
\(\atomSet{\ell}\) was unselected, so \(s_\ell>(1+\theta)a_\ell\).
Let \(C\) be an input cluster of size \(s_\ell\) containing
\(\atomSet{\ell}\). We have
\[
    \card{C\setminus\atomSet{\ell}}
    =s_\ell-a_\ell
    >s_\ell-\frac{s_\ell}{1+\theta}
    =\frac{\theta}{1+\theta}s_\ell
    \ge\frac{\theta}{2}s_\ell.
\]
Each vertex \(v\in C\setminus\atomSet{\ell}\) is co-clustered with
\(u\) in the input containing \(C\). Since \(v\) lies outside
\(\atomSet{\ell}\), it has a different label from \(u\) in at least
one other input. Thus both \(\weight{uv}\) and \(\weightminor{uv}\)
are at least \(1/k\), so \(\mweight{uv}\ge 1/k\). Counting these
\(s_\ell-a_\ell\) vertices gives
\[
    \sum_{v\in V\setminus\{u\}}\mweight{uv}
    \ge \frac{s_\ell-a_\ell}{k}
    \ge \frac{\theta}{2k}s_\ell
    \ge c\,s_{\clslabel(u)},
\]
where \(c=\theta/(3k)\).
Summing over \(u\in R\) gives
\[
    c\sum_{u\in R}s_{\clslabel(u)}
    \le \sum_{u\in R}\sum_{v\in V\setminus\{u\}}\mweight{uv}
    \le 2\summweight.
\]
The last inequality holds because each unordered pair is counted
once for each of its endpoints in \(R\). The groups partition \(R\), and \(D_b\le Ks_{\clslabel(u)}\) for each
\(u\in\group{b}\).
\[
\begin{aligned}
    \sum_b \card{\group{b}}D_b
    &= \sum_b \sum_{u\in\group{b}} D_b\\
    &\le K\sum_{u\in R}s_{\clslabel(u)}
    \le \frac{2K\summweight}{c}.
\end{aligned}
\]
\end{proof}

\subsubsection{Cost between groups}
We now bound the extra cost of splitting a \clustering of \(R\) along
the group boundaries.
\begin{lemma}
\label{lem:band-cuts}
The expected cost between the groups satisfies
\[
    \expt{\sum_{b<b'}
        \sum_{\substack{u\in\group{b}\\v\in\group{b'}}}\weightminor{uv}}
    \le \expt{\OPT_{\mathrm{between}}}+\frac{\tol\summweight}{8},
\]
where the expectation is over the shift.
\end{lemma}

\begin{proof}
Fix a \clustering of \(R\) before drawing the shift. Grouping can increase the cost only when it splits a co-clustered positive pair, and each increase is at
most \(1\). Vertices in the same \atom{} set stay in the same group.
If two vertices in distinct \atom{} sets share an input cluster,
some other input separates them, so their pair \(e\) satisfies
\(\mweight{e}\ge 1/k\). Consider a positive pair \(e\) in \(R\) between distinct \atom{} sets
\(\atomSet{\ell}\) and \(\atomSet{\ell'}\). We consider two cases.

\emph{Case 1.} Suppose \(s_\ell/s_{\ell'}\in[1/Q,Q]\).
Since \(r_\ell=\lfloor\log_2 s_\ell\rfloor\), we have
\[
    \lvert r_\ell-r_{\ell'}\rvert
    \le \left\lvert\log_2\frac{s_\ell}{s_{\ell'}}\right\rvert+1
    \le \log_2 Q+1.
\]
Assume without loss of generality that \(r_\ell\le r_{\ell'}\) and
let \(h=r_{\ell'}-r_\ell\). The position of \(r_\ell+j\) within its
group is \((r_\ell+j)\bmod L\), which is uniform on
\(\{0,\ldots,L-1\}\). The two scales lie in different groups exactly
when adding \(h\) to this position reaches or crosses the next
boundary. This happens with probability
\(\min\{1,h/L\}\le(\log_2 Q+1)/L\). Let \(E_1\) be the set of pairs in this case. Since each increase is
at most \(1\le k\mweight{e}\), the total expected increase is at most
\[
\begin{aligned}
    \sum_{e\in E_1}\Pr_j[e\text{ crosses groups}]\,k\mweight{e}
    &\le \frac{k(\log_2 Q+1)}{L}\sum_{e\in E_1}\mweight{e}\\
    &\le \frac{k(\log_2 Q+1)}{L}\summweight\\
    &\le \frac{\tol\summweight}{16}.
\end{aligned}
\]

\emph{Case 2.} Suppose \(s_\ell/s_{\ell'}\notin[1/Q,Q]\).
Let \(E_2\) be the set of positive pairs in this case. For \(u\in R\),
let \(N(u)\) be its positive neighbors \(v\in R\) with
\(s_{\clslabel(v)}<s_{\clslabel(u)}/Q\).
Each \(v\in N(u)\) shares some input cluster with \(u\).
Thus \(N(u)\) lies in the union of at most \(k\) input clusters,
each of size less than \(s_{\clslabel(u)}/Q\), giving
\(\card{N(u)}\le ks_{\clslabel(u)}/Q\).

If \(N(u)\) is nonempty, one of these input clusters contains the
\atom{} set of \(u\), so
\(a_{\clslabel(u)}<s_{\clslabel(u)}/Q\le s_{\clslabel(u)}/2\).
The largest input cluster containing \(u\) has
\(s_{\clslabel(u)}-a_{\clslabel(u)}\) vertices outside its \atom{} set,
each contributing at least \(1/k\) to the sum of pair weights incident
to \(u\). Hence
\[
    \card{N(u)}
    \le \frac{ks_{\clslabel(u)}}{Q}
    \le \frac{2k^2}{Q}\cdot
        \frac{s_{\clslabel(u)}-a_{\clslabel(u)}}{k}
    \le \frac{2k^2}{Q}\sum_{v\in V\setminus\{u\}}\mweight{uv}.
\]
The bound on \(\card{N(u)}\) also holds when \(N(u)\) is empty. Each
pair in \(E_2\) is counted at its endpoint with the larger size
parameter, so
\[
\begin{aligned}
    \card{E_2}
    &= \sum_{u\in R}\card{N(u)}\\
    &\le \frac{2k^2}{Q}
        \sum_{u\in R}\sum_{v\in V\setminus\{u\}}\mweight{uv}\\
    &\le \frac{4k^2}{Q}\summweight
    \le \frac{\tol\summweight}{16}.
\end{aligned}
\]
The double sum counts each unordered pair at most twice. Each split pair adds at most \(1\) to the cost, so the increase in
Case~2 is at most \(\card{E_2}\) for every shift. Apply the two case bounds to the restriction of \(\cls{S}^\star\)
to \(R\). Only the costs of pairs across groups can change, so
\[
\begin{aligned}
    &\expt{\sum_{b<b'}
        \sum_{\substack{u\in\group{b}\\v\in\group{b'}}}
            \weightminor{uv}-\OPT_{\mathrm{between}}}\\
    &= \expt{\sum_{b<b'}
        \sum_{\substack{u\in\group{b}\\v\in\group{b'}}}
            \bigl(\weightminor{uv}-c_{\{u,v\}}(\cls{S}^\star)\bigr)}\\
    &\le \frac{\tol\summweight}{16}+\frac{\tol\summweight}{16}
     = \frac{\tol\summweight}{8}.
\end{aligned}
\]
\end{proof}

\subsubsection{Cost within groups}
\label{subsec:cluster-lp}
We will now bound the cost of the \clustering returned by
Algorithm~\ref{alg:band-seed} for a group. Fix a group \(\group{b}\)
and let \(s=\card{\group{b}}\) and \(D=\min\{D_b,s\}\). All costs here
are with respect to the \(k\) inputs restricted to \(\group{b}\). Let \(\OPT_b\) be the optimal cost. Step~\ref{step:band-seed-lp} of Algorithm~\ref{alg:band-seed}
computes the LP weights using the following lemma. 

\begin{lemma}
\label{lem:band-packing}
For the fixed group \(\group{b}\), we can compute feasible cluster
LP weights \(z\) with objective value at most
\[
    \OPT_b+\frac{500\sigma}{601}sD
\]
in \(O_{k,\sigma}(s)\) expected time. The weights are multiples of
\(1/J\) for some positive integer \(J\) depending only on \(k,\sigma\).
The algorithm returns every set \(S\) with \(z_S>0\) as a vertex
list, together with its weight \(z_S\).
\end{lemma}
We defer the proof of Lemma~\ref{lem:band-packing} to Appendix~\ref{app:packing} to
keep the analysis focused. We now bound the expected cost of rounding
the LP solution within a group.
Let \(\mathrm{LP}_b(z)\) denote the objective value at \(z\) in
Step~\ref{step:band-seed-lp}, given by
\[
    \mathrm{LP}_b(z)
    = \sum_{\{u,v\}\in\binom{\group{b}}{2}}
        \bigl[\weight{uv}+(1-2\weight{uv})x_{uv}\bigr].
\]

\begin{lemma}
\label{lp:hybrid}
For any feasible LP weights \(z\), the rounding step of
Algorithm~\ref{alg:band-seed} returns \(\cls{C}_b\) satisfying
\[
    \expt{\cost_{\group{b}}(\cls{C}_b)}
    \le \frac{601}{500}\,\mathrm{LP}_b(z).
\]
\end{lemma}

\begin{proof}
Fix \(z\). In Step~2 of Algorithm~\ref{alg:band-seed}, \BandSeed{}
chooses one of three rounding rules at random. Let \(p_1=\alpha/2\),
\(p_2=\alpha-1\), and \(p_3=1-p_1-p_2\) be their respective
probabilities, where \(\alpha=601/500\). Fix a pair \(\{u,v\}\).

\emph{Rounding by priority~\cite{CCLLNV2024,clusterLP25}.}
The sets containing at least one endpoint have total weight
\(1+x_{uv}\), and those containing exactly one have total weight
\(2x_{uv}\). With exponential priorities, the pair is separated with probability
\(2x_{uv}/(1+x_{uv})\). Hence, the expected cost is
\[
    \weight{uv}\left(1-\frac{2x_{uv}}{1+x_{uv}}\right)
    +(1-\weight{uv})\frac{2x_{uv}}{1+x_{uv}}
    =\weight{uv}+(1-2\weight{uv})\frac{2x_{uv}}{1+x_{uv}}.
\]

\emph{Uniform input.}
A uniformly chosen input separates the pair with probability
\(\weight{uv}\), so its expected cost is
\(\weight{uv}(1-\weight{uv})+(1-\weight{uv})\weight{uv}=2\weight{uv}(1-\weight{uv})\).

\emph{\Pivot{}.}
For each pair \(\{u,v\}\), define
\[
\begin{aligned}
    F_{uv}
    &= \alpha\bigl[\weight{uv}+(1-2\weight{uv})x_{uv}\bigr]\\
    &\quad -p_1\left[\weight{uv}+
          (1-2\weight{uv})\frac{2x_{uv}}{1+x_{uv}}\right]
          -2p_2\weight{uv}(1-\weight{uv})\\
    &= p_3\weight{uv}+2p_2\weight{uv}^2
          +\alpha(1-2\weight{uv})\frac{x_{uv}^2}{1+x_{uv}}.
\end{aligned}
\]
Let \(\cls{C}_b^{(3)}\) be the output of \Pivot{}. Suppose for now that
\begin{equation}
\label{eq:band-pivot-bound}
    \expt{\cost_{\group{b}}(\cls{C}_b^{(3)})}
    \le \sum_{\{u,v\}\in\binom{\group{b}}{2}}\frac{F_{uv}}{p_3}.
\end{equation}
Now the expected cost of $\cls{C}_b$ is: 
\[
\begin{aligned}
    \expt{\cost_{\group{b}}(\cls{C}_b)}
    &= \sum_{\{u,v\}\in\binom{\group{b}}{2}}
        \Biggl[
        p_1\left(\weight{uv}
            +(1-2\weight{uv})\frac{2x_{uv}}{1+x_{uv}}\right)\\
    &\qquad\qquad {}+2p_2\weight{uv}(1-\weight{uv})
        \Biggr]
        +p_3\expt{\cost_{\group{b}}(\cls{C}_b^{(3)})}\\
    &\le \sum_{\{u,v\}\in\binom{\group{b}}{2}}
        \Biggl[
        p_1\left(\weight{uv}
            +(1-2\weight{uv})\frac{2x_{uv}}{1+x_{uv}}\right)\\
    &\qquad\qquad {}+2p_2\weight{uv}(1-\weight{uv})+F_{uv}
        \Biggr]\\
    &= \alpha\sum_{\{u,v\}\in\binom{\group{b}}{2}}
        \bigl[\weight{uv}+(1-2\weight{uv})x_{uv}\bigr]\\
    &= \alpha\,\mathrm{LP}_b(z).
\end{aligned}
\]
It remains to prove~\eqref{eq:band-pivot-bound}. Call a pair \(\{u,v\}\) \emph{LP-positive} if
\(4\weight{uv}+x_{uv}<5/2\) and \emph{LP-negative} otherwise. We use the following simplified restatement of the weighted \Pivot{}
bound of van Zuylen and Williamson~\cite[Theorem~3.1 and Remark~3.1]{vZWdet}.

Suppose \(F_{uv}\ge p_3\weight{uv}\) for every LP-positive pair
and \(F_{uv}\ge p_3(1-\weight{uv})\) for every LP-negative pair.
If every triangle with \(\{a,b\}\) and \(\{a,c\}\) LP-positive and
\(\{b,c\}\) LP-negative satisfies
\[
    F_{ab}+F_{ac}+F_{bc}
    \ge p_3\bigl[(1-\weight{ab})+(1-\weight{ac})+\weight{bc}\bigr],
\]
then \Pivot{} with uniform random pivots returns \(\cls{C}_b^{(3)}\)
with
\[
    \expt{\cost_{\group{b}}(\cls{C}_b^{(3)})}
    \le \sum_{\{u,v\}\in\binom{\group{b}}{2}}\frac{F_{uv}}{p_3}.
\]
We first verify the pair condition. Let \(y_{uv}=x_{uv}^2/(1+x_{uv})\).

\begin{itemize}
    \item \emph{LP-positive pairs.} We have
    \[
        F_{uv}-p_3\weight{uv}
        =2p_2\weight{uv}^2+\alpha(1-2\weight{uv})y_{uv}.
    \]
    Both terms are nonnegative when \(\weight{uv}\le 1/2\).
    If \(\weight{uv}>1/2\), the LP-positive condition gives
    \(x_{uv}<1/2\), so \(y_{uv}\le 1/6\). Using
    \(2\weight{uv}-1\le\weight{uv}^2\), we get
    \[
        F_{uv}-p_3\weight{uv}
        \ge 2p_2\weight{uv}^2-\frac{\alpha}{6}(2\weight{uv}-1)
        \ge (2p_2-\alpha/6)\weight{uv}^2\ge 0.
    \]

    \item \emph{LP-negative pairs.} We have
    \[
        F_{uv}-p_3(1-\weight{uv})
        =2p_2\weight{uv}^2+(1-2\weight{uv})(\alpha y_{uv}-p_3).
    \]
    If \(\weight{uv}\le 1/2\), the LP-negative condition gives
    \(x_{uv}\ge 1/2\). Then \(\alpha y_{uv}\ge\alpha/6\ge p_3\),
    so both terms are nonnegative. If \(\weight{uv}>1/2\), then
    \(x_{uv}\le 1\) gives \(\alpha y_{uv}-p_3\le\alpha/2-p_3=2p_2\).
    Since \(1-2\weight{uv}<0\), we get
    \[
        F_{uv}-p_3(1-\weight{uv})
        \ge 2p_2\weight{uv}^2-2p_2(2\weight{uv}-1)
        =2p_2(1-\weight{uv})^2\ge 0.
    \]
\end{itemize}
For the triangle condition, we have verified the following term 
\[
    F_{ab}+F_{ac}+F_{bc}
    \ge p_3\bigl[(1-\weight{ab})+(1-\weight{ac})+\weight{bc}\bigr],
\]
by interval branch-and-bound~\cite[Section~11.2.1]{MooreKearfottCloud2009}.
The verifier and reproduction instructions are available at
\url{https://github.com/skazgor/CC_Certificate}.
The weighted \Pivot{} bound now gives~\eqref{eq:band-pivot-bound}.
\end{proof}

We now bound the expected cost and running time of \BandSeed{} on a group.
\begin{lemma}
\label{band:linear-seed}
For the fixed group \(\group{b}\), \BandSeed{} returns an explicit
\clustering \(\cls{C}_b\) in \(O_{k,\sigma}(s)\) expected time, with
\[
    \expt{\cost_{\group{b}}(\cls{C}_b)}
    \le \frac{601}{500}\,\OPT_b
       + \sigma sD.
\]
\end{lemma}

\begin{proof}
By Lemmas~\ref{lem:band-packing} and~\ref{lp:hybrid}, we have
\[
\begin{aligned}
    \expt{\cost_{\group{b}}(\cls{C}_b)}
    &\le \frac{601}{500}
        \left(\OPT_b
              + \frac{500\sigma}{601}sD\right) \\
    &= \frac{601}{500}\,\OPT_b
       + \sigma sD.
\end{aligned}
\]
\emph{Running time.}
By Lemma~\ref{lem:band-packing}, the LP step takes \(O_{k,\sigma}(s)\) expected time and returns weights that are multiples of \(1/J\). The weights of the sets containing each vertex sum to one, so each vertex belongs to at most \(J\) positive-weight sets.

For cluster-based rounding, group the sets by their positive weight \(z_S\). Choose a class with probability proportional to its weight times its remaining size, then choose and remove a
uniform set from that class. By the memoryless property, this
samples the exponential priority order. There are at most \(J\)
classes and \(Js\) vertex--set memberships, so generating the
order and assigning vertices take \(O_{k,\sigma}(s)\) expected
time.

For \Pivot{}, give each vertex a key of weight \(4/k\) for each
input, indexed by the input index and the vertex's cluster label.
Use a separate key of weight \(z_S\) for each positive-weight
set \(S\) containing the vertex. The common keys of \(u,v\) have
total weight \(4(1-\weight{uv})+(1-x_{uv})\), which exceeds
\(5/2\) exactly when \(\{u,v\}\) is LP-positive. Place each vertex on a list for every subset of its keys with
total weight greater than \(5/2\). Scanning the pivot's lists
finds exactly the pivot and its unassigned LP-positive neighbors,
since sharing a qualifying subset is equivalent to the common
keys having weight greater than \(5/2\). Collect each vertex once
and delete all its list entries using stored locations. An array
with swap deletions supports uniform pivot selection and deletion
in constant time per operation.

Each vertex has at most \(k+J\) keys, so there are at most
\(s2^{k+J}\) list entries. Every scanned entry is deleted in the
same round. With hashing for the subset indices, \Pivot{} and
hence \BandSeed{} take \(O_{k,\sigma}(s)\) expected time.
\end{proof}

\paragraph{Combining the three costs.}
The next lemma combines all three cost bounds. 

\begin{lemma}
\label{lem:combine-bands}
Let \(1\le\alpha\le 2\). Suppose that for every shift \(j\) and
every group \(\group{b}\),
\[
    \expt{\cost_{\group{b}}(\cls{C}_b)\mid j}
    \le \alpha\OPT_b+\xi_b,
\]
where the \(\xi_b\) may depend on \(j\) and satisfy
\(\sum_b\xi_b\le\tol\summweight/8\). Then
\[
    \expt{\cost(\outcls)}\le(\alpha+\tol)\OPT.
\]
\end{lemma}

\begin{proof}
Fix a shift \(j\). Let \(\OPT_j^{\mathrm{res}}\) be the minimum
cost among \clusterings that contain the \atom{} clusters and keep
the groups separate. The first two cost terms are fixed for this
shift, and each group can be optimized independently. Thus
\[
    \OPT_j^{\mathrm{res}}
    = \sum_{\substack{e\in\binom{V}{2}\\e\not\subseteq R}} c_e(\outcls)
    + \sum_{b<b'}\sum_{\substack{u\in\group{b}\\v\in\group{b'}}}
        \weightminor{uv}
    + \sum_b\OPT_b.
\]
By the assumed group bounds,
\[
\begin{aligned}
    \expt{\cost(\outcls)\mid j}
    &\le \OPT_j^{\mathrm{res}}+(\alpha-1)\sum_b\OPT_b+\sum_b\xi_b\\
    &\le \alpha\OPT_j^{\mathrm{res}}+\frac{\tol\summweight}{8},
\end{aligned}
\]
where we used \(\sum_b\OPT_b\le\OPT_j^{\mathrm{res}}\) and
\(\alpha\ge 1\).
The restriction of \(\cls{S}^\star\) to each group is a feasible
\clustering of that group, so
\[
    \sum_b\OPT_b
    \le \sum_b\cost_{\group{b}}(\cls{S}^\star)
    = \OPT_{\mathrm{within}}.
\]
Using this inequality for the third cost term and
Lemmas~\ref{lem:atom-cluster-cost} and~\ref{lem:band-cuts} for the
first two, we obtain
\[
\begin{aligned}
    \expt{\OPT_j^{\mathrm{res}}}
    &\le \expt{\OPT_{\mathrm{atom}}+\OPT_{\mathrm{between}}
        +\OPT_{\mathrm{within}}}
        +\left(k^2\theta+\frac{\tol}{8}\right)\summweight\\
    &= \OPT+\left(k^2\theta+\frac{\tol}{8}\right)\summweight.
\end{aligned}
\]
Averaging the conditional cost bound over \(j\) gives
\[
\begin{aligned}
    \expt{\cost(\outcls)}
    &\le \alpha\OPT+
        \left[\alpha\left(k^2\theta+\frac{\tol}{8}\right)
        +\frac{\tol}{8}\right]\summweight\\
    &\le \alpha\OPT+\frac{13\tol}{32}\summweight
    \le (\alpha+\tol)\OPT.
\end{aligned}
\]
Here we used \(k^2\theta=\tol/64\), \(\alpha\le 2\), and
\(\summweight\le\OPT\).
\end{proof}
We now complete the analysis of Algorithm~\ref{alg:offline} for
a fixed number of inputs.

\begin{proof}[Proof of Lemma~\ref{lem:offline-constant-inputs}]
Let \(\alpha=601/500\) and take \(\sigma=\tol c/(128K)\) as in
Algorithm~\ref{alg:offline}. For a fixed shift \(j\), apply
Lemma~\ref{band:linear-seed} to each group \(\group{b}\) with
\(D=\min\{D_b,\card{\group{b}}\}\). Since \(D\le D_b\), we have
\[
    \expt{\cost_{\group{b}}(\cls{C}_b)\mid j}
    \le \alpha\OPT_b+\sigma\card{\group{b}}D_b.
\]
By Lemma~\ref{lem:group-size-bounds}, the additive errors satisfy
\[
    \sum_b \sigma\card{\group{b}}D_b
    \le \frac{2\sigma K}{c}\summweight
    = \frac{\tol}{64}\summweight
    \le \frac{\tol}{8}\summweight.
\]
Lemma~\ref{lem:combine-bands} therefore gives
\(\expt{\cost(\outcls)}\le (601/500+\tol)\OPT\).

\emph{Running time.}
Hashing the lists of labels gives the \atom{} sets and their sizes.
Hashing the labels in each input gives the input-cluster sizes.
These computations take \(O_k(n)\) expected time.
By Lemma~\ref{lem:centers}, each input cluster contains at most
one selected \atom{} set, which we store in its record. A vertex
in an \atom{} cluster shares an input cluster with the selected
set. Thus each vertex checks at most \(k\) candidates, using
\(k\) label comparisons per candidate. This takes \(O(k^2n)\)
time in total.

Tabulating \(\lfloor\log_2 h\rfloor\) for \(1\le h\le n\) takes
\(O(n)\) time, and forming the groups takes \(O_k(n)\) expected
time. The groups are disjoint, so Lemma~\ref{band:linear-seed}
gives \(O_{k,\sigma}(n)\) expected time for all group calls.
Since \(\sigma\) depends only on \(k,\tol\), the total expected
running time is \(O_{k,\tol}(n)\).
\end{proof}

We now extend the guarantee to an arbitrary number of input
\clusterings using sampling and boosting.

\begin{proof}[Proof of Theorem~\ref{off:linear}]
Set \(\alpha=601/500\) and \(\tol=\varepsilon/8\), and let \(k\)
be the least odd integer at least \(25/\tol^2\). By
Lemma~\ref{lem:offline-constant-inputs}, the solver on \(k\) inputs
has approximation ratio \(\alpha+\tol\) in expectation and runs in
\(O_{k,\tol}(n)\) expected time.

Draw a sample \(\sampleSet\) of \(k\) input indices independently
and uniformly with replacement, and run the solver on the sampled
inputs. Lemma~\ref{lem:local.to.global}, with transfer tolerance
\(\tol\), bounds the expected approximation ratio on the original
inputs by \(\alpha+2\tol=\alpha+\varepsilon/4\). Generating a
candidate takes \(O_\varepsilon(n)\) expected time, since \(k\)
and \(\tol\) depend only on \(\varepsilon\).

Apply Lemma~\ref{lem:select-simple} with additive slack
\(\varepsilon/4\). It uses a separate evaluation sample to choose
among independently generated candidates, giving a
\((\alpha+\varepsilon/2)\)-approximation with probability at
least \(2/3\) in \(O_\varepsilon(n)\) expected time.
Lemma~\ref{lem:offline-confidence} then gives a
\((\alpha+\varepsilon)\)-approximation with probability at least
\(1-\zeta\) in \(O_\varepsilon(n\log(2/\zeta))\) expected time.
Since \(\alpha<1.21\), this gives the claimed approximation bound.
Taking the internal \(\varepsilon=1/125\) gives
\(\alpha+1/125=1.21\) in \(O(n\log(2/\zeta))\) expected time.
\end{proof}

\section{Online Consensus Clustering}
\label{joint:section}
In this section, we study the problem of online consensus clustering. In particular, we achieve a competitive ratio of $(1.21 + \varepsilon)$ with high probability and $O(\log n)$ worst-case recourse for each vertex. More specifically, we state the result in the following theorem.
\OnlineMain*

In the following subsections, we aim to prove \cref{on:loglog}.
In \cref{sec:algorithms-online}, we describe the online algorithm, and
in \cref{sec:analysis-online}, we analyze its competitive ratio and
recourse and thus complete the proof of \cref{on:loglog}.
Throughout the randomized analysis, the arrival sequence is fixed by
an oblivious adversary. We use the parameter regime
$0<\varepsilon\le1$ and $0<\zeta<1$ specified in the introduction,
and assume that an upper bound $n\ge2$ on the number of arrivals is
known in advance. A separate deterministic extension for adaptive
arrivals is given in \cref{det:section}.

\subsection{Online Algorithm}
\label{sec:algorithms-online}

In this section, we describe the online algorithm for consensus clustering.
Recall that the input consists of a sequence of at most $n$ vertices,
arriving one at a time, with access to each arriving vertex's labels in
$m$ fixed input clusterings $\cls{P}_1,\ldots, \cls{P}_m$. The algorithm is also
given an upper bound $n\ge2$ on the number of arrivals, an accuracy
parameter $0<\varepsilon\le1$, and a failure probability $0<\zeta<1$.
For each time $t$, let $V_t$ be the set of arrived vertices, with
$V_0=\varnothing$, and write $f_t(\cls{C})=f_{V_t}(\cls{C})$ for the cost of a
clustering $\cls{C}$ on the original inputs. As in \cref{sec:preliminaries},
$\OPT_t$ denotes the minimum possible cost on $V_t$.

The desired output after each arrival is a clustering $\outcls{t}$ of $V_t$,
represented by cluster labels, such that
$f_t(\outcls{t})\le(1.21+\varepsilon)\OPT_t$ simultaneously for all $t$
with probability at least $1-\zeta$. The algorithm reports the new
vertex's label and every change to an earlier vertex's label, with at
most $O(\varepsilon^{-3}\log n+\log(2/\zeta))$ changes per vertex
on every execution. A \emph{label query} returns the published label
of a vertex, and a \emph{same-cluster query} determines whether two
vertices have the same published label. We achieve this through the
following three components.

\begin{enumerate}
\item \textbf{Creating the copies.}
Set $\delta=\varepsilon/100$, $\gamma=601/500$, and
$h=\log(n+2)$. Let $k$ be the least odd integer at least
$52\delta^{-2}$. For a sufficiently large absolute constant $c_{\mathrm{samp}}$,
define
\[
 b=3+\left\lceil\frac{\log(1+8n^2)}{\log(1+\delta)}\right\rceil,
 \qquad
 T=\left\lceil c_{\mathrm{samp}}\log\frac{16b}{\zeta}\right\rceil.
\]
Before the first vertex arrives, create $T$ copies of the
candidate-maintenance procedure. For each $j\in\{1,\ldots,T\}$,
sample $k$ indices $I_{j,1},\ldots,I_{j,k}$ independently and
uniformly from $\{1,\ldots,m\}$, with replacement, and write
$\inpcls{j,a}=\inpcls{I_{j,a}}$ for $a\in\{1,\ldots,k\}$.
Denote the resulting multiset of input clusterings by $\sampleSet_j$;
repeated indices contribute repeated members. Copy $j$ uses these sampled input clusterings to maintain a candidate
consensus clustering, denoted by $\outcls{t}^{(j)}$ whenever the candidate
contains all vertices of $V_t$. The samples of different copies
are independent, and each sample remains fixed throughout the
algorithm, including across rebuilds. Initially,
$\outcls{0}^{(j)}=\varnothing$ for every copy.

Recall that, for two clusterings $\cls{C}$ and $\cls{P}$ on the same vertex set,
$d(\cls{C}, \cls{P})$ is the number of unordered vertex pairs on which their
co-clustering decisions differ. Writing $\cls{P}|_{V_t}$ for the
restriction of $\cls{P}$ to $V_t$, the cost of a clustering $\cls{C}$ on
copy $j$'s sample is
\[
 \widehat f_t^{(j)}(\cls{C})=\frac1k\sum_{a=1}^k d(\cls{C},\inpcls{j,a}|_{V_t}).
\]

\item \textbf{Determining whether to extend or rebuild.}
For an unordered pair $e=\{u,v\}$ of arrived vertices, define
\[
 \widehat d_e^{(j)}=\frac1k
 \left|\left\{a\in\{1,\ldots,k\}:
              \inpcls{j,a}\text{ separates }u\text{ and }v\right\}\right|.
\]
Thus, $\widehat d_e^{(j)}$ is the fraction of copy $j$'s sampled input
clusterings that separate the endpoints of $e$. Define
\[
 \widehat p_e^{(j)}=\min\{\widehat d_e^{(j)},1-\widehat d_e^{(j)}\},\qquad
 \widehat B_{t}^{(j)}=\sum_{e\in\binom{V_t}{2}}\widehat p_e^{(j)},\qquad
 D_{t}^{(j)}=\sum_{e\in\binom{V_t}{2}}\widehat d_e^{(j)}(1-\widehat d_e^{(j)}).
\]
The quantity $\widehat p_e^{(j)}$ is the minimum sampled contribution of pair
$e$, obtained by following the sampled majority decision.
Consequently, $\widehat B_{t}^{(j)}$ sums these unavoidable pairwise costs and
lower-bounds the optimum on the sample. We call $D_{t}^{(j)}$ the
\emph{disagreement value} of copy $j$. It measures disagreement
among the sampled input clusterings on $V_t$, independently of
the candidate clustering, and satisfies
\[
 \frac12 \widehat B_{t}^{(j)}\le D_{t}^{(j)}\le \widehat B_{t}^{(j)}.
\]

A copy is \emph{active} when it is permitted to extend its candidate
in the current rebuilding interval; otherwise it is \emph{inactive}.
A \emph{rebuild} replaces every copy's candidate on the current
vertex set and begins a new rebuilding interval. Let $s$ be the
most recent rebuilding time, with $s=0$ initially. All copies are
active immediately after initialization or a rebuild.

At each arrival $t$, first update $D_{t}^{(j)}$ for every copy,
including copies that are already inactive. An active copy $j$
remains active while its applicable condition holds:
\[
 \begin{cases}
 D_{t}^{(j)}<1/4,&D_{s}^{(j)}<1/4,\\[2pt]
 D_{t}^{(j)}\le(1+\delta/(18k))D_{s}^{(j)},&D_{s}^{(j)}\ge1/4.
 \end{cases}
\]
If this condition is violated, mark the copy inactive. An inactive
copy receives no further vertex assignments and cannot be selected
as the output until the next rebuild.

Set $q=\lceil T/200\rceil$. If at least $q$ copies are inactive,
rebuild every candidate on $V_t$, including the newly arrived vertex,
set $s=t$, and mark every copy active. Otherwise, extend each active
candidate to include the arriving vertex while preserving the labels
of all earlier vertices. These operations take place before the
output at time $t$ is published. The procedures for rebuilding and
extending a candidate clustering are described below.

\item \textbf{Estimating costs and selecting the output.}
The original consensus cost of a clustering $\cls{C}$ of $V_t$ is
\[
 f_t(\cls{C})=\frac1m\sum_{i=1}^m d(\cls{C},\inpcls{i}|_{V_t}).
\]
To estimate candidate costs, sample $L$ additional collections of
input clusterings before the first arrival, where
\[
 L=4\left\lceil c_{\mathrm{samp}}\delta^{-1}\log\frac{16b}{\zeta}\right\rceil,
 \qquad g=\lceil128\delta^{-3}\rceil,\qquad r=L/4.
\]
Each collection contains $g$ input clusterings sampled independently
and uniformly with replacement. All $Lg$ indices are mutually
independent and independent of the copy samples and the randomness
used to construct candidates. The collections remain fixed and are
shared by all copies. For collection $a$, denote the sampled indices
by $J_{a,1},\ldots,J_{a,g}$ and the corresponding multiset of input
clusterings by $\evaluationSet_a$. Its estimate of the cost of
$\cls{C}$ is
\[
 \widehat f_{a,t}(\cls{C})
 =\frac1g\sum_{i=1}^g d(\cls{C},\inpcls{J_{a,i}}|_{V_t}).
\]
Define the \emph{cost estimate} $G_t(\cls{C})$ to be the average of the
$r$ smallest collection estimates:
\[
 G_t(\cls{C})=
 \min_{\substack{S\subseteq\{1,\ldots,L\}\\|S|=r}}
 \frac1r\sum_{a\in S}\widehat f_{a,t}(\cls{C}).
\]

Initialize the \emph{history score} of each copy to $H_{0}^{(j)}=0$.
After rebuilding or extending the candidates at time $t$, update
\[
 H_{t}^{(j)}=
 \begin{cases}
 \max\{H_{t-1}^{(j)},G_t(\outcls{t}^{(j)})\},&j\text{ is active at time }t,\\
 H_{t-1}^{(j)},&j\text{ is inactive at time }t.
 \end{cases}
\]
Thus, the history score records the largest cost estimate observed
for that copy at an active time. History scores are retained across
rebuilds.

Let $M_t$ be the $\lceil T/80\rceil$th smallest value among
$H_{t}^{(1)},\ldots,H_{t}^{(T)}$. Initialize $\beta_0=0$ and update the
\emph{selection threshold} by
\[
 \beta_t=
 \begin{cases}
 (1+\delta)M_t,&M_t>\beta_{t-1},\\
 \beta_{t-1},&M_t\le\beta_{t-1}.
 \end{cases}
\]
Define the set of \emph{eligible copies} as
\[
 \mathcal I_t=
 \{j:j\text{ is active at time }t\text{ and }H_{t}^{(j)}\le\beta_t\}.
\]
Retain the previously selected copy unless it is no longer eligible,
a rebuild has occurred, or the selection threshold has changed.
If any of these conditions holds, or no copy has yet been selected,
request a new selection. Subject to the selection budget specified
below, choose an index $j_t$ uniformly from $\mathcal I_t$ using
fresh randomness. If no selection is requested, let $j_t=j_{t-1}$.
The output is $\outcls{t}=\outcls{t}^{(j_t)}$ whenever the budget permits the
algorithm to continue. By \cref{lem:online-eligible}, the eligible
set is always nonempty; on the stated success event, every eligible
candidate has low true cost. The budget and its associated fallback
rule are specified after the rebuilding and extension procedures.
\end{enumerate}

\paragraph{Rebuilding a candidate clustering.}
At a rebuilding time $s$, recompute each copy's candidate on $V_s$
using its fixed sample. Define
\[
 J_0=1+\frac{T}{q}\left(
 1+\frac{\log(1+n^2)}{\log(1+\delta/(18k))}\right),
\]
which bounds the number of rebuilding intervals by
\cref{lem:online-rebuilds}.
Recall that $\inpcls{i}(v)$ is the label of vertex $v$ in input
clustering $\inpcls{i}$. As in \cref{sec:size-bands}, we represent
its sampled labels by a \emph{list of labels}. For copy $j$, define
\[
 \ell^{(j)}(v)=\bigl(\inpcls{I_{j,1}}(v),\ldots,
                         \inpcls{I_{j,k}}(v)\bigr).
\]

If $D_{s}^{(j)}\ge1/4$, apply the offline algorithm of \cref{sec:offline},
with the confidence amplification in the proof of \cref{off:linear},
to copy $j$'s sample restricted to $V_s$, with
accuracy $\delta$ and failure probability $1/(4000J_0)$. Each call
uses independent internal randomness and, on success, returns a
$(\gamma+\delta)$-approximation for the sampled objective.
Apply the preparation procedure of \cref{sig:prepare} to obtain an
\emph{initial clustering} $\cls{C}_{j,s}$ of no greater sampled
cost. In this clustering, all vertices with the same list of labels
belong to a single cluster. For a cluster $S\in\cls{C}_{j,s}$
and a list of labels $\ell$ occurring in $S$, write
$S_{\ell}=\{u\in S:\ell^{(j)}(u)=\ell\}$. Preparation also ensures that, whenever
$S\setminus S_{\ell}\ne\varnothing$, every $v\in S_{\ell}$ satisfies
\[
 \frac{1}{|S\setminus S_{\ell}|}
 \sum_{w\in S\setminus S_{\ell}}\widehat d_{\{v,w\}}^{(j)}\le\frac78.
\]
Assign distinct local labels to the clusters of $\cls{C}_{j,s}$
and set $\outcls{s}^{(j)}=\cls{C}_{j,s}$.

If $D_{s}^{(j)}<1/4$, instead initialize the copy with the clustering
consistent with all sampled majority decisions: two vertices
$u,v$ are co-clustered exactly when $\widehat d_{\{u,v\}}^{(j)}<1/2$.
Since $\widehat B_{s}^{(j)}\le2D_{s}^{(j)}<1/2$, the majority argument in the proof
of \cref{sig:base} shows that this clustering
exists, is optimal, and equals every minimum-cost sampled input.
Choose such an input and label each cluster by the smallest arrival
index of one of its vertices. The implementation below maintains
these indices. After rebuilding all copies, retain
the values $D_{s}^{(j)}$ as their new disagreement baselines and mark
all copies active. The copy samples, history scores, and selection
threshold are not reset.

\paragraph{Extending a candidate clustering.}
For each copy and each of its sampled inputs, maintain a dictionary
mapping every observed input-cluster label to the smallest arrival
index of a vertex with that label. During candidate maintenance,
update these dictionaries on every arrival, including for inactive
copies and at rebuilds. A new input-cluster label is assigned the
current arrival index; an existing entry remains unchanged.

Suppose no rebuild is triggered at time $t$, and let $v_t$ be the
arriving vertex. Extend each active copy $j$ from the most recent
rebuilding time $s$ as follows.
If $D_{s}^{(j)}<1/4$, activity guarantees that $D_{t}^{(j)}<1/4$.
Choose a sampled input position
\[
 a\in\operatorname*{arg\,min}_{1\le b\le k}
       \sum_{c=1}^k d(\inpcls{j,b}|_{V_t},\inpcls{j,c}|_{V_t}),
\]
and assign $v_t$ the smallest arrival index stored for its cluster
in $\inpcls{j,a}$. This input has minimum sampled cost and therefore
realizes the exact majority clustering by the argument in the proof
of \cref{sig:base}. All minimizing inputs
realize the same clustering with the same earliest-arrival labels,
so earlier labels persist even when the minimizing position changes.
If the arriving vertex forms a new cluster, its label is $t$.

Otherwise, let $\ell=\ell^{(j)}(v_t)$. For each initial cluster
$S\in\cls{C}_{j,s}$, set
$S_{\ell}=\{u\in S:\ell^{(j)}(u)=\ell\}$. If a cluster $S$ satisfies
\[
 |S_{\ell}|>\frac{|S|}{2},
\]
assign $v_t$ the local label of $S$. There is at most one such
cluster, since all initial vertices with a list of labels $\ell$ belong to a
single cluster. If no such cluster exists, assign $v_t$ the label
reserved for vertices with list of labels $\ell$ arriving after time $s$.
Create this label at the first such arrival. Reserved labels are
distinct for different lists of labels and distinct from all initial cluster
labels.

The sets $S$ and $S_{\ell}$ in this test refer only to the initial
vertex set $V_s$ and remain fixed until the next rebuild. Later
arrivals do not change the strict-majority test. No earlier vertex
changes its local label during an extension; \cref{sig:extend}
bounds the resulting increase in sampled cost.

\paragraph{Selection budget and publication.}
Before the first arrival, set
\[
 K_0=\lceil J_0\rceil+3+
       \left\lceil\frac{\log(1+rgn^2)}{\log(1+\delta)}\right\rceil,
 \qquad p_0=1/200,\qquad
 \vartheta=-\tfrac12\log(1-p_0),
\]
and define the selection budget
\[
 A=\left\lceil
       \frac{K_0\log3+\log(8/\zeta)}{\vartheta}
    \right\rceil.
\]
Initialize a selection counter to zero. If the selection rule
requests a new selection when the counter already equals $A$,
activate a permanent fallback before modifying any published label.
Retain every earlier vertex's published label and assign the current
vertex, and each subsequent vertex, a fresh singleton label.
Once the fallback is activated, no further candidate maintenance or
selection is needed.

Otherwise, increment the counter whenever a new selection is made
and publish $\outcls{t}=\outcls{t}^{(j_t)}$. A published label consists of the
rebuilding interval index, the selected copy index, and that copy's
local cluster label. Report the arriving vertex's label and all
changes to earlier published labels. While the selected copy and
rebuilding interval remain unchanged, extensions preserve every
earlier label. A selection therefore changes any vertex's published
label at most once, giving a deterministic bound of $A$ changes per
vertex. The counter is never reset, including at rebuilds.
By \cref{lem:online-recourse},
$A=O(\varepsilon^{-3}\log n+\log(2/\zeta))$, and the fallback is
activated with probability at most $\zeta/8$.

The copy samples, evaluation collections, and numerical parameters
are fixed before processing the arrival sequence. At each arrival,
the algorithm first updates
the disagreement values and tests activity. It then rebuilds all
candidates or extends the active ones, updates the cost estimates
and history scores, and applies the selection and publication rules.
After the permanent fallback is activated, each subsequent arrival
receives a fresh singleton label.

\subsection{Competitive and Recourse Guarantee of the Online Algorithm}
\label{sec:analysis-online}

In this section, we analyze the online algorithm and thus prove
\cref{on:loglog}. We first show how to prepare an initial clustering
and extend it without changing existing labels. We then bound the
number of rebuilds, prove that eligible copies have low cost, and
bound the number of selections. After recording the running time and the deterministic variant, we combine the guarantees in the proof of \cref{on:loglog}.

\subsubsection{Preparing and extending an initial clustering}
\label{sec:analysis-one-copy}

In this subsection, we aim to show that the rebuilding and extension
procedures maintain a good clustering on one fixed sample with few
label changes.

Fix one copy and its sample of $k$ input clusterings. Throughout
this subsection, suppress the copy superscript and the hats on sampled
quantities, writing $d_e,p_e,B_t,D_t$ for this sample's quantities.
Likewise, $f_t$ and $\OPT_t$ refer to its average cost and optimum.
Recall that $D_t$ is its disagreement value and $B_t$ is the sum of
its minimum pairwise costs, as defined in \cref{sec:algorithms-online}.

At a rebuilding time $s$, an \emph{offline call} computes a clustering
of all vertices in $V_s$ using the fixed sampled inputs restricted
to $V_s$. We use the offline algorithm of \cref{sec:offline}: its
base construction appears in \cref{sec:size-bands}, and the proof
of \cref{off:linear} supplies the sampling and confidence
amplification. For an approximation bound $\alpha\ge1$,
a call is \emph{successful} if its output has sampled cost at most
$\alpha\OPT_s$. The algorithm of \cref{sec:algorithms-online}
uses $\alpha=\gamma+\delta$ and fresh randomness for each call.

For a fixed $0<\tau<1$, the \emph{single-copy procedure} maintains
only this sample's candidate using the rebuilding and extension
rules of \cref{sec:algorithms-online}. It starts with the empty
clustering and maintains the exact sampled majority clustering
while $D_t<1/4$. At the first arrival with $D_t\ge1/4$, it makes
an offline call and prepares its output. After a rebuild at time
$s$, it extends the prepared clustering while
$D_t\le(1+\tau/(18k))D_s$ and rebuilds as soon as this inequality
fails, before publishing that arrival's output. Thus its rebuilding
times depend only on this copy; synchronized rebuilds across all
copies are analyzed in \cref{sec:analysis-selection}.
Let $\cls{C}_t$ denote the clustering maintained by this procedure.

\begin{lemma}
\label{sig:base}
Fix $0<\tau<1$ and $\alpha\ge1$. At every arrival $t$ for which
all offline calls so far succeed, the single-copy procedure satisfies
\[
 f_t(\cls{C}_t)\le(\alpha+\tau)\OPT_t.
\]
Regardless of whether the calls succeed, each vertex changes its
label at most $O(k\tau^{-1}\log(n+2))$ times over at most $n$ arrivals.
\end{lemma}

To prove \cref{sig:base}, we need the following two lemmas, which
justify the preparation and extension procedures of
\cref{sec:algorithms-online}.
Recall that the \emph{list of labels} of a vertex records its cluster
labels in the sampled inputs, in input order. Write $\ell(v)$ for
this list after suppressing the copy superscript. For a cluster $C$
and a list $\ell$, write $C_{\ell}=\{v\in C:\ell(v)=\ell\}$.
For a list $\ell$ and a vertex $w$, let $d_{\ell w}$ be the fraction
of positions on which $\ell$ differs from $\ell(w)$.

\begin{lemma}
\label{sig:prepare}
Any clustering of $V_s$ can be transformed in $O(ks)$ expected time,
without increasing its sampled cost, so that each list of labels occurs
in only one cluster and, for every cluster $C$ and list $\ell$ with
$\varnothing\ne C_{\ell}\subsetneq C$,
\[
 \frac{1}{|C\setminus C_{\ell}|}
 \sum_{w\in C\setminus C_{\ell}}d_{\ell w}\le\frac78.
\]
\end{lemma}
\begin{proof}
Process the distinct lists of labels $\ell$ one at a time. Move all
vertices with list $\ell$ into a single cluster containing at least
one of them. Choose the cluster $C$ minimizing
$\sum_{w\in C\setminus C_{\ell}}(2d_{\ell w}-1)$ over those options.
This is the cost increase per vertex with list $\ell$ when it is
placed in $C$ rather than separated from vertices with other lists
in $C$. Its minimum is at most the weighted average before the move,
where the weights count the vertices with list $\ell$ in each cluster.
Placing all vertices with list $\ell$ in one cluster also eliminates
their internal disagreement cost.

Assign identifiers to lists of labels by successively hashing each prefix identifier
and its next input label, in $O(k)$ expected time per vertex.
Maintain counts for each input label in each cluster. These counts give
the sum of distances from a list of labels to the cluster in $O(k)$ time.
There are at most $s$ initial pairs consisting of a list $\ell$ and
a cluster containing a vertex with that list. Processing one list
does not change these incidences for any list not yet processed.
Each vertex moves at most once in this step, so maintaining these counts
and evaluating the moves takes $O(ks)$ expected time.

Now work independently in each resulting cluster $C$ of current size
$c$. Stop if $C$ contains only one list of labels. For each list $\ell$, let
$a_{\ell}=|C_{\ell}|$ and let $b_{\ell}$ be its average distance to $C\setminus C_{\ell}$.
The same input-label counts give all these averages in $O(kc)$ time,
since the $a_{\ell}$ vertices with list $\ell$ contribute zero to the sum of distances
from $\ell$ to $C$.

For each $\ell$ with $b_{\ell}\ge3/4$, split $C_{\ell}$ off into a separate cluster. Splitting
off $C_{\ell}$ alone would reduce the cost by
$a_{\ell}(c-a_{\ell})(2b_{\ell}-1)\ge a_{\ell}(c-a_{\ell})/2$. Let $M$ be the sum of
$a_{\ell}(c-a_{\ell})$ over the chosen lists. Summing their individual gains
counts each pair whose two distinct lists were both chosen twice.
There are at most $M/2$ such pairs, and overcounting each contributes
at most one. The simultaneous split therefore gains at least
$M/2-M/2=0$.

If the remaining cluster is empty or has only one distinct list of labels, stop. If at least
$c/16$ vertices were split off, repeat on the remaining cluster. Otherwise let
$c'$ be the remaining size. For a remaining list $\ell$ with $a_{\ell}\le c'/2$,
its original complement had size $c-a_{\ell}\ge c/2$. It lost less than
one eighth of that size. Its new average is at most
$(3/4)/(1-1/8)=6/7$, because all distances are nonnegative and the
vertices with list $\ell$ were not split off. Only a list occurring on more than $c'/2$ vertices
can therefore violate the desired $7/8$ bound. Check its average
and stop if the bound holds or if there is no such list. Otherwise
split it off, which decreases the cost, and repeat. Whenever the
algorithm repeats, at most $15c/16$ vertices remain. The total sizes
scanned are consequently linear in the initial cluster size. No
split separates vertices with the same list of labels.
\end{proof}

\begin{lemma}
\label{sig:extend}
Let $\cls{C}_s$ satisfy the preparation conditions of \cref{sig:prepare}.
The strict-majority extension rule of \cref{sec:algorithms-online}
preserves all previously assigned labels and, until the next rebuild,
satisfies
\[
 f_t(\cls{C}_t)-f_s(\cls{C}_s)\le9k(B_t-B_s).
\]
\end{lemma}
\begin{proof}
Fix an arriving vertex with list $\ell$. It stays separate from every
initial cluster containing no vertex with list $\ell$. For a vertex $w$
in such a cluster, the separation cost is zero if $d_{\ell w}=1$.
Otherwise $0<d_{\ell w}<1$, and $p_{\ell w}=\min\{d_{\ell w},1-d_{\ell w}\}$
is at least $1/k$, so $1-d_{\ell w}\le k p_{\ell w}$. The same estimate applies to every nonidentical pair of later
vertices because distinct lists of labels receive distinct labels.
Later vertices with the same list of labels are co-clustered at cost zero.

Consider the unique initial cluster $C$ that contains $a$ vertices
with list of labels $\ell$, if one exists. The cost between the arriving vertex and $C$ is zero if every vertex
in $C$ has list $\ell$. Otherwise let $b=|C|-a$ and let
$B_C(\ell)=\sum_{w\in C}p_{\ell w}$.
The average-distance bound in \cref{sig:prepare} gives
$\sum_{w\in C\setminus C_{\ell}}(1-d_{\ell w})\ge b/8$. Each nonzero summand
is at most one and corresponds to a pair of vertices with different lists for which
$p_{\ell w}\ge1/k$. Hence $b\le8kB_C(\ell)$.
If list $\ell$ occurs on a strict majority of vertices in $C$, assign the new
vertex to $C$, at cost at most $b$.
If it is not a strict majority, $a\le b$ and it is separated from $C$.
The $a$ vertices with list $\ell$ contribute $a$. The remaining vertices
contribute at most $k B_C(\ell)$. Thus the total is at most $9kB_C(\ell)$
in either case. Sum over the additional pairs.
\end{proof}

We are now ready to complete the proof of \cref{sig:base}.

\begin{proof}[Proof of \cref{sig:base}]
The pairwise inequalities
$p_e/2\le d_e(1-d_e)\le p_e$ imply $B_t/2\le D_t\le B_t$ and,
for $s\le t$,
\[
 B_t-B_s\le2(D_t-D_s).
\]
We first justify the exact majority clustering used when $D_t<1/4$.
The following argument applies to any fixed multiset of input
clusterings, with $d_e$, $B_t$, and $f_t$ defined for that multiset.
Whenever $B_t<1/2$, no pair has weight $d_e=1/2$. A uniformly
chosen member of the multiset disagrees with the pairwise majority
on an expected $B_t<1$ pairs. Since this count is a nonnegative
integer, some input clustering realizes every majority decision.
It attains the pairwise lower bound $B_t$ and is therefore optimal.
Every minimum-cost input realizes the same clustering: changing any
majority decision strictly increases its pairwise cost. On insertions,
the majority decisions on old pairs stay fixed, so labeling each
cluster by its smallest arrival index preserves all earlier labels,
even if the minimum-cost input chosen to represent the clustering
changes. In the present regime, $B_t\le2D_t<1/2$, so this argument
proves optimality and label persistence for the maintained clustering.

Otherwise, let $s$ be the last rebuilding time. Assuming the offline
calls so far succeeded, preparation gives
$f_s(\cls{C}_s)\le\alpha\OPT_s$ by \cref{sig:prepare}. Until the next
rebuild, the activity condition and \cref{sig:extend} give
\[
 \begin{aligned}
 f_t(\cls{C}_t)
 &\le\alpha\OPT_s+9k(B_t-B_s)\\
 &\le\alpha\OPT_s+18k(D_t-D_s)\\
 &\le\alpha\OPT_s+\tau D_s
 \le(\alpha+\tau)\OPT_t.
 \end{aligned}
\]
The last inequality uses $D_s\le B_s\le\OPT_s\le\OPT_t$.
The same approximation bound holds at a rebuild.

After the first rebuild with $D_s\ge1/4$, successive rebuilding
values grow by a factor greater than $1+\tau/(18k)$ and never
exceed $n(n-1)/8$. Thus the number of rebuilding intervals is at
most $J=O(1+k\tau^{-1}\log(n+2))$. Each rebuild changes a vertex's
label at most once, and extensions preserve earlier labels.
This proves the recourse bound on every execution, independently
of whether the offline calls succeed.

We also record the implementation bounds used later. Denote the
sampled inputs by $\inpcls{1},\ldots, \inpcls{k}$. The identity
\[
 D_t=k^{-2}\sum_{i<j}d(\inpcls{i}|_{V_t},\inpcls{j}|_{V_t})
\]
follows pair by pair. Maintaining these distances with the
cluster-intersection counts of \cref{lem:maintain-clustering-distance} takes
$O(k^2)$ expected amortized time per arrival. In the majority regime,
the sampled cost of input $\inpcls{i}$ is
$k^{-1}\sum_j d(\inpcls{i}|_{V_t},\inpcls{j}|_{V_t})$. Computing all row sums
and selecting a minimum takes $O(k^2)$ time using the maintained
distances. Maintain the earliest-arrival dictionaries described in
\cref{sec:algorithms-online} for all $k$ inputs in $O(k)$ expected
time per arrival. Once a minimum-cost input is selected, its entry
for the arriving vertex's input-cluster label gives the required
local label. This implements the majority assignment without
searching earlier vertices.

In the prepared-clustering regime, list lookup and extension take
$O(k)$ expected time per arrival. Preparing a clustering on $s$
vertices takes $O(ks)$ expected time. Over $n$
arrivals, the work beyond the offline calls is therefore
$O(k^2n+knJ)$ in expectation, with at most $O(nJ)$ reported label
changes. Storing the published labels in a vertex array supports
label and same-cluster queries in worst-case $O(1)$ time.
\end{proof}

\subsubsection{Synchronized rebuilds and good candidate histories}
\label{sec:analysis-selection}

In this subsection, we aim to show that the sampled copies can be
combined into a competitive online solution while changing each
vertex's published label only a bounded number of times. We first
control synchronized rebuilds, then show that sufficiently many copies
have good histories and that the cost estimates identify competitive
candidates. Finally, we bound the number of selections.

Throughout this subsection, $f_t$ and $\OPT_t$ refer to the original
input instance. Fix an oblivious sequence of at most $n$ arrivals and
use the parameters, eligible sets $\mathcal I_t$, and selection cap $A$
defined in \cref{sec:algorithms-online}. In particular,
$0<\delta\le1/100$ and $h=\log(n+2)$; $T$ is the number of
copies, each with $k$ sampled inputs. The $L$ evaluation collections
each contain $g$ inputs, and $r=L/4$ estimates contribute to $G_t$.
The quantity $J_0$ defined there bounds the number of rebuilding
intervals, as we prove below. We allow any
$\gamma\in[1,1.42]$ as the base approximation factor: a successful
offline call has sample approximation ratio $\gamma+\delta$, and each
call has conditional failure probability at most $1/(4000J_0)$.
The clustering published after arrival $t$ is denoted by $\outcls{t}$.

Recall that $A$ limits the total number of candidate selections.
If a new selection would exceed $A$, the \emph{fallback} preserves
all earlier published labels permanently and assigns the current
vertex and every later vertex its own fresh singleton label.
The algorithm then stops maintaining and selecting candidates.
For the auxiliary lemmas below, also consider the \emph{uncapped
process}, which follows the same algorithm without the selection
budget or fallback. Candidate histories and eligible sets in those
lemmas refer to this process. With the same random choices, it
agrees with the implemented algorithm until the budget would be
exceeded.

\begin{lemma}
\label{lem:online-selection-guarantee}
With probability at least $1-5\zeta/8$, the algorithm of
\cref{sec:algorithms-online} never activates the fallback and satisfies
\[
 f_t(\outcls{t})\le(\gamma+25\delta)\OPT_t
 \qquad\text{for every arrival }t.
\]
On every execution, each vertex changes its published label at most
$A$ times, where
\[
 A=O\bigl(k\delta^{-1}h+
          \delta^{-1}\log(rgn^2)+\log(2/\zeta)\bigr).
\]
\end{lemma}

To prove \cref{lem:online-selection-guarantee}, we need to prove the
following lemmas. We begin by bounding the number of synchronized
rebuilds. This also bounds the number of offline calls whose success
is needed for a fixed copy.

\begin{lemma}
\label{lem:online-rebuilds}
The uncapped process has at most $J_0=O(k\delta^{-1}h)$ rebuilding
intervals on every execution. Conditional on the copy samples, all
offline calls of any fixed copy succeed with probability at least
$1-1/4000$.
\end{lemma}
\begin{proof}
At each rebuild, charge the event to $q$ copies that have violated
their thresholds. For a fixed copy $j$, a violation of the condition
$D_{t}^{(j)}<1/4$ can occur only once. At every other charged event,
$\log\max\{1,4D_{t}^{(j)}\}$ increases by more than
$\log(1+\delta/(18k))$ from its value at the previous rebuild.
This quantity is nondecreasing over the entire stream and is at most
$\log(1+n^2)$, since $D_{t}^{(j)}\le n^2/8$. Thus each copy receives
at most
\[
 1+\frac{\log(1+n^2)}{\log(1+\delta/(18k))}
\]
charges. Summing over the $T$ copies, dividing by $q$, and including
the initial interval gives the claimed bound $J_0$.

The rebuilding times depend only on the copy samples and the fixed
arrival sequence, not on the offline algorithms' random choices.
Each copy makes at most $J_0$ offline calls, each with failure
probability at most $1/(4000J_0)$. A union bound gives the second
claim. Conditional on the samples, the events that different copies
have an unsuccessful call are independent.
\end{proof}

\paragraph{Sampling bounds on prefixes.}
For the analysis below, fix a multiset $\sampleSet$ of $K$ input
clusterings. Recall that $d_e$ is the fraction of the original inputs
separating pair $e$. Let $\widehat d_{\sampleSet,e}$ be the fraction
of members of $\sampleSet$ separating $e$, counting multiplicities.
For a clustering $\cls{C}$ of $V_u$, define its normalized sample cost by
\[
 \widehat f_{\sampleSet,u}(\cls{C})
 =\frac1K\sum_{\cls{P}\in\sampleSet}d(\cls{C},\cls{P}|_{V_u}).
\]
For every $W\subseteq V$, define the sampling remainder
\[
 R_{\sampleSet}(W)
 =\sum_{e\in\binom W2}
       \bigl(2|\widehat d_{\sampleSet,e}-d_e|-\delta\bigr)_+,
 \qquad (x)_+=\max\{x,0\}.
\]
For every realization of $\sampleSet$, every $u\le t$, and all
clusterings $\cls{C},\cls{C}'$ of $V_u$, we have
\begin{equation}
\label{eq:online-prefix-difference}
 \begin{aligned}
 &\bigl|(f_u(\cls{C})-f_u(\cls{C}'))-
        (\widehat f_{\sampleSet,u}(\cls{C})-\widehat f_{\sampleSet,u}(\cls{C}'))\bigr|\\
 &\qquad\le\delta d(\cls{C},\cls{C}')+R_{\sampleSet}(V_u)
 \le\delta d(\cls{C},\cls{C}')+R_{\sampleSet}(V_t).
 \end{aligned}
\end{equation}
Indeed, only pairs on which $\cls{C}$ and $\cls{C}'$ differ contribute to the
cost-difference error. Each contributes at most
$2|\widehat d_{\sampleSet,e}-d_e|
 \le\delta+(2|\widehat d_{\sampleSet,e}-d_e|-\delta)_+$.
Summing proves the first inequality. The second follows from
$V_u\subseteq V_t$ and the nonnegativity of the remainder's summands.
In particular, the bound holds even when the clusterings depend on
the sample.

If the $K$ members of $\sampleSet$ are drawn independently and
uniformly with replacement, then at every fixed prefix $t$,
\begin{equation}
\label{eq:online-prefix-expectation}
 \mathbb E[R_{\sampleSet}(V_t)]
 \le\frac{1}{K\delta}\sum_{e\in\binom{V_t}{2}}d_e(1-d_e)
 \le\frac{\OPT_t}{K\delta}.
\end{equation}
To see this, use $(2|x|-\delta)_+\le x^2/\delta$ and
$\mathbb E[(\widehat d_{\sampleSet,e}-d_e)^2]=d_e(1-d_e)/K$,
then sum over pairs. Finally,
$d_e(1-d_e)\le\min\{d_e,1-d_e\}$, and the sum of these pairwise
minimum costs lower-bounds $\OPT_t$. The fixed-prefix condition is
satisfied by the oblivious arrival sequence considered here.

Divide the optimum values into the range $[0,1/8)$
and the ranges $[(1+\delta)^i/8,(1+\delta)^{i+1}/8)$ for $i\ge0$.
There are at most $b$ occupied ranges, with $b$ as defined in
\cref{sec:algorithms-online}.
For each occupied range, call its last time $t$ an \emph{endpoint}.
For each endpoint $t$, fix an optimal clustering $\optcls{t}$ of $V_t$,
put $o=\OPT_t$, and write $\cls{F}'_v=\optcls{t}|_{V_v}$ for $v\le t$.
The restriction $\cls{F}'_v$ always refers to the endpoint currently under
consideration. The endpoints and their optimal clusterings are fixed by the oblivious
stream; the algorithm does not need to know them.

The first selection lemma identifies many copies whose
costs are close to the costs of these restrictions at all earlier times. This is
stronger than finding a good copy at
the current time, since the selection rule uses the history scores.

\begin{lemma}
\label{lem:online-training}
With probability at least $1-\zeta/4$, simultaneously at every
endpoint $t$, at least $3T/160$ copies satisfy
\[
 f_v(\outcls{v}^{(j)})-f_v(\cls{F}'_v)
 \le(\gamma-1+8\delta)\OPT_t
\]
at every time $v\le t$ at which copy $j$ is active.
\end{lemma}
\begin{proof}
A copy whose offline calls all succeed has an 
approximation ratio at most $a=\gamma+2\delta$ on its sample at every
active time, by the cost argument in \cref{sig:base} with
$\tau=\delta$. An earlier synchronized rebuild only restarts this
guarantee sooner. Recall that $\widehat f_v^{(j)}$ is the cost on copy $j$'s sample.
The cost-distance inequality in \cref{fact:triangle.inequality.with.cost} gives
$d(\outcls{v}^{(j)},\cls{F}'_v)\le(a+1)\widehat f_v^{(j)}(\cls{F}'_v)$.
Recall that $\sampleSet_j$ is copy $j$'s multiset of $k$ sampled inputs,
and write $R_j(W)=R_{\sampleSet_j}(W)$ for its sampling remainder.
Applying \eqref{eq:online-prefix-difference} bounds the true cost excess at
every such time $v\le t$ by
$[a-1+\delta(a+1)]\widehat f_t^{(j)}(\optcls{t})+R_j(V_t)$. For $o>0$, Feige's inequality~\cite{Feige}
gives $\widehat f_t^{(j)}(\optcls{t})\le(1+1/k)o$ with probability at least $1/13$.
By \eqref{eq:online-prefix-expectation} with $K=k$, Markov's
inequality gives $R_j(V_t)\le\delta o$ except with
probability $1/52$. Their intersection has probability at least
$3/52$ and implies the desired cost bound. When $o=0$, the terms
are zero almost surely.

The sampling events just described depend only on the independently
drawn copy samples, without requiring that the offline calls succeed. Chernoff's
inequality gives at least $T/40$ copies satisfying these events at every endpoint
except with probability $\zeta/8$ for the stated $T$. Independently
across copies conditional on the samples, the offline-call failure probability
per copy is at most $1/4000$. Again by Chernoff, more than $T/160$
copies have an unsuccessful offline call with probability at most
$(e/25)^{T/160}\le\zeta/8$. Discard these copies from those satisfying these events at each endpoint, leaving at least $T/40-T/160=3T/160$ copies.
\end{proof}

We estimate the copies' costs using further independently sampled input
clusterings. Recall that $G_t$ averages the $r=L/4$ smallest collection
estimates to control the estimated cost of restrictions
of $\optcls{t}$. The next lemma also controls differences between the estimates,
which are what the selection proof needs.

\begin{lemma}
\label{lem:online-eval}
With probability at least $1-\zeta/4$, simultaneously for every
endpoint $t$, we have $G_t(\optcls{t})\le2\OPT_t$ and
\[
 \bigl|G_v(\cls{C})-G_v(\cls{C}')-f_v(\cls{C})+f_v(\cls{C}')\bigr|
 \le 2\delta d(\cls{C},\cls{C}')+\delta\OPT_t
\]
for all $v\le t$ and all clusterings $\cls{C},\cls{C}'$ of $V_v$.
\end{lemma}
\begin{proof}
For an evaluation collection $\evaluationSet_a$ of $g$ sampled
inputs, use the remainder $R_{\evaluationSet_a}$ defined above. At an endpoint
with $o>0$, Markov's inequality and
\eqref{eq:online-prefix-expectation} with $K=g$ give probability at
most $1/(g\delta^2)\le\delta/128$ that $R_{\evaluationSet_a}(V_t)$
exceeds $\delta o$. If $o=0$,
the error term is zero almost surely. Chernoff and a union bound give at most
$\delta L/8$ such collections per endpoint except with probability
$\zeta/8$. Also a collection gives average cost at most $2o$ on $\optcls{t}$ with
probability at least $1/2$. At least $r$ collections satisfy this test
at each endpoint except with probability $\zeta/8$ in total.

Among any $r$ of these collections, at most a $\delta/2$ fraction have
an error term exceeding $\delta o$. For the other collections,
\eqref{eq:online-prefix-difference} bounds the cost-difference error by $\delta d(\cls{C},\cls{C}')+\delta o$
at every $v\le t$, since its remainder on $V_v$ is at most its
remainder on $V_t$. A collection whose error term exceeds $\delta o$ has error at most
$2d(\cls{C},\cls{C}')$, by the pairwise cost formula. The claimed bound follows
for the average on any $r$ collections and thus for the difference of
the two minimum averages.
\end{proof}

Recall that a copy is eligible when it is active, and its history
score is at most the selection threshold. The eligible indices form
$\mathcal I_u=\{j:j\text{ is active and }H_{u}^{(j)}\le\beta_u\}$.
For a fixed endpoint $t$, the estimates $G_v(\cls{F}'_v)$ are nondecreasing
in $v\le t$, since every collection cost grows. We use this fact to
bound the cost of each eligible candidate.

\begin{lemma}
\label{lem:online-eligible}
On every execution of the uncapped process,
$|\mathcal I_u|\ge T/200$ after every arrival $u$.
If the events of \cref{lem:online-training,lem:online-eval} hold, then
\[
 f_u(\outcls{u}^{(j)})\le(\gamma+25\delta)\OPT_u
 \qquad\text{for every }u\text{ and every }j\in\mathcal I_u.
\]
\end{lemma}
\begin{proof}
Since $\beta_u\ge M_u$, at least $\lceil T/80\rceil$ history
scores are at most $\beta_u$. Fewer than $T/200$ copies are inactive
after the possible rebuild at time $u$. Thus
$|\mathcal I_u|\ge T/200$ on every execution, independently of the
probabilistic events in the statement.

Now assume both events hold.
Fix the range containing $u$ and its endpoint $t$. For a copy satisfying
\cref{lem:online-training} and any active time $v\le u$, the bound
in that lemma gives
$d(\outcls{v}^{(j)},\cls{F}'_v)\le(\gamma+1+8\delta)o$. Also
$G_v(\cls{F}'_v)\le G_u(\cls{F}'_u)\le2o$. Set
\[
 b'=\gamma-1+8\delta+2\delta(\gamma+1+8\delta)+\delta
 \le\gamma-1+14\delta.
\]
Applying \cref{lem:online-eval} at each such time $v$ shows that
$H_{u}^{(j)}\le G_u(\cls{F}'_u)+b'o$.
There are at least $3T/160$ such copies, so their bound also
holds for $M_u$.

Because $M_u$ is nondecreasing, the threshold rule also gives
$\beta_u\le(1+\delta)M_u$. For the clustering $\cls{C}$ of any eligible
copy, it follows that $G_u(\cls{C})\le H_{u}^{(j)}\le\beta_u\le(1+\delta)M_u$.
Use the bound in \cref{lem:online-eval} and $d(\cls{C},\cls{F}'_u)\le f_u(\cls{C})+o$ to obtain
\[
 (1-2\delta)f_u(\cls{C})
 \le [1+5\delta+(1+\delta)b']o
 \le(1-2\delta)(\gamma+23\delta)o.
\]
In a positive geometric range, $o\le(1+\delta)\OPT_u$ and
$(1+\delta)(\gamma+23\delta)\le\gamma+25\delta$. In the first
range, $d(\cls{C},\cls{F}'_u)\le(\gamma+23\delta+1)o<1$, so $\cls{C}=\cls{F}'_u$.
Any distinct clustering $\cls{C}'$ has $d(\cls{C}',\cls{F}'_u)\ge1$ and hence
$f_u(\cls{C}')\ge1-f_u(\cls{F}'_u)>f_u(\cls{F}'_u)$. Thus $\cls{F}'_u$ is optimal.
\end{proof}

Between consecutive rebuilds or changes to the threshold determined by
$M_t$, the sets $\mathcal I_t$ can only shrink: activity is lost until the
next rebuild, and history scores never decrease. Selecting an index that
remains in the set until the end of the interval avoids any further
relabeling within that interval.
Let $N_{\mathrm{sel}}$ be the total number of candidate selections
made by the uncapped process over the arrival sequence.

\begin{lemma}
\label{lem:online-recourse}
The selection budget satisfies
\[
 A=O\bigl(k\delta^{-1}h+
          \delta^{-1}\log(rgn^2)+\log(2/\zeta)\bigr),
 \qquad
 \Pr[N_{\mathrm{sel}}>A]\le\zeta/8.
\]
Consequently, the implemented algorithm activates the fallback with
probability at most $\zeta/8$, and every vertex changes its published
label at most $A$ times on every execution.
\end{lemma}
\begin{proof}
Divide the arrival sequence at every rebuild and every change in
$\beta_t$. By \cref{lem:online-rebuilds}, at most $J_0$ intervals
are created by rebuilds. Every estimate $G_t(\cls{C})$ is a multiple of
$1/(rg)$ and lies in $[0,\binom n2]$. The same holds for $M_t$.
After $M_t$ first becomes positive, its values at successive changes
of $\beta_t$ increase by a factor greater than $1+\delta$.
Consequently the total number of intervals is at most $K_0$, as
defined in \cref{sec:algorithms-online}.

Condition on the arrival sequence, all sampled inputs, and all offline
outputs. These fix the rebuilds, threshold changes, and eligible
sets, independently of the random choices of published copies.
Within each interval the eligible sets shrink. At its last time,
at least $T/200$ copies remain eligible, by the counting argument in
\cref{lem:online-eligible}; this fact holds on every execution.
At any selection during the interval, a uniform eligible copy belongs
to that final set with probability at least $p_0=1/200$. If chosen,
it remains eligible for the rest of the interval. Thus the number of
selections within an interval is stochastically dominated by a
geometric random variable $Y$ with success probability $p_0$ and
support $\{1,2,\ldots\}$.

For $\vartheta=-\tfrac12\log(1-p_0)$,
\[
 \mathbb E[e^{\vartheta Y}]
 =\frac{p_0e^\vartheta}{1-(1-p_0)e^\vartheta}<3.
\]
Iterating this conditional bound over at most $K_0$ intervals and
applying Markov's inequality gives
\[
 \Pr[N_{\rm sel}>A]
 \le 3^{K_0}e^{-\vartheta A}\le\zeta/8.
\]
The capped and uncapped processes agree until the cap would be
exceeded, so this also bounds the probability of activating the
fallback. A selection changes a vertex's published label at most
once. Extensions preserve old labels, and the fallback never changes
them. The deterministic recourse bound follows. Finally, the stated
order of $A$ follows from the definitions of $K_0$ and $J_0$.
\end{proof}

Now we are ready to complete the proof of
\cref{lem:online-selection-guarantee}.

\begin{proof}[Proof of \cref{lem:online-selection-guarantee}]
By \cref{lem:online-rebuilds}, each copy makes at most $J_0$ offline
calls, and the probability that any of these calls fails is at most
$1/4000$. This is the per-copy success guarantee used in
\cref{lem:online-training}.
The events of \cref{lem:online-training,lem:online-eval} each have
failure probability at most $\zeta/4$. By
\cref{lem:online-recourse}, the fallback is activated with probability
at most $\zeta/8$. A union bound therefore gives probability at least
$1-5\zeta/8$ that the good-history and evaluation events hold and the fallback is
never activated. No independence between these three events is needed.

On this event, the algorithm publishes a clustering indexed by the
eligible set after every arrival. By \cref{lem:online-eligible}, the
eligible set is nonempty and every eligible candidate has cost at most
$(\gamma+25\delta)\OPT_t$ at time $t$. This proves the simultaneous
competitive guarantee, including times at which $\OPT_t=0$.

Finally, \cref{lem:online-recourse} bounds the selection cap by the
stated expression and shows that every vertex changes its published
label at most $A$ times on every execution. This last conclusion also
holds when one of the probabilistic events fails, because the fallback
preserves all previously published labels.
\end{proof}

\subsubsection{Implementation and running time}
\label{sec:analysis-time}

In this subsection, we aim to show that the randomized online algorithm
can maintain its candidates, evaluate their costs, and report changes
to the output efficiently. We account separately for the work at each
arrival and the work caused by rebuilding and selecting a new copy.
Although \cref{on:loglog} focuses on competitiveness and recourse,
this analysis also establishes the insertion-time bound reported in
the introduction. Recall that $n$ bounds the number of arrivals and
$\zeta$ is the failure parameter. Set $h=\log(n+2)$ and
$\rho=\log((h+2)/\zeta)$.
Recall that a label query returns a vertex's published cluster label,
and a same-cluster query asks whether two vertices have the same label.

\begin{lemma}
\label{lem:online-time}
With the parameters of \cref{sec:algorithms-online}, the algorithm has
expected amortized insertion time $O_\varepsilon(h\rho^2)$, including
all reported label changes. Label and same-cluster queries take
worst-case $O(1)$ time.
\end{lemma}

To prove \cref{lem:online-time}, we need to prove the following
lemmas. Recall from \cref{sec:algorithms-online} that the algorithm
maintains $T$ copies with $k$ sampled inputs each and uses $L$
evaluation collections of $g$ inputs each. The number of rebuilding
intervals is at most $J_0$, and $A$ caps the number of candidate
selections. Let $Q$ be a bound on the
expected running time per vertex of an offline call: a call on $s$
vertices takes expected time at most $sQ$. With accuracy $\delta$
and failure probability $1/(4000J_0)$, the offline construction of
\cref{sec:offline}, with the confidence amplification in the proof
of \cref{off:linear}, gives $Q=O_\delta(\log(2J_0))$.

\begin{lemma}
\label{lem:online-maintenance-time}
Apart from rebuilding candidates and publishing output labels, the
algorithm uses $O(T(k^2+Lg))$ expected amortized time per arrival.
\end{lemma}
\begin{proof}
For each copy $j$, maintain $D_{t}^{(j)}$ through the $k(k-1)/2$
clustering distances in the proof of \cref{sig:base}. Updating these
distances takes $O(k^2)$ expected amortized time per arrival,
including when the copy is inactive. Update the earliest-arrival
dictionaries for its $k$ sampled inputs in $O(k)$ expected time.
For an active copy in the majority regime, select a minimum-cost
sampled input from the maintained distances in $O(k^2)$ time and
look up the arriving vertex's earliest-arrival label in that input.
For an active copy extending a prepared clustering, lookup by the list of labels
and extension take $O(k)$ expected time. The
cluster-intersection counters of \cref{lem:maintain-clustering-distance} update
the candidate's distances to all $Lg$ evaluation inputs in
$O(Lg)$ expected amortized time.

For each active copy, compute the sum of the $r$ smallest collection
estimates by linear-time selection and update its history score.
Obtain $M_t$ by linear-time selection among the $T$ history scores.
Testing the rebuilding thresholds, determining the eligible set,
and selecting a copy when required take $O(T)$ additional time.
Thus the total work is $O(T(k^2+Lg))$ expected amortized time per
arrival. Once the permanent fallback is activated, no candidate
maintenance is needed.
\end{proof}

\begin{lemma}
\label{lem:online-rebuilding-time}
For every prefix of $t$ arrivals, rebuilding candidates and publishing
output labels take total expected time
\[
 O\bigl(tTJ_0(Q+k+Lg)+tA+t\bigr).
\]
\end{lemma}
\begin{proof}
At a rebuild on $s$ vertices, computing and preparing an initial
clustering for one copy takes $O(s(Q+k))$ expected time. Reconstructing
its distances to the $Lg$ evaluation inputs and the corresponding
cluster-intersection counters takes $O(sLg)$ expected time.
Consequently, a rebuild of all copies costs
$O(sT(Q+k+Lg))$ in expectation.

By \cref{lem:online-rebuilds}, there are at most $J_0$ rebuilding
intervals on every execution. Since every rebuild through arrival
$t$ involves at most $t$ vertices, the sum of their sizes is at most
$tJ_0$. Their total expected cost is therefore
$O(tTJ_0(Q+k+Lg))$.

At each selection, scan the selected copy and publish the new label
and all changes to earlier labels. Each such scan through this
prefix costs at most $O(t)$, and the selection cap allows at most
$A$ selections. All other arrivals preserve previously published
labels and require only the new vertex's label to be reported.
This also holds after the permanent fallback is activated. Hence, 
publishing output labels takes $O(tA+t)$ total time, proving the
claim.
\end{proof}

We are now ready to complete the proof of \cref{lem:online-time}.
\begin{proof}[Proof of \cref{lem:online-time}]
Combining \cref{lem:online-maintenance-time,lem:online-rebuilding-time}
and dividing the total expected work through arrival $t$ by $t$
gives an expected amortized insertion time
\[
 O\bigl(T(k^2+Lg)+TJ_0(Q+k+Lg)+A+1\bigr).
\]
For fixed $\delta$, the parameter choices give
$k=O_\delta(1)$, $T,Lg=O_\delta(\rho)$,
$J_0=O_\delta(h)$, and $Q=O_\delta(\log(2+h))$.
Substituting these bounds and the bound on $A$ from
\cref{lem:online-recourse} yields
$O_\delta(h\rho^2)=O_\varepsilon(h\rho^2)$, since
$\delta=\varepsilon/100$. Finally, store every published label in
a vertex array. A label query reads one entry, and a same-cluster
query compares two entries, so both take worst-case $O(1)$ time.
\end{proof}

The analysis also explains the fixed-accuracy bound in the introduction:
Choosing the internal tolerance $\delta=1/3125$ gives
$601/500+25\delta=1.21$, with the same running-time and recourse
bounds at constant accuracy.

\subsubsection{A deterministic extension for adaptive arrivals}
\label{det:section}

In this subsection, we aim to obtain a deterministic online algorithm
that maintains a good consensus clustering even when later arrivals
are chosen in response to earlier outputs, while changing each
vertex's label only logarithmically many times at fixed accuracy.
We use all $m$ input clusterings and construct an extension of each
initial clustering that preserves all earlier labels until the next
rebuild.

Throughout this subsection, $d_{uv}$ is the fraction of the original
input clusterings that separate $u$ and $v$, and
$p_{uv}=\min\{d_{uv},1-d_{uv}\}$. For the arrived vertex set $V_t$,
write $B_t=\sum_{\{u,v\}\subseteq V_t}p_{uv}$; the cost $f_t$ and
optimum $\OPT_t$ also refer to the original input instance.
For any vertex set $W$, write
$f_W(\cls{C})=m^{-1}\sum_{i=1}^m d(\cls{C},\inpcls{i}|_W)$ for the cost of a clustering
$\cls{C}$ of $W$.
The main lemma of this subsection states the resulting guarantee.

\begin{lemma}
\label{on:deterministic}
For every $0<\varepsilon\le1$, there is a deterministic online
algorithm whose output $\outcls{t}$ satisfies
\[
 f_t(\outcls{t})\le(1.21+\varepsilon)\OPT_t
\]
after every arrival $t$, including under adaptive arrivals.
Through arrival $t$, each vertex changes its label at most
$O(\varepsilon^{-1}\log(t+2))$ times, and the total running time
is $O_\varepsilon(\operatorname{poly}(t,m))$.
\end{lemma}

To prove \cref{on:deterministic}, we need to prove the following
lemmas. They bound the cost of extending an initial clustering
without changing any earlier labels. We first describe the
construction and introduce the notation used in these lemmas.

An algorithm is \emph{irrevocable} if each vertex receives its
permanent cluster assignment when it arrives. In \emph{metric
correlation clustering}, co-clustering a pair $u,v$ costs $a_{uv}$
and separating it costs $1-a_{uv}$, where the symmetric weights
$a_{uv}\in[0,1]$ satisfy $a_{uu}=0$ and the triangle inequality. Let
$\alpha_{\rm met}$ be the constant competitive ratio of the
deterministic irrevocable algorithm for metric correlation clustering
of Davies, Moseley and Newman~\cite{DMN2026}, and set
$C_0=112(1+2\alpha_{\rm met})$.
At a rebuilding time $s$, the deterministic offline algorithm of
\cref{off:det}, described in Appendix~\ref{app:deterministic-seed}, computes
a clustering of $S=V_s$ at accuracy $\varepsilon/2$. We improve it
by the cost-decreasing splits and merges defined below.
An extension of this initial clustering then assigns later
vertices without changing any earlier labels. We show that the
additional cost through time $t$ is at most $C_0(B_t-B_s)$. The
algorithm rebuilds when this bound would exceed its allowed error.

\begin{algorithm}[htbp]
\caption{Deterministic online consensus clustering}
\label{alg:det-online}
\begin{algorithmic}[1]
\Require Accuracy $0<\varepsilon\le1$ and the original input clusterings
\For{each insertion at time $t$}
    \If{$B_t<1/2$}
        \State Publish the clustering consistent with all majority decisions, using persistent labels
    \Else
        \If{there is no initial clustering or $B_t>(1+\varepsilon/(2C_0))B_s$}
            \State Set $s\gets t$ and compute a deterministic initial clustering at accuracy $\varepsilon/2$
            \State Apply cost-decreasing splits and merges, then publish the resulting labels
        \Else
            \State Assign the arriving vertex using the deterministic extension
        \EndIf
    \EndIf
\EndFor
\end{algorithmic}
\end{algorithm}

\paragraph{Preparing a locally optimal initial clustering.}
A clustering $\cls{C}$ of $S$ is \emph{locally optimal} if neither of
the following operations decreases its cost:
\begin{enumerate}
\item Split a cluster $C$ into $C\cap P$ and $C\setminus P$, where $P$
      is a cluster of an original input clustering.
\item Merge two distinct clusters $C,D$ of $\cls{C}$.
\end{enumerate}
Empty pieces are discarded. Starting from the computed clustering,
repeatedly perform a cost-decreasing operation until none remains.
Each operation reduces the cost by at least $1/m$, so exhaustive
search over these operations terminates in polynomial time. The
resulting clustering has no greater cost than the initial one.

For a cluster $C$ and a later vertex $v$, define
$S_C(v)=\sum_{u\in C}d_{uv}$ and
$B_C(v)=\sum_{u\in C}p_{uv}$. Thus $S_C(v)$ is the cost of assigning
$v$ to $C$, and $|C|-S_C(v)$ is the cost of separating it from $C$.
The split condition bounds the smaller of these two costs.

\begin{lemma}
\label{seedext:onevertex}
For every cluster $C$ of a locally optimal initial clustering of $S$
and every later vertex $v\notin S$,
\[
 \min\{S_C(v),|C|-S_C(v)\}\le7B_C(v).
\]
\end{lemma}
\begin{proof}
Write $x_u=d_{uv}$ for $u\in C$, and divide $C$ into
$L=\{u\in C:x_u\le1/2\}$ and $H=C\setminus L$.
Choose an input clustering uniformly, and let $U$ be the vertices of
$C$ that share its cluster with $v$ in that clustering. Every possible
nonempty $U$ is an input-cluster intersection considered by the split
condition. Consequently, the expected change in cost upon splitting
$C$ into $U$ and $C\setminus U$ is nonnegative.

For $a,b\in C$, let $r_{ab}$ be the probability that exactly one of
$a,b$ belongs to $U$. This event implies that the sampled clustering
separates $a,b$, so $r_{ab}\le d_{ab}$. If $a,b$ are on the same side
of $L,H$, a union bound gives $r_{ab}\le p_{av}+p_{bv}$ and hence
\[
 r_{ab}(1-2d_{ab})\le p_{av}+p_{bv}.
\]
If they are on different sides, put $z=p_{av}+p_{bv}$. The difference
of their membership probabilities gives $r_{ab}\ge1-z$. Using
$r-2r^2\le2-3r$ for $0\le r\le1$, we obtain
\[
 r_{ab}(1-2d_{ab})
 \le r_{ab}-2r_{ab}^2
 \le -1+3z.
\]
Summing over unordered pairs and applying local optimality yields
\[
 0\le \sum_{\{a,b\}\subseteq C}r_{ab}(1-2d_{ab})
 \le -|L||H|+3(|C|-1)B_C(v).
\]
Since $\max\{|L|,|H|\}\ge|C|/2$, it follows that
$\min\{|L|,|H|\}\le6B_C(v)$. Finally,
$|S_C(v)-|H||\le B_C(v)$, which proves the claim.
\end{proof}

The merge condition ensures that a later vertex can be close to at
most one initial cluster.

\begin{lemma}
\label{seedext:merge}
For distinct clusters $C, D$ of a locally optimal initial clustering,
\[
 \frac1{|C||D|}\sum_{u\in C,w\in D}d_{uw}\ge\frac12.
\]
Consequently, each later vertex $v$ satisfies $S_C(v)<|C|/4$ for
at most one initial cluster $C$.
\end{lemma}
\begin{proof}
The first inequality is precisely the condition that merging $C, D$
does not decrease cost. If both average distances to $v$ were below
$1/4$, averaging $d_{uw}\le d_{uv}+d_{vw}$ over $u\in C,w\in D$
would make their cross-cluster average smaller than $1/2$, a contradiction.
\end{proof}

\paragraph{An auxiliary random extension.}
Fix a locally optimal clustering $\cls{C}$ of $S$. Choose an integer
$j$ uniformly from $\{0,\ldots,m-1\}$ and set
\[
 R=\frac1{16}+\frac{2j+1}{32m}.
\]
Independently choose a uniform input clustering $\cls{P}$. Keep both choices
fixed throughout the extension. An arriving vertex $v\notin S$ joins
the initial cluster $C$ with $S_C(v)/|C|<R$, if such a cluster exists;
its uniqueness follows from \cref{seedext:merge}. Otherwise, give $v$
the label of its cluster in $\cls{P}$, using labels distinct from those of
all initial clusters. Each assignment depends only on $S$, $R$, $\cls{P}$,
and the arriving vertex. Thus no previously assigned label changes.

For a fixed set $W$ of later vertices, let $\cls{C}^{\rm ext}$ be
the resulting clustering of $S\cup W$. The following bound concerns
only pairs involving a later vertex.

\begin{lemma}
\label{seedext:additional}
For every fixed set $W$ of later vertices, the auxiliary random
extension satisfies
\[
 \mathbb E\bigl[f_{S\cup W}(\cls{C}^{\rm ext})-f_S(\cls{C})\bigr]
 \le112\sum_{\substack{\{u,v\}\subseteq S\cup W\\
                        \{u,v\}\not\subseteq S}}p_{uv}.
\]
The expectation is over the choices of $R$ and $\cls{P}$.
\end{lemma}
\begin{proof}
First, consider a vertex $v\in W$ and its chosen initial cluster $C$,
if one exists. Since $S_C(v)/|C|<R\le1/8$, its assignment cost is
$S_C(v)\le7B_C(v)$ by \cref{seedext:onevertex}. For every other
initial cluster $D$, we have $S_D(v)/|D|\ge R\ge1/16$. If
$S_D(v)\ge|D|-S_D(v)$, \cref{seedext:onevertex} bounds the separation
cost by $7B_D(v)$. Otherwise, $S_D(v)\le7B_D(v)$ and
$|D|\le16S_D(v)\le112B_D(v)$, which also bounds the separation cost.
Thus, for every threshold, the total cost between the initial and
later vertices is at most 112 times the corresponding sum of $p_{uv}$.

Now consider two later vertices $v,w$. If both join the same initial
cluster, the triangle inequality gives $d_{vw}<2R\le1/4$, and their
cost is $d_{vw}=p_{vw}$. If they join different initial clusters,
\cref{seedext:merge} and the triangle inequality give
$d_{vw}>1/2-2R\ge1/4$, so their separation cost is at most $3p_{vw}$.
If neither joins an initial cluster, the expected cost over $\cls{P}$ is
$2d_{vw}(1-d_{vw})\le2p_{vw}$.

It remains to consider the event that exactly one joins an initial
cluster. For a later vertex $v$, define
\[
 a(v)=\min_{C\in\cls{C}}\frac{S_C(v)}{|C|}.
\]
The triangle inequality implies $|a(v)-a(w)|\le d_{vw}$. Exactly one
vertex joins an initial cluster only if $R$ lies between these two
values. The threshold grid has spacing $1/(16m)$. For $d_{vw}>0$,
this event therefore has probability at most
\[
 \min\{1,16d_{vw}+1/m\}\le\min\{1,17d_{vw}\},
\]
because every positive $d_{vw}$ is at least $1/m$. When $d_{vw}=0$,
the two minima coincide, and the event is empty. If $d_{vw}\le1/2$,
the probability bound and a cost of at most one give an expected
contribution of at most $17p_{vw}$. If $d_{vw}>1/2$, the separation
cost itself is $1-d_{vw}=p_{vw}$. The preceding three cases are
disjoint and together contribute at most $3p_{vw}$. Hence every
later--later pair has expected cost at most $20p_{vw}\le112p_{vw}$.
Summing proves the lemma. The thresholds and their comparisons can be
represented by integers using $O(\log(mn))$ bits.
\end{proof}

\paragraph{Making the extension deterministic.}
The separation probabilities of the auxiliary extensions satisfy the
triangle inequality. They therefore define a metric-weighted instance
to which the irrevocable algorithm of Davies, Moseley and Newman
applies.

\begin{lemma}
\label{virt:lemma}
Every locally optimal clustering $\cls{C}$ of $V_s$ admits a
deterministic online extension $\outcls{t}$ that preserves all previously
assigned labels and satisfies
\[
 f_t(\outcls{t})-f_s(\cls{C})\le C_0(B_t-B_s)
\]
after every arrival $t\ge s$.
The extension runs in polynomial time in $t,m$ and applies also to
adaptive arrivals.
\end{lemma}
\begin{proof}
Let $\cls{Z}$ denote the random extension in \cref{seedext:additional}, and
let $a_{uv}$ be its probability of separating $u,v$. The separation
indicators of every clustering satisfy the triangle inequality, and
therefore their average $a$ satisfies it as well. When the second
endpoint arrives, compute $a_{uv}$ by enumerating the $m^2$ equally
likely threshold and input choices. Earlier pair weights remain fixed.

Run the cited irrevocable algorithm with negative weights $a_{uv}$
and positive weights $1-a_{uv}$. Initialize it by presenting the
vertices of $S$ in a fixed order. On these vertices, the auxiliary
weights are zero within an initial cluster and one between initial
clusters. The auxiliary optimum on $S$ is therefore zero, so the
algorithm returns exactly the initial clustering, up to renaming.
Reuse its original cluster labels.

Fix any later arrival time and let $\cls{D}$ be the algorithm's output.
For a clustering $\cls{X}$ of the current vertices, its auxiliary cost is
$f_a(\cls{X})=\mathbb E_{\cls{Z}}[d(\cls{X},\cls{Z})]$.
Let $E$ denote the expected original cost of $\cls{Z}$ on pairs with
at least one endpoint outside $S$. If $\cls{Z}'$ is an independent
copy of $\cls{Z}$ and $\cls{P}$ is an independent uniform original
input, the triangle inequality through $\cls{P}$, restricted to
these pairs, gives $\mathbb E[d(\cls{Z}',\cls{Z})]\le2E$.
Pairs contained in $S$ contribute zero because both extensions
preserve its clustering. Consequently,
$\min_{\cls{X}} f_a(\cls{X})\le2E$, and the competitive guarantee
implies $f_a(\cls{D})\le2\alpha_{\rm met}E$.

Another application of the triangle inequality on pairs involving a
later vertex bounds the additional original cost of $\cls{D}$ by
$E+f_a(\cls{D})$. By \cref{seedext:additional},
$E\le112(B_t-B_s)$, proving the claimed bound. These inequalities
hold for the vertices present after every arrival in the deterministic
algorithm, independently of how the arrival sequence is chosen.
\end{proof}

Now we are ready to complete the proof of
\cref{on:deterministic}.
\begin{proof}[Proof of \cref{on:deterministic}]
At each rebuild, use \cref{off:det} with accuracy $\varepsilon/2$.
Write $\alpha=601/500+\varepsilon/2$ for the offline
approximation ratio and $\tau=\varepsilon/2$ for the extension error
tolerance. While $B_t<1/2$, publish the exact majority clustering with
persistent labels, applying the majority argument in the proof of
\cref{sig:base} to all $m$ inputs.

At the first time $s$ with $B_s\ge1/2$, compute an offline initial
clustering and make it locally optimal. Extend it using
\cref{virt:lemma} while $B_t\le(1+\tau/C_0)B_s$. At the first
arrival violating this inequality, rebuild before publishing the
answer. Let $\outcls{t}$ denote the published clustering. Between rebuilds,
monotonicity of the optimum and $B_s\le\OPT_t$ give
\[
 f_t(\outcls{t})
 \le\alpha\OPT_s+C_0(B_t-B_s)
 \le(\alpha+\tau)\OPT_t
 \le(1.21+\varepsilon)\OPT_t.
\]
The same bound holds at a rebuild because the preparation never increases its cost.

Each rebuild changes any vertex's label at most once, and all
extensions preserve earlier labels. The positive values $B_s$ at
rebuilding times grow geometrically from at least $1/2$ to at most
$t^2/4$. Hence there are
$O((C_0/\tau)\log(t+2))=O(\varepsilon^{-1}\log(t+2))$ rebuilds through
time $t$, including the transition out of the majority stage.

All computations use only vertices already present. The auxiliary
weights have rational denominators dividing $m^2$ and can be computed
by enumerating the $m^2$ threshold/input choices. The cited metric
algorithm uses polynomial-time distance and average-distance
comparisons. Together with \cref{off:det} and the polynomial-time
local improvement procedure, this gives the claimed total running
time. Cluster labels are retained even when that algorithm changes a
cluster's representative. Every guarantee is deterministic and
therefore remains valid for adaptive arrivals.
\end{proof}

\subsubsection{Proof of the main online theorem}
\label{sec:analysis-online-proof}

In this subsection, we combine the guarantees for candidate costs,
selection, and label changes to prove \cref{on:loglog}.
We are now ready to prove \cref{on:loglog}.

\begin{proof}[Proof of \cref{on:loglog}]
Use the randomized algorithm of \cref{sec:algorithms-online} with
$\delta=\varepsilon/100$ and $\gamma=601/500$. The offline algorithm
of \cref{sec:offline}, with the confidence amplification in the proof
of \cref{off:linear}, is applied to each copy's sample at accuracy
$\delta$. Each call supplies an initial clustering
of sample approximation ratio $\gamma+\delta$ with the prescribed
failure probability $1/(4000J_0)$. The preparation in
\cref{sig:prepare} does not increase its cost, and the extension
bound of \cref{sig:extend,sig:base} applies whenever that copy is
active.

By \cref{lem:online-training,lem:online-eval} and a union bound,
their two events hold simultaneously with probability at least
$1-\zeta/2$. On this event, \cref{lem:online-eligible} bounds the
true cost of every eligible copy at every arrival. By
\cref{lem:online-recourse}, the probability of activating the
fallback is at most $\zeta/8$. No independence between these events
is needed. With probability at least $1-5\zeta/8\ge1-\zeta$, the
algorithm therefore publishes an eligible copy at every time $t$.
Writing $\outcls{t}$ for its published clustering, we obtain simultaneously
over all arrivals
\[
 f_t(\outcls{t})\le(\gamma+25\delta)\OPT_t
 =\left(\frac{601}{500}+\frac{\varepsilon}{4}\right)\OPT_t
 \le(1.21+\varepsilon)\OPT_t.
\]
The argument includes prefixes with zero optimum, as handled in
\cref{lem:online-training,lem:online-eval,lem:online-eligible}.

It remains to establish the claimed recourse bound on every
execution, including executions on which the competitive guarantee
fails. Since $k=O(\delta^{-2})$, the selection bound satisfies
\[
 A=O\bigl(\delta^{-3}h+
           \delta^{-1}\log(rgn^2)+\log(2/\zeta)\bigr).
\]
The definitions of $r$, $g$, and $b$ give
\[
 \log(rgn^2)
 =O\bigl(h+\log(1/\delta)+\log\log(8n/\zeta)\bigr).
\]
To absorb the failure-probability dependence, use
$\delta^{-1}\log x=O(\delta^{-2}+x)$ for $x\ge1$, with
$x=\log(8n/\zeta)$. Also
$\delta^{-1}\log(1/\delta)=O(\delta^{-2})$. Because $n\ge2$,
these estimates yield
\[
 A=O\bigl(\delta^{-3}\log(n+2)+\log(2/\zeta)\bigr)
  =O\bigl(\varepsilon^{-3}\log n+\log(2/\zeta)\bigr).
\]
Each vertex changes its label at most once per selection, and the
fallback recalled in \cref{sec:analysis-selection} preserves every
previously published label. Thus the bound
holds deterministically for every vertex, completing the proof.
\end{proof}

\section{Fully dynamic algorithm}
In this section, we consider the fully dynamic setting and show the following theorem.
\label{sec:dyn-band}
\DynamicMain*

Throughout, we use $ V_t $ to denote the active set at time $ t $.

As in the offline setting, the local-to-global arguments in~\cref{subsec:local.global} reduce the problem to maintaining a \clustering for a constant number of input \clusterings.
Let $ k $ be an odd constant.
In our following key lemma, we consider consensus clustering instances with $ k $ input \clusterings and an evaluation multiset $ \evaluationSet $ of \clusterings, all defined on the same vertex set $ V $.

\begin{lemma}\label{lem:oblivious.dynamic.small.input}
    Let $ k $ be an odd constant.
    There exists a randomized fully dynamic algorithm that, given a consensus clustering instance with $ k $ input \clusterings, an evaluation multiset $ \evaluationSet $, and $ 0<\tol\leq 1/8 $, under an oblivious sequence of vertex insertions and deletions:
    \begin{itemize}
        \item At each update time $ t $, maintains a \clustering $ \outcls $ satisfying $ \expt{\cost_t(\outcls)}\leq(601/500+\tol)\OPT_t $ together with the distances $ \dist{\outcls,\cls{P}} $ for every $ \cls{P}\in\evaluationSet $.
        \item Uses $ O_{k,\tol}(1+\card{\evaluationSet}) $ expected amortized time per update, and answers label and same-cluster queries in worst-case $ O(1) $ time.
    \end{itemize}
\end{lemma}

We refer to the algorithm in~\cref{lem:oblivious.dynamic.small.input} as $ \ObsDynSampleSolve $.
We prove~\cref{thm:dyn-band} assuming~\cref{lem:oblivious.dynamic.small.input}.
We assume that the number of updates $ \nupdate $ is known in advance, and we discuss how to remove this assumption in~\cref{rem:dynamic.nupdate.unknown}.

\NewDocumentCommand{\trialIdxSet}{g}{%
    \mathcal{T}\IfValueT{#1}{_{#1}}%
} %
\begin{proof}[Proof of~\cref{thm:dyn-band}]
    Denote the input instance by $ m $ \clusterings $ \inpcls{1}, \inpcls{2}, \dots, \inpcls{m} $ over the vertex set $ V $.
    Fix an oblivious sequence of at most $ \nupdate $ updates, where $ \nupdate\geq 1 $, and set $ \tol=\varepsilon/8 $ for $ 0<\varepsilon<1 $.
    Let $ k $ be the least odd integer at least $ 25/\tol^2 $, set $ \delta=\tol/8 $, $ T=\left\lceil\frac{3}{\delta}\ln\frac{2\nupdate}{\zeta}\right\rceil, \card{\evaluationSet}=\left\lceil\frac{2}{\delta^2}\ln\frac{4\nupdate T^2}{\zeta}\right\rceil $.

    Consider the following~\cref{alg:oblivious.dynamic}: at initialization, sample $ T $ independent multisets $ \trialIdxSet{1}, \trialIdxSet{2}, \cdots, \trialIdxSet{T} $ of $ k $ indices of input \clusterings each, and a separate evaluation multiset $ \evaluationSet $ of $ \card{\evaluationSet} $ indices of input \clusterings.
    Each sample is drawn uniformly with replacement from $ \{ 1,2,\dots, m \} $.
    For each multiset $ \trialIdxSet{i} $, maintain a \clustering $ \outcls{i} $ by running $ \ObsDynSampleSolve $ on $ \trialIdxSet{i} $ and $ \evaluationSet $ through the updates.
    After each update, the solution to the whole input instance, restricted to the active set, is the candidate $ \outcls{i} $ with the smallest cost to $ \evaluationSet $.

    \begin{algorithm2e}[htbp]
        \DontPrintSemicolon
        \caption{Fully dynamic consensus clustering against an oblivious adversary}
        \label{alg:oblivious.dynamic}
        Draw $ T $ independent multisets $ \trialIdxSet{1},\trialIdxSet{2}, \cdots, \trialIdxSet{T} $, where each $ \trialIdxSet{i} $ contains $ k $ indices drawn independently and uniformly with replacement from $ \{1,\ldots,m\} $

        Sample an evaluation set $ \evaluationSet $, which is a multi set of $ \left\lceil\frac{2}{\delta^2}\ln\frac{4\nupdate T^2}{\zeta}\right\rceil $ indices drawn independently and uniformly with replacement from $ \{1,\ldots,m\} $

        \ForEach{update $ t $}{
            \ForEach{$ i\in \{ 1,2, \dots, T \} $}{
                Maintain a solution $ (\outcls{i}, d_{i}) $ via $ \ObsDynSampleSolve(\trialIdxSet{i}, \evaluationSet) $, where $ d_{i} = \frac{1}{\card{\evaluationSet}}\sum_{j\in \evaluationSet} \dist{\outcls{i}, \inpcls{j|V_t}} $
            }

            $ \outcls \gets \outcls{i} $ with min $ d_{i} $  \tcp*{the solution at time $ t $}
        }
    \end{algorithm2e}

    \noindent\textbf{Approximation ratio.}
    Fix an update $ t $.
    The oblivious update sequence fixes $ V_t $ before sampling, and conditional on a copy's $ k $ inputs, \cref{lem:oblivious.dynamic.small.input} gives an expected approximation ratio of $ 601/500+\tol $ on those inputs.
    Applying~\cref{lem:local.to.global} with tolerance $ \tol $ gives an expected approximation ratio of $ \gamma=601/500+2\tol $ on the full instance at time $ t $.
    Since the candidates are independent of $ \evaluationSet $, the candidate-selection bound from the proof of~\cref{lem:select-simple} applies at this update.
    With our choices of $ T $ and $ \card{\evaluationSet} $, the probability that the selected candidate exceeds ratio $ \gamma+6\delta $ is at most
    \begin{align*}
        e^{-\delta T/3}+2T^2e^{-\card{\evaluationSet}\delta^2/2}
        \leq \frac{\zeta}{2\nupdate}+\frac{\zeta}{2\nupdate}
        =\frac{\zeta}{\nupdate}.
    \end{align*}
    A union bound over the updates gives this ratio simultaneously with probability at least $ 1-\zeta $.
    Since $ \delta=\tol/8 $ and $ \tol=\varepsilon/8 $, we have $ \gamma+6\delta\leq 601/500+8\tol=601/500+\varepsilon<1.21+\varepsilon $.

    \noindent\textbf{Update time and queries.}
    By~\cref{lem:oblivious.dynamic.small.input}, maintaining all $ T $ copies takes $ O_{k,\tol}(T(1+\card{\evaluationSet})) $ expected amortized time per update, and scanning their estimated costs takes $ O(T) $ additional time.
    Since both $ T $ and $ \card{\evaluationSet} $ are $ O_{\varepsilon}(\log((\nupdate+2)/\zeta)) $, these bounds give the claimed update time and space.
    Each query uses the selected copy and takes worst-case $ O(1) $ time.
\end{proof}

\begin{remark}\label{rem:dynamic.nupdate.unknown}
    When the number of updates is unknown, we divide the sequence into phases of doubling length.
    Phase $ j $ consists of updates $ 2^j $ through $ 2^{j+1}-1 $, for $ j=0,1,\ldots $.
    At the start of phase $ j $, we initialize a new copy of the algorithm by inserting the currently active vertices in their order of arrival.
    We then use this copy for all $ 2^j $ updates in the phase.
    At most $ 2^j-1 $ vertices are active before update $ 2^j $, so the copy processes fewer than $ 2^{j+1} $ updates, including the initialization.

    We therefore run the algorithm in phase $ j $ with update bound $ \nupdate=2^{j+1} $ and failure probability $ \zeta/2^{j+1} $.
    By a union bound, the probability that the approximation guarantee fails at any update is at most $ \sum_{j\geq 0}\zeta/2^{j+1}=\zeta $.
    Through update $ t $, the initializations require fewer than $ \sum_{j=0}^{\lfloor\log_2 t\rfloor}2^j\leq 2t $ insertions in total.
    For every phase that starts by update $ t $, we have $ 2^{j+1}\leq 2t $, so the expected amortized cost per update processed by its copy is $ O_{\varepsilon}(\log^2((t+2)/\zeta)) $.
    Since the copies process at most $ 2t $ initialization insertions in addition to the first $ t $ updates, the same amortized bound holds for the original sequence.
\end{remark}

\subsection{Algorithm \texorpdfstring{$ \ObsDynSampleSolve $}{ObliviousDynamic}}\label{sub:oblivious.dynamic.algorithm} 

In the rest of this section, we present $ \ObsDynSampleSolve $ and prove its guarantees in~\cref{lem:oblivious.dynamic.small.input}.
The input to $ \ObsDynSampleSolve $ is a consensus clustering instance with $ k $ \clusterings and an evaluation multiset $ \evaluationSet $ of \clusterings, all on the same vertex set $ V $.
We denote the $ k $ input \clusterings by $ \inpcls{1},\inpcls{2},\ldots,\inpcls{k} $.
The \clusterings are revealed one vertex at a time as vertices are inserted.
When a vertex $ v $ is inserted, it reveals its list of labels in the $ k $ input \clusterings and its label in each \clustering in $ \evaluationSet $.
After each insertion or deletion at time $ t $, $ \ObsDynSampleSolve $ maintains a candidate \clustering $ \outcls $ for $ \inpcls{1|V_{t}},\inpcls{2|V_{t}},\ldots,\inpcls{k|V_{t}} $ and the distance from $ \outcls $ to each \clustering in $ \evaluationSet_{|V_{t}} $.

We omit the restriction to $ V_t $ from the notation when $ t $ is clear from context.

At a high level, $ \ObsDynSampleSolve $ follows~\cref{alg:offline} in forming \atom clusters and clustering each remaining group separately.
On the current active set, it maintains the input clusters, \atom sets, and groups, together with their sizes.
For an \atom set $ A_{\clslabel} $ of size $ \atomSetSize{\clslabel} $, let $ s_{\clslabel} $ be the size of the largest input cluster containing $ A_{\clslabel} $.
The offline algorithm selects $ A_{\clslabel} $ to form an \atom cluster $ \atomCls{\clslabel} $ if $ s_{\clslabel}\leq(1+\theta)\atomSetSize{\clslabel} $.
The dynamic algorithm maintains $ (1+\lambda) $-approximations $ \est{\atomSetSize}_{\clslabel} $ and $ \est{s}_{\clslabel} $ of these two sizes and selects $ A_{\clslabel} $ if $ \est{s}_{\clslabel}\leq(1+\theta)\est{\atomSetSize}_{\clslabel} $.
Using these estimates allows us to retest $ A_{\clslabel} $ for selection only when the size of the set or of one of its $ k $ containing input clusters differs from its stored estimate by a factor greater than $ 1+\lambda $.
We show in~\cref{lem:dynamic-centers} that the resulting \atom clusters are disjoint.
For each group $ \group{b} $, the offline algorithm calls $ \BandSeed $ to compute a \clustering $ \cls{C}_b $.
In the dynamic setting, recomputing $ \cls{C}_b $ whenever a vertex enters or leaves $ \group{b} $ would be too costly.
After each call to $ \BandSeed $, $ \ObsDynSampleSolve $ counts each entry into and each exit from $ \group{b} $.
It calls $ \BandSeed $ again when this count exceeds $ \mu $ times the size of $ \group{b} $ at the previous call.
Each call to $ \BandSeed $ is a \emph{rebuild} of $ \group{b} $.
Between rebuilds, vertices entering $ \group{b} $ receive fresh singleton labels, and vertices leaving $ \group{b} $ are removed from $ \cls{C}_b $.

\subsubsection{Data structures for \texorpdfstring{$ \ObsDynSampleSolve $}{DynamicCluster}.}\label{subsub:description_of_texorpdfstring_obsdynsamplesolve_dynamiccluster_}
Let $ \inpcls{i,h} $ denote the nonempty cluster of $ \inpcls{i} $ with label $ h $.
At each time $ t $, three dictionaries store the records for nonempty input clusters $ \inpcls{i,h} $, \atom sets $ A_{\clslabel} $, and groups $ \group{b} $, keyed by $ (i,h) $, $ \clslabel $, and $ b $, respectively.

\begin{itemize}
    \item \textit{Record of an input cluster.}
    The record for $ \inpcls{i,h} $ stores its doubly linked vertex list, its size $ \inpclsSz{i,h}=\card{\inpcls{i,h}} $, and its size estimate $ \estInpClsSz{i,h} $.
    It also stores a pointer to the record of a selected \atom set contained in $ \inpcls{i,h} $, or a null pointer if there is none.
    We show in~\cref{lem:dynamic-centers} that each input cluster contains at most one selected \atom set.
    \item \textit{Record of an \atom set.}
    The record for $ \atomSet{\clslabel} $ stores its vertex list (a doubly linked list of its active vertices), its size $ \atomSetSize{\clslabel} $, its size estimate $ \est{\atomSetSize}_{\clslabel} $, and whether it is selected.
    The largest input cluster containing the set has size $ s_{\clslabel}=\max_{i\in[k]}\inpclsSz{i,\clslabel_i} $, and its estimate $ \est{s}_{\clslabel} = \max_{i\in[k]}\estInpClsSz{i,\clslabel_i} $ is the maximum of the corresponding $ k $ stored estimates.
    \item \textit{Record of an active vertex.}
    Each active vertex stores its list of labels, a pointer to its current \atom cluster or group, and its label in $ \outcls $.
    Its record also stores pointers to its entries in the vertex lists of its $ k $ input clusters, its \atom set, and its group, if any.

    \item \textit{Record of a group.}
    The record for each nonempty group $ \group{b} $ stores its doubly linked vertex list, its current \clustering $ \cls{C}_b $, its size $ \card{S_b} $ at the most recent rebuild, and the number $ e_b $ of entries and exits since that rebuild.
\end{itemize}
These records allow us to add or remove a vertex in $ O(1) $ time per vertex list.
Every record at their initialization has their data set to zero or empty as appropriate.

\subsubsection{Description of \texorpdfstring{$ \ObsDynSampleSolve $}{ObliviousDynamic}.}\label{subsubs:description.of.obsdynsamplesolve.dynamic}
As in~\cref{sec:size-bands}, set $ \theta=\tol/(64k^2) $, $ c=\theta/(3k) $, and $ L=\left\lceil\frac{16k}{\tol}\left(\log_2\left\lceil\frac{64k^2}{\tol}\right\rceil+4\right)\right\rceil $, $ K=2^{L+2} $.
Additionally, set $ \lambda=\theta/16 $ and $ \mu=\tol c/(128K) $.

\newcommand{\updateLabel}{\mathcal{L}}
At initialization, $ \ObsDynSampleSolve $ samples a uniform shift $ j $ from $ \{0,\ldots,L-1\} $.
Upon the insertion or deletion of a vertex $ v $ with list of labels $ \updateLabel = \clslabel(v) $, the algorithm performs the following four steps.

\phantomsection\label{step:update-sizes-and-estimates}
\paragraph{Step 1. Update sizes and refresh estimates.}
We add $ v $ to the vertex lists of its \atom set $ \atomSet{\updateLabel} $ and its $ k $ input clusters $ \inpcls{i,\updateLabel_i} $, $ i\in[k] $, on insertion and remove it from these lists on deletion.
We update the sizes of the \atom set $ \atomSet{\updateLabel} $ and its $ k $ input clusters $ \inpcls{i,\updateLabel_i} $, $ i\in[k] $: increase by one on insertion and decrease them by one on deletion.
The records of $ A_{\updateLabel} $ and $ \inpcls{i,\updateLabel_{i}} $ are accessed through their corresponding dictionaries, using $ v $'s list of labels as keys.

In the record of $ A_{\updateLabel} $, if $ \atomSetSize{\updateLabel} > (1+\lambda)\est{\atomSetSize}_{\updateLabel} $ or $ \est{\atomSetSize}_{\updateLabel} > (1+\lambda)\atomSetSize{\updateLabel} $, update $ \est{\atomSetSize}_{\updateLabel} \gets \atomSetSize{\updateLabel} $.
Similarly, for each $ i\in[k] $, if $ \inpclsSz{i,\updateLabel_i} > (1+\lambda)\estInpClsSz{i,\updateLabel_i} $ or $ \estInpClsSz{i,\updateLabel_i} > (1+\lambda)\inpclsSz{i,\updateLabel_i} $, update $ \estInpClsSz{i,\updateLabel_i} \gets \inpclsSz{i,\updateLabel_i} $.

We refer to the update of size estimates as a \emph{refresh}, and create a set $ \refreshList $ of clusters $ \inpcls{i,\updateLabel_i} $ whose size estimates are refreshed in this update.

\phantomsection\label{step:oblivious-selection}
\paragraph{Step 2. Update \atom clusters and group assignments.}
We first determine which \atom sets become selected or cease to be selected after~\hyperref[step:update-sizes-and-estimates]{Step~1}.
A set $ \atomSet{\clslabel} $ is selected exactly when it is nonempty and $ \est{s}_{\clslabel}\leq(1+\theta)\est{\atomSetSize}_{\clslabel} $.
We check this condition on $ \atomSet{\updateLabel} $ if its own size estimate was refreshed and it is still nonempty, and on every \atom set contained in an input cluster in $ \refreshList $.
To perform these checks, we scan the vertex list of each input cluster in $ \refreshList $ and use each vertex's list of labels to look up its \atom set in the dictionary.
We collect the distinct \atom sets found in these scans.
We also include $ \atomSet{\updateLabel} $ if its size estimate was refreshed and it is still nonempty.
The $ \est{s}_{\clslabel}\leq(1+\theta)\est{\atomSetSize}_{\clslabel} $ condition is checked for each collected set.
When an \atom set ceases to be selected, we clear the pointer to it in each input cluster containing it.
When an \atom set becomes selected, we set the pointer in each of its $ k $ input clusters to that set.

After that, we form an \atom cluster with a fresh label in $ \outcls $ for each newly selected set and dissolve the \atom clusters of sets that cease to be selected.
Each set that remains selected keeps its \atom cluster and its label.
Consider the inserted vertex $ v $, if any, and every vertex in an input cluster that either belongs to $ \refreshList $ or has changed its pointer to a selected \atom set.
For each such vertex, if more than half of its $ k $ input clusters point to the same selected set $ A_{\clslabel} $, we assign the vertex to $ \atomCls{\clslabel} $ and give it that cluster's label in $ \outcls $.
Otherwise, we add the vertex to $ \group{b} $ if it does not already belong to that group, where $ b=\floor{(\floor{\log_2\est{s}_{\clslabel'}}+j)/L} $ and $ \clslabel' $ is the vertex's list of labels.
Whenever a vertex enters a group, we add it to the group's vertex list and give it a fresh singleton label in $ \outcls $.
If a vertex in $ \group{b} $ is deleted, moves to an \atom cluster, or enters a different group, we remove it from the vertex list of $ \group{b} $.
Each time a vertex enters or leaves $ \group{b} $, we increment $ e_b $ by one.

\phantomsection\label{step:oblivious-rebuild}
\paragraph{Step 3. Rebuild the affected groups.}
For each group $ \group{b} $ for which $ e_b $ increased in~\hyperref[step:oblivious-selection]{Step~2}, we discard its record if the group is empty.
If the group is nonempty and $ e_b>\mu\card{S_b} $, we rebuild it by $ \cls{C}_b=\BandSeed(\group{b},\min\{D_b,\card{\group{b}}\},\mu) $, where $ D_b=2^{(b+1)L-j+1} $.
At each rebuild, we give every cluster in $ \cls{C}_b $ a fresh label in $ \outcls $.
We complete the rebuild by setting $ \card{S_b}\gets\card{\group{b}} $ and $ e_b\gets 0 $.

This step completes the update of the solution $ \outcls $ at time $ t $.
It remains to update its distance to each \clustering in $ \evaluationSet $.

\phantomsection\label{step:oblivious-cost}
\paragraph{Step 4. Update the distance to \texorpdfstring{$ \evaluationSet $}{evaluationSet}.}
For each vertex that remains active and changes label in~\hyperref[step:oblivious-selection]{Step~2} or~\hyperref[step:oblivious-rebuild]{Step~3}, we record its label at time $ t-1 $ and its final label in $ \outcls $ after~\hyperref[step:oblivious-rebuild]{Step~3}.
We apply~\cref{lem:maintain-clustering-distance} using these label changes and the final label of $ v $ on insertion or its former label on deletion.
The average of the updated distances gives the estimated cost of $ \outcls $.

\subsubsection{Invariant maintained by \texorpdfstring{$ \ObsDynSampleSolve $}{ObliviousDynamic}}\label{subsub:invariant.maintained.by.ObliviousDynamic} 
We demonstrate the invariants and properties maintained by $ \ObsDynSampleSolve $.
\begin{lemma}\label{lem:size.is.maintained}
    After each update, $ \ObsDynSampleSolve $ maintains the exact sizes of all nonempty input clusters and \atom sets.
    For every nonempty input cluster or \atom set of size $ z $, its stored estimate satisfies $ z/(1+\lambda)\leq\est{z}\leq(1+\lambda)z $.
    For each nonempty \atom set $ \atomSet{\clslabel} $, we also have $ s_{\clslabel}/(1+\lambda)\leq\est{s}_{\clslabel}\leq(1+\lambda)s_{\clslabel} $.
\end{lemma}
\begin{proof}
    Initially the vertex set is empty.
    Suppose the claims hold before the insertion or deletion of $ v $ with list of labels $ \updateLabel $.
    Among the input clusters and \atom sets, only $ \atomSet{\updateLabel} $ and the $ k $ input clusters containing $ v $ gain or lose a vertex, and~\hyperref[step:update-sizes-and-estimates]{Step~1} adjusts each of their sizes by one accordingly.
    For each such set that is nonempty after the update,~\hyperref[step:update-sizes-and-estimates]{Step~1} sets $ \est{z}=z $ if either inequality in the statement fails.
    Therefore, $ \ObsDynSampleSolve $ maintains the exact sizes of all nonempty input clusters and \atom sets, and for such sets or clusters of size $ z $,  its stored estimate satisfies $ z/(1+\lambda)\leq\est{z}\leq(1+\lambda)z $.

    Applying this bound, for each nonempty \atom set $ \atomSet{\clslabel} $, we have
    \begin{align}
        \frac{s_{\clslabel}}{1+\lambda}
        = \max_{i\in[k]} \frac{\inpclsSz{i,\clslabel_i}}{1+\lambda}
        \leq \max_{i\in[k]} \estInpClsSz{i,\clslabel_i}
        = \est{s}_{\clslabel}
        \leq (1+\lambda)\max_{i\in[k]} \inpclsSz{i,\clslabel_i}
        = (1+\lambda)s_{\clslabel}. \nonumber
    \end{align}
\end{proof}

\begin{lemma}\label{lem:dynamic-centers}
    Under the selection rule in \hyperref[step:oblivious-selection]{Step~2}, each input cluster contains at most one selected \atom{} set.
    Consequently, the \atom{} clusters are pairwise disjoint.
\end{lemma}
\begin{proof}
    Suppose two distinct selected \atom{} sets $ \atomSet{\ell} $ and $ \atomSet{\ell'} $ are contained in the same input cluster $ C $.
    Since the sets are disjoint and $ \atomSet{\ell} $ is selected, the size bounds in~\cref{lem:size.is.maintained} give
    \begin{align}
        a_\ell+a_{\ell'}&\leq\card{C}\leq s_\ell
        \leq(1+\lambda)\est{s}_\ell \nonumber\\
        &\leq(1+\lambda)(1+\theta)\est{a}_\ell
        \leq(1+\lambda)^2(1+\theta)a_\ell
        \leq(1+2\theta)a_\ell, \nonumber
    \end{align}
    where the last inequality uses $ \lambda=\theta/16 $ and $ \theta\leq1/512 $.
    Subtracting $ a_\ell $ gives $ a_{\ell'}\leq2\theta a_\ell $.
    Similarly, we can show that $ a_\ell\leq2\theta a_{\ell'} $.
    Since $ 0<2\theta<1 $, these two inequalities yield a contradiction.

    A vertex $ v\in\atomCls{\ell} $ either belongs to $ \atomSet{\ell} $ or is a positive neighbor of that set.
    In either case, $ v $ is co-clustered with the entire set in a strict majority of the inputs.
    If $ v $ belonged to two \atom{} clusters, the two majorities would overlap in at least one input.
    The cluster containing $ v $ in that input would then contain both selected \atom{} sets, a contradiction.
\end{proof}


\subsection{Approximation ratio}
We prove the approximation guarantee in~\cref{lem:oblivious.dynamic.small.input}.
Fix an update $ t $ of the oblivious sequence, and let $ \outcls{t} $ be the \clustering produced by $ \ObsDynSampleSolve $ after the update $ t $.
It suffices to show that $ \expt{\cost_t(\outcls{t})}\leq(601/500+\tol)\OPT_t $.

Let $ R $ be the vertices of $ V_t $ outside the \atom clusters, as in~\cref{sec:offline}.
\begin{align}
    \cost_t(\outcls{t})
    &= \underbrace{\sum_{\substack{e\in\binom{V_t}{2}\\e\not\subseteq R}} c_e(\outcls{t})}_{\PreClsCost}
    + \underbrace{\sum_{b<b'}\sum_{\substack{u\in\group{b}\\v\in\group{b'}}} \weightminor{uv}}_{\GroupCost}
    + \underbrace{\sum_b \cost_{\group{b}}(\cls{C}_b)}_{\BandSeedCost}. \nonumber
\end{align}
For any subset $ X\subseteq V_t $, let $ \OPT_X $ denote the minimum consensus clustering cost for the $ k $ input \clusterings restricted to $ X $.
By~\cref{lem:dynamic-centers}, each selected \atom set satisfies $ s_\ell-a_\ell\leq2\theta a_\ell $.
Using the same argument as in the proof of~\cref{lem:atom-cluster-cost} with $ 2\theta $ in place of $ \theta $, we obtain
\begin{align}
    \PreClsCost + \OPT_R &\leq \OPT_t + 2k^2\theta\summweight. \label{eq:dynamic-atom-cost}
\end{align}
Similarly, the argument from the proof of~\cref{lem:band-cuts}, adjusted for the stored size estimates, gives
\begin{align}
    \mathbb{E}_j\!\left[\GroupCost + \sum_b \OPT_{\group{b}}\right] &\leq \OPT_R + \tol\summweight/8. \label{eq:dynamic-between-groups}
\end{align}
It remains to bound $ \sum_b \cost_{\group{b}}(\cls{C}_b) $ between rebuilds.

\begin{lemma}\label{lem:dynamic-band}
    Fix a shift and a completed update, and let $ \OPT_{\group{b}} $ denote the optimum sampled cost on the current group $ \group{b} $.
    Suppose each group is rebuilt on its vertex set $ S_b $ with expected cost at most $ \alpha\OPT_{S_b}+\mu\card{S_b}D_b $, where $ 1\leq\alpha\leq2 $.
    On an oblivious update sequence, the cost within groups satisfies
    \begin{align}
        \expt{\sum_b\cost_{\group{b}}(\cls{C}_b)}
        \leq \alpha\sum_b\OPT_{\group{b}}+\tol\summweight/8. \nonumber
    \end{align}
\end{lemma}
\begin{proof}
    Fix a current group $ \group{b} $; let $ S_b $ be its vertex set at the last rebuild, and let $ H_b $ be the vertices that stayed in the group throughout.
    At the rebuild and at the current update, every vertex in the group has input-cluster sizes at most $ D_b $, so adding it as a singleton increases the sampled cost by at most $ D_b $.
    Restricting a current optimum to $ H_b $ and adding the vertices of $ S_b\setminus H_b $ as singletons gives $ \OPT_{S_b}\leq\OPT_{\group{b}}+\card{S_b\setminus H_b}D_b $.
    The maintained \clustering restricts the rebuild output to $ H_b $ and assigns singletons to $ \group{b}\setminus H_b $.
    Each vertex of $ S_b\setminus H_b $ accounts for an exit and each vertex of $ \group{b}\setminus H_b $ for an entry, so the sum of these counts is at most $ e_b $, even if a vertex leaves and returns.
    On an oblivious sequence, the sample and shift fix these sets and the rebuild time independently of the rounding, so the rebuild guarantee gives
    \begin{align}
        \expt{\cost_{\group{b}}(\cls{C}_b)}
        &\leq \alpha\OPT_{\group{b}}+(\alpha e_b+\mu\card{S_b})D_b
        \leq \alpha\OPT_{\group{b}}+6\mu\card{\group{b}}D_b. \nonumber
    \end{align}
    The last inequality uses $ e_b\leq\mu\card{S_b} $ and $ \card{\group{b}}\geq(1-\mu)\card{S_b}\geq\card{S_b}/2 $ at a completed update.
    If the rebuild guarantee holds on every execution, the same comparisons hold for the realized sets and costs without taking expectations.

    To sum the errors, observe that every remaining \atom set was unselected, so $ a_\ell<(1+\lambda)^2s_\ell/(1+\theta) $ and hence $ s_\ell-a_\ell\geq\theta s_\ell/3 $.
    The counting argument of~\cref{lem:group-size-bounds} therefore still gives $ \sum_{u\in R}s_{\clslabel(u)}\leq2\summweight/c $, where $ R $ is the set of vertices outside the \atom clusters.
    For a vertex of group $ \group{b} $, the stored size lies in $ [2^{bL-j},2^{(b+1)L-j}] $, so its true size satisfies $ s_{\clslabel(u)}\leq D_b\leq K s_{\clslabel(u)} $.
    Summing as in~\cref{lem:group-size-bounds} bounds the total additive error by $ 6\mu\sum_b\card{\group{b}}D_b\leq12\mu K\summweight/c\leq\tol\summweight/8 $.
\end{proof}

\begin{proof}[Proof of approximation guarantee of~\cref{lem:oblivious.dynamic.small.input}]
    Set $ \alpha=601/500 $.
    By~\cref{band:linear-seed}, rebuilding $ S_b $ with $ \BandSeed $ at tolerance $ \mu $ gives expected cost at most $ \alpha\OPT_{S_b}+\mu\card{S_b}D_b $.
    This enables us to apply~\cref{lem:dynamic-band} for each shift $ j $, giving $ \expt{\sum_b\cost_{\group{b}}(\cls{C}_b)} \leq \alpha\sum_b\OPT_{\group{b}}+\tol\summweight/8$ .
    Thus
    \begin{align}
        \expt{\cost_t(\outcls{t})}
        &\leq \alpha\left(\PreClsCost
            + \mathbb{E}_j\!\left[\GroupCost+\sum_b\OPT_{\group{b}}\right]\right)
            + \tol\summweight/8 \nonumber\\
        &\leq \alpha\left(\PreClsCost+\OPT_R+\tol\summweight/8\right)
            + \tol\summweight/8
             \nonumber\\
        &\leq \alpha\OPT_t
            + \left[\alpha(2k^2\theta+\tol/8)+\tol/8\right]\summweight
            , \nonumber
    \end{align}
    where the second inequality follows from~\eqref{eq:dynamic-between-groups} and the last follows from~\eqref{eq:dynamic-atom-cost}.
    Since $ 2k^2\theta=\tol/32 $ and $ \alpha\leq2 $, the coefficient of $ \summweight $ is at most $ 7\tol/16 $.
    Using $ \summweight\leq\OPT_t $ yields $ \expt{\cost_t(\outcls{t})}\leq(601/500+\tol)\OPT_t $.
\end{proof}

\subsection{Time Complexity}
\begin{lemma}\label{lem:dynamic-work}
    $ \ObsDynSampleSolve $ has expected amortized update time $ O_{k,\tol}(1+\card{\evaluationSet}) $, and answers label and same-cluster queries in worst-case $ O(1) $ time.
\end{lemma}
\begin{proof}
    $ \ObsDynSampleSolve $ maintains the solution \clustering $ \outcls $ by updating the labels of vertices that change clusters.
    This representations supports label queries and same-cluster queries in $ O(1) $ time.

    It remains to bound the expected amortized update time.
    We sum the work of each step over the first $ t $ updates.

    \noindent\textbf{\hyperref[step:update-sizes-and-estimates]{Step~1. Update sizes and refresh estimates.}}
    Using $ \updateLabel $, we can access the records of $ \atomSet{\updateLabel} $ and its $ k $ input clusters in $ O_k(1) $ expected time.
    For each record, updating the vertex list and size, checking the refresh condition, and refreshing the estimate if needed take $ O_k(1) $ expected amortized time.
    Adding the refreshed input clusters to $ \refreshList $ takes $ O_k(1) $ additional time per update, so this step takes $ O_k(t) $ total expected time.

    \noindent\textbf{\hyperref[step:oblivious-selection]{Step~2. Update \atom clusters and group assignments.}}
    We bound the total length of the vertex lists scanned over the first $ t $ updates.
    First consider the scans of the input clusters in $ \refreshList $.
    For each refresh $ r $ of an input cluster or an \atom set, let $ z_r $ be its current size and let $ d_r $ be the number of insertions and deletions in that set since its previous refresh, counting from size zero for its first refresh.
    If the previous estimate was $ h $, the refresh condition gives either $ z_r>(1+\lambda)h $ or $ h>(1+\lambda)z_r $.
    In either case, $ d_r\geq |z_r-h|\geq \lambda z_r/(1+\lambda) $.
    Each update contributes to at most $ k+1 $ of the terms $ d_r $, one for each of its $ k $ input clusters and one for its \atom set.
    Thus, summing over all refreshes during the first $ t $ updates, we have
    \begin{align}\label{eq:dynamic-refresh-sum}
        \sum_r z_r
        \leq \frac{1+\lambda}{\lambda}\sum_r d_r
        \leq \frac{1+\lambda}{\lambda}(k+1)t
        = O_k(t/\lambda).
    \end{align}
    This bounds the total length of the lists scanned in $ \refreshList $.

    \newcommand{\checkSet}[1]{\mathrm{Ch}_{#1}}
    Next consider the scans of input clusters whose pointers change.
    For an \atom set of current size $ a $ that becomes selected or ceases to be selected, the selection condition held immediately after or before the update, respectively.
    By~\cref{lem:size.is.maintained}, at that time each of its $ k $ input clusters had size at most $ (1+\lambda)^2(1+\theta) $ times the size of the \atom set.
    A single update changes each size by at most one, so updating the pointers and scanning these lists costs $ O_k(a+1) $.
    Let $ \checkSet{t} $ contain one pair $ (u,A) $ for each \atom set $ A $ checked at update $ u\leq t $, including any previously selected set that becomes empty, and let $ a_{u,A} $ be its size after that update.
    Within a refreshed input cluster of size $ z_r $, the nonempty \atom sets are disjoint, so their sizes plus one sum to at most $ 2z_r $.
    A nonempty set checked separately after its own refresh contributes $ z_r+1\leq 2z_r $, and at most one \atom set becomes empty per update.
    Summing over $ \checkSet{t} $ gives
    \begin{align}\label{eq:dynamic-check-sum}
        \sum_{(u,A)\in \checkSet{t} }(a_{u,A}+1)
        \leq 2\sum_r z_r+t
        = O_k(t/\lambda).
    \end{align}
    Each check takes $ O_k(1) $ time, and a change in selection incurs the additional $ O_k(a_{u,A}+1) $ work bounded above.
    Thus the checks and the scans of input clusters whose pointers change take $ O_k(t/\lambda) $ total expected time.

    For each distinct vertex in the scanned lists and for the inserted vertex, checking its $ k $ pointers and computing its group index take $ O_k(1) $ time.\footnote{For the group index $ b $ of $ \group{b} $, recall that $ b=\floor{(\floor{\log_2\est{s}_{\clslabel'}}+j)/L} $, where $ \est{s}_{\clslabel'} $ is the maximum of the estimates of the vertex's $ k $ input clusters.
    We can therefore take the maximum of their stored logarithms, storing $ \floor{\log_2 z_r} $ at each nonempty input-cluster refresh within the $ O(z_r) $ scan time.}
    Each such vertex can leave at most one group, enter at most one group, and change its label at most once in this step.
    Updating the corresponding lists, values of $ e_b $, and labels takes $ O_k(1) $ expected amortized time per vertex.

    By~\eqref{eq:dynamic-refresh-sum} and~\eqref{eq:dynamic-check-sum}, the two scans together visit $ O_k(t/\lambda) $ vertices in total, including repeated visits.
    Hence~\hyperref[step:oblivious-selection]{Step~2} takes $ O_{k,\tol}(t) $ total expected time and causes $ O_{k,\tol}(t) $ group entries, exits, and label changes in total.

    \noindent\textbf{\hyperref[step:oblivious-rebuild]{Step~3. Rebuild the affected groups.}}
    Each group $ \group{b} $ checked in this step had at least one entry or exit in~\hyperref[step:oblivious-selection]{Step~2}.
    Let $ M_t $ be the total number of group entries and exits over the first $ t $ updates.
    The analysis of~\hyperref[step:oblivious-selection]{Step~2} gives $ M_t=O_{k,\tol}(t) $, and the total number of group checks is at most $ M_t $.

    Among these groups, we rebuild each nonempty group $ \group{b} $ with $ e_b>\mu\card{S_b} $, so $ \card{\group{b}}\leq\card{S_b}+e_b\leq(1+1/\mu)e_b $.
    By~\cref{band:linear-seed}, rebuilding takes $ O_{k,\tol}(\card{\group{b}}) $ expected time.
    Let $ \mathcal{B}_t $ be the set of rebuilds during these updates, and let $ n_r $ and $ e_r $ denote the values of $ \card{\group{b}} $ and $ e_b $ immediately before rebuild $ r $ of group $ \group{b} $.
    Since $ e_b $ counts entries and exits since the group's creation or most recent rebuild, each entry or exit contributes to at most one term in $ \sum_{r\in\mathcal{B}_t}e_r $.
    It follows that
    \begin{align*}
        \sum_{r\in\mathcal{B}_t} n_r
        \leq (1+1/\mu)\sum_{r\in\mathcal{B}_t} e_r
        \leq (1+1/\mu) M_t
        = O_{k,\tol}(t).
    \end{align*}
    Each rebuild $ r $ changes at most $ n_r $ labels, so \hyperref[step:oblivious-rebuild]{Step~3} takes $ O_{k,\tol}(t) $ total expected time and causes $ O_{k,\tol}(t) $ label changes.

    \noindent\textbf{\hyperref[step:oblivious-cost]{Step~4}. Update the distances to $ \evaluationSet $.}
    Using~\cref{lem:maintain-clustering-distance}, maintaining the distance between two \clusterings under one vertex insertion, deletion, or label change takes $ O(1) $ expected amortized time.
    Over the first $ t $ updates, there are exactly $ t $ vertex insertions and deletions in total, and \hyperref[step:oblivious-selection]{Step~2} and~\hyperref[step:oblivious-rebuild]{Step~3} cause $ O_{k,\tol}(t) $ label changes in total.
    Thus \hyperref[step:oblivious-cost]{Step~4} takes $ O_{k,\tol}(t\card{\evaluationSet}) $ total expected time, as we must update the distance from $ \outcls $ to each \clustering in $ \evaluationSet $.

    Summing the expected running times of \hyperref[step:update-sizes-and-estimates]{Step~1} through~\hyperref[step:oblivious-cost]{Step~4} and dividing by the number of updates gives an expected amortized update time of
    \begin{align*}
        \frac{O_k(t)+O_{k,\tol}(t)+O_{k,\tol}(t)+O_{k,\tol}(t\card{\evaluationSet})}{t}
        = O_{k,\tol}(1+\card{\evaluationSet}).
    \end{align*}
\end{proof}


\paragraph{AI Disclosure.}
By the end of summer 2026, we had developed, without any assistance of AI, a
near-linear-time offline algorithm and a fully dynamic algorithm with
polylogarithmic update time, both with approximation ratio $1.92$.
To the best of our knowledge, the latter was the first fully dynamic
algorithm for consensus clustering to achieve an approximation ratio
below $2$ with polylogarithmic update time. In parallel, we developed
an online framework that achieved logarithmic recourse per vertex. We later obtained the $1.21$-approximation
offline algorithm through extended discussions in ChatGPT, first with
GPT-6 Astra and then with GPT-6.2 Astra. Combining the improved offline
algorithm with our earlier framework yielded the results in this paper.
We subsequently rewrote the proofs and present the analysis as we
understand it. We take full responsibility for the results and their
presentation.

\bibliographystyle{abbrvurl}
\bibliography{references}

\clearpage
\appendix

\section{Computing the cluster LP weights}
\label{app:packing}

We construct the cluster LP weights used by \BandSeed{} on a group
\(\group{b}\) of \(s\) vertices with input-cluster sizes at most \(D\).
The additive error lets us use a bounded number of candidate
clusters per vertex.

\begin{proof}[Proof of Lemma~\ref{lem:band-packing}]
Let \(\omega=500\sigma/601\) and \(w_{uv}=1-2\weight{uv}\).
Relative to the singleton \clustering, a feasible LP solution \(z\)
saves
\[
    \sum_S z_S \sum_{\{u,v\}\in\binom{S}{2}} w_{uv}.
\]
It suffices to obtain the saving of an optimal \clustering of
\(\group{b}\) up to an additive error of \(\omega sD\).

\emph{Bounding cluster diameters.}
Let \(q=(k+1)/2\), \(m_k=\binom{k}{q}\), and
\(\kappa=\omega/(4m_k)\). For each choice of \(q\) input positions,
group the vertices of \(\group{b}\) with the same labels on those
positions. Each group lies in an input cluster and has size at
most \(D\). Call a group \emph{large} if its size is at least
\(\kappa D\) and \emph{small} otherwise. Set
\(\widetilde w_{uv}=-1/k\) for each positive pair with no common
large group, and set \(\widetilde w_{uv}=w_{uv}\) otherwise. Every
changed pair shares a small group and loses at most two in weight.
For a fixed choice of positions, the small groups contribute at
most \(\sum_{A\text{ small}}2\binom{\card{A}}{2}\le\kappa Ds\) to
this loss. Summing over the choices bounds the total loss by
\(m_k\kappa sD\).

Fix an optimum for \(\widetilde w\). In any nonsingleton cluster
\(C\), the positive-weight pairs must connect \(C\). Otherwise,
splitting \(C\) into its connected components removes only negative
weights and increases the saving. Since \(k\) is odd, every negative
weight is at most \(-1/k\). If a vertex has \(r\) positive neighbors
in \(C\), splitting it off cannot improve the saving, so
\[
    r-\frac{\card{C}-1-r}{k}\ge 0.
\]
Its closed neighborhood therefore has size at least
\(\card{C}/(k+1)\). Taking every third vertex on a shortest path
gives disjoint closed neighborhoods, so the diameter is at most
\(3(k+1)\). A vertex in no large group has no positive-weight
neighbor and forms a singleton.
Assign each vertex that belongs to a large group to one such
group. Join two large groups in a graph if they intersect. Fix
a group \(A\) and a choice of \(q\) positions. That choice shares
an input position with the positions defining \(A\), so all its
groups that meet \(A\) lie in a single input cluster. These groups
are disjoint, and each has size at least \(\kappa D\), so there are
at most \(1/\kappa\) of them. The graph has degree at most
\(m_k/\kappa\), and there are at most \(m_k s/(\kappa D)\) large
groups.

The assigned groups of a positive-weight pair under
\(\widetilde w\) have distance at most two, through a large group
containing both endpoints. Thus the assigned groups of the vertices
in a cluster of the optimum for \(\widetilde w\) have pairwise
distance at most \(R_0=6(k+1)\). Let \(L_0\) bound the size of a
radius-\(R_0\) ball in the group graph. It depends only on \(k\)
and \(\kappa\). Hashing the lists of labels on the chosen positions and recording
intersections through each vertex builds the groups and their
graph in \(O_k(s)\) expected time.

\emph{Grouping vertices by retained labels.}
Let \(V_A\) be the vertices assigned to large group \(A\), and set
\(\eta=\omega/(16L_0)\). In each coordinate, retain the labels
that occur at least \(\eta D\) times in \(V_A\). Also retain the
labels defining \(A\), and mark the other entries as missing.
The resulting lists of labels partition \(V_A\) into at most
\((2+1/\eta)^k\) equivalence classes.
For \(u,v\) assigned to large groups, let \(w'_{uv}\) be twice
the fraction of input positions in which \(u\) and \(v\) have
the same retained label, minus one. Then \(w'_{uv}\le w_{uv}\),
and the reduced weight is constant for pairs between any two
classes. Within a class, the weight is positive because the
\(q\) labels defining its assigned group are retained.

Consider large groups \(A,B\) at distance at most \(R_0\).
In one coordinate, each vertex in \(V_B\) loses fewer than
\(\eta D\) matches through labels dropped in \(V_A\), and the
same bound holds with \(A,B\) reversed. Thus at most
\(\eta D(\card{V_A}+\card{V_B})\) ordered pairs lose a match in
that coordinate. Each group has at most \(L_0\) partners within
distance \(R_0\), and each lost match reduces the weight by
\(2/k\). Summing over the group pairs and coordinates bounds the
total reduction by \(4L_0\eta sD\).
This bound covers all pairs within the optimum for
\(\widetilde w\). Its saving under \(w\) is at least its saving
under \(\widetilde w\), which is within \(m_k\kappa sD\) of the
optimal saving under \(w\) on \(\group{b}\). Its saving under
\(w'\) is therefore within \((m_k\kappa+4L_0\eta)sD\) of that
optimal saving.

Independently choose a uniform representative of each class and
assign the whole class to the representative's cluster in the
optimum for \(\widetilde w\). The expected saving between two
distinct classes is unchanged, since all pairs between them have
the same reduced weight. Joining all vertices within a class can
only increase the saving. Each class has the same assigned group
as its representative, so the groups used by any resulting
cluster lie in one radius-\(R_0\) ball. Vertices in no large group
stay singleton. Some choice of representatives therefore attains
the preceding saving bound using unions of whole classes.

\emph{Packing candidate clusters.}
In each radius-\(R_0\) ball, enumerate the nonempty subsets \(E\)
of its equivalence classes. Let \(c_E\) be the total reduced
internal weight of the union of those classes, computed from
their sizes and lists of retained labels. Keep the candidates with
\(c_E>0\) and identify repeated subsets by hashing. The packing LP
maximizes \(\sum_E c_Ez_E\) subject to \(z_E\ge 0\) and
\(\sum_{E\ni i}z_E\le 1\) for each class \(i\). The partition above,
after dropping clusters of nonpositive saving, is a feasible
packing with at least the same saving.
Each candidate contains a bounded number of classes. Each class
appears in at most \(L_0\) balls and hence in a bounded number of
candidates. There are \(O_{k,\kappa,\eta}(s/D)\) candidates, and
each has \(c_E=O((L_0D)^2)\). Thus
\(\sum_E c_E=O_{k,\kappa,\eta}(sD)\).

\emph{Solving the packing LP.}
For each class \(i\), let \(b_i=\max_{E\ni i}c_E\), with \(b_i=0\)
if the class has no candidates. Set
\(g_E=c_E+\sum_{i\in E}b_i\) and \(l_i(z)=\sum_{E\ni i}z_E\).
On the cube \(0\le z_E\le 1\), consider the concave function
\[
    P(z)=\sum_E c_Ez_E-\sum_i b_i(l_i(z)-1)_+.
\]
A supergradient has coordinates
\(v_E=c_E-\sum_{i\in E:\,l_i(z)>1}b_i\), so \(|v_E|\le g_E\).
Since the candidate--class incidences are bounded,
\(\sum_E g_E=O_{k,\kappa,\eta}(sD)\). Choose a constant
\(C_0\ge 1\), depending only on \(k,\kappa,\eta\), such that both
\(\sum_E c_E\) and \(\sum_E g_E\) are at most \(C_0sD\), and take
\(J=\lceil 4C_0/\omega\rceil\).

Start at \(z=0\) and perform \(J^2\) iterations. In each iteration,
compute the supergradient at the current vector \(z\) and set
\(z_{E,\mathrm{new}}=[z_E+v_E/(Jg_E)]_0^1\) for every \(E\), where
the brackets denote clipping to \([0,1]\). Let \(\bar z\) be the
average of the vectors before the updates. For an optimum \(z^*\)
of the packing LP, clipping gives
\[
    v_E(z_E^*-z_E)
    \le \frac{Jg_E}{2}
        \bigl[(z_E-z_E^*)^2-(z_{E,\mathrm{new}}-z_E^*)^2\bigr]
        +\frac{v_E^2}{2Jg_E}.
\]
The supergradient inequality bounds \(P(z^*)-P(z)\) by
\(\sum_E v_E(z_E^*-z_E)\). Summing over the steps, the squared
distances telescope. Using \(z_E^*\le 1\), \(|v_E|\le g_E\), and
concavity gives
\[
    P(\bar z)\ge \sum_E c_Ez_E^*-\frac{\sum_E g_E}{J}.
\]

Divide \(\bar z_E\) by \(\max\{1,\max_{i\in E}l_i(\bar z)\}\).
This brings every load to at most one. Charge the loss on a
rescaled candidate to a class \(i\in E\) of largest load. The
charges to an overloaded class \(i\) total at most
\[
    b_i\left(1-\frac{1}{l_i(\bar z)}\right)
        \sum_{E\ni i}\bar z_E
    = b_i(l_i(\bar z)-1).
\]
Thus, the feasible packing has savings of at least \(P(\bar z)\).
Rounding its weights down to multiples of \(1/J\) loses at most
\(\sum_E c_E/J\). By our choices of \(\kappa,\eta,J\), the two
weight reductions, the packing approximation, and the rounding
each lose at most \(\omega sD/4\).

Assign the rounded weight of each candidate \(E\) to the union of
its classes. Give each vertex's singleton its unused weight.
This makes the cluster LP solution feasible and keeps every
weight a multiple of \(1/J\). Since the original internal weights
are at least the reduced weights, the LP objective is at most
\(\OPT_b+\omega sD\). Each vertex belongs to at most \(J\) sets of
positive weight, since those weights sum to one.
The label counts and candidate lists take \(O_{k,\sigma}(s)\)
expected time to build. Each of the \(J^2\) updates scans the
candidate--class incidences. For each \(E\), the iterates are
multiples of \(1/(Jk g_E)\), since \(kv_E\) and \(kg_E\) are
integers. Averaging and rescaling use only a bounded number of
weights per class, so the intermediate rationals have
\(O_{k,\sigma}(\log(s+2))\) bits. Expanding the final candidates
into vertex lists also takes \(O_{k,\sigma}(s)\) time. The total
expected time is \(O_{k,\sigma}(s)\).
\end{proof}

\section{A deterministic offline clustering}
\label{app:deterministic-seed}

The online algorithm for adaptive arrivals calls the following
deterministic offline procedure at each rebuild. It uses the
same grouping by input-cluster size and deterministic choices for rounding.

\begin{lemma}\label{off:det}
For $0<\varepsilon\le1$, a deterministic algorithm achieves
approximation ratio $601/500+\varepsilon$ in
$O_\varepsilon(\operatorname{poly}(n,m))$ time. The polynomial degree
is independent of $\varepsilon$.
\end{lemma}
\begin{proof}
First fix a sample of $k$ inputs and a shift. The fractional packing
construction in Lemma~\ref{lem:band-packing} is deterministic using
sorted dictionaries and fixed tie rules. Sampling a representative
of each equivalence class proves the existence of a feasible integral solution of the
packing LP and requires no random choice in the algorithm.

Derandomize the three candidates of Lemma~\ref{lp:hybrid} separately
on each group $V_b$. For the input candidate, take the cheapest sample position.
For the candidate from cluster-based rounding, reveal the weighted random order one set at
a time. After any prefix of the order, two assigned vertices have
known labels, and an assigned and an unassigned vertex must remain
separated. For two unassigned vertices, no incident set has appeared.
Their conditional probability of being co-clustered is their remaining
common weight divided by their remaining union weight. For each
possible next set one can therefore compute the conditional expected
sampled cost by summing over pairs. Choose a next set minimizing this
expectation. For Pivot, choose a pivot whose newly decided cost is
at most the sum of the pairwise upper bounds on the Pivot cost in
Lemma~\ref{lp:hybrid} over its newly decided pairs. Existence follows
from that lemma's one-step averaging argument, and testing all active
vertices finds such a pivot. The cheapest of the three candidates meets
the mixture's $\alpha=601/500$ fractional bound. The weights in each
group are multiples of $1/J$ for an accuracy-dependent $J$, so all
conditional co-clustering probabilities have denominators at most $2J$, and
exact comparisons take polynomial bit time.

With $\nu=\varepsilon/8$, choose the least-cost partition on each
sample over all shifts. It costs at most the average over the shifts,
which Lemma~\ref{lem:combine-bands} bounds by $\alpha+\nu$ times the
optimum for the sampled input partitions. Take the least odd $k\ge25/\nu^2$. Set \(N=mk!\). For each seed pair \((a,b)\in\{0,\ldots,N-1\}^2\),
form the sample with input indices
\[
    I_i=1+\left\lfloor\frac{(a+ib)\bmod N}{k!}\right\rfloor,
    \qquad i=0,\ldots,k-1.
\]
Under a uniform seed pair, \((a+ib)\bmod N\) is uniform on
\(\{0,\ldots,N-1\}\). Each input index corresponds to a block of
\(k!\) consecutive residues, so \(I_i\) is uniform on
\(\{1,\ldots,m\}\). For \(i\ne j\), condition on \((a+ib)\bmod N=r\). The seed \(b\)
is still uniform because each value of \(b\) determines exactly
one value of \(a\) under this condition. Thus \((a+jb)\bmod N\)
is uniform over the residues congruent to \(r\) modulo
\(g=\gcd(|j-i|,N)\). Since \(g\) divides \(|j-i|<k\), it also
divides \(k!\). Each block contains exactly \(k!/g\) of these
residues, so \(I_j\) is uniform conditional on \(r\). This proves
pairwise independence. The
proof of Lemma~\ref{lem:local.to.global} uses only unbiased sample
means and the variance of each individual pair's separation estimate,
which are unchanged under pairwise independence. The average true cost
over all samples is therefore at most $(\alpha+2\nu)\operatorname{OPT}$.
Evaluate the resulting partitions on all original input partitions and return the
one with least true cost. The number of samples is $O_\varepsilon(m^2)$. Exhaustive pivot
and next-set tests on each sample
use a polynomial in $n$ of absolute degree. This proves the time bound.
\end{proof}

\section{Recourse per vertex under deletions}
\label{app:recourse}

The fully dynamic algorithms maintain their current partition
through queries. The following construction shows the cost of
requiring persistent explicit labels when deletions are allowed.

\begin{theorem}
\label{detext:two-barrier}
Fix $1\le\alpha<2$. There is an oblivious sequence of vertex
insertions and deletions in consensus clustering with four input partitions
for which every sequence of outputs with approximation ratio $\alpha$ incurs
$\Omega_{\alpha}(U)$ label changes on one of two continuously present
vertices over $U$ updates. The maximum active size is a constant
that depends only on $\alpha$. The statement holds for every assignment
of persistent cluster identifiers. For a randomized algorithm, the
lower bound holds on the event on which the approximation guarantee holds after all updates.
\end{theorem}
\begin{proof}
Choose a positive integer $b$ such that
\[
 2-\frac1{b+1}>\alpha.
\]
Two vertices $u,v$ remain active throughout. Every other vertex belongs
to one of two groups, denoted $+$ and $-$. Vertices in the same group
have identical labels in each input partition. Repeated labels in a row of the following table
specify a single cluster of that partition.
\[
\begin{array}{c|cccc}
 &u&v&+&-\\ \hline
 P_1&1&1&1&1\\
 P_2&1&1&1&2\\
 P_3&1&2&1&2\\
 P_4&1&2&2&2
\end{array}
\]
Thus the fraction of inputs separating $u,v$ is $1/2$. A vertex in group $+$
has separation fraction $1/4$ to $u$ and $v$. A vertex in group $-$
has separation fractions $3/4$ to $u$ and $1/4$ to $v$.

At a time with $b$ vertices in group $+$ and no vertices in group $-$, the
partition with one cluster costs $(b+1)/2$. If an output separates
$u$ and $v$, each vertex in group $+$ is separated from at least one of them.
Its two pairs with $u$ and $v$ then contribute at least
$3/4+1/4=1$. Adding the pair $\{u,v\}$ gives a lower bound of $b+1/2$.
The ratio of this lower bound to the exhibited feasible cost is
\[
 \frac{b+1/2}{(b+1)/2}=2-\frac1{b+1}>\alpha.
\]
Hence every $\alpha$-approximate output assigns $u$ and $v$ to the same cluster.

At a time with $b$ vertices in group $-$ and no vertices in group $+$, put
all the vertices in group $-$ with $v$ and leave $u$ alone. This also
costs $(b+1)/2$. If an output co-clusters $u$ and $v$, every vertex in group $-$
belongs either to their cluster or to a different cluster. In either case its
pairs to $u$ and $v$ contribute exactly one, giving the same lower bound
$b+1/2$. Every $\alpha$-approximate output now separates $u$ and $v$.

Alternate between the two configurations by deleting the $b$ current
vertices and inserting $b$ fresh vertices of the other group, one
vertex per update. The input sequence is fixed in advance, and the
maximum active size is $b+2$. Each completed transition consumes $2b$
updates and changes the equality of the cluster identifiers of $u,v$. At
least one of $u,v$ must therefore change its cluster identifier during that
transition, irrespective of how clusters are labeled. After $q$ transitions,
$\operatorname{rec}(u)+\operatorname{rec}(v)\ge q$, so one of $u,v$ has
recourse at least $q/2$. Starting from the empty set requires $b+2$
initial insertions, giving $U=b+2+2bq$ and the claimed bound. The
argument applies to every execution for which the approximation guarantee
holds after all updates.
\end{proof}

\end{document}